\documentclass[reqno,12pt,a4paper]{amsart}
\usepackage{mathrsfs}
\usepackage{amssymb}
\usepackage{amsfonts}
\usepackage{latexsym}
\usepackage{amsthm}

\usepackage[utf8]{inputenc}
\usepackage[T1]{fontenc}

\usepackage{graphicx}
\def\lb{\label}

\newcommand{\er}[1]{\textrm{(\ref{#1})}}

\begin{document}


\renewcommand{\theequation}{\arabic{section}.\arabic{equation}}
\numberwithin{equation}{section}
\theoremstyle{plain}
\newtheorem{theorem}{\bf Theorem}[section]
\newtheorem{lemma}[theorem]{\bf Lemma}
\newtheorem{corollary}[theorem]{\bf Corollary}
\newtheorem{proposition}[theorem]{\bf Proposition}
\newtheorem{definition}[theorem]{\bf Definition}
\newtheorem{condition}[theorem]{\bf Condition}
\newtheorem{remark}[theorem]{\it Remark}

\def\a{\alpha}  \def\cA{{\mathcal A}}     \def\bA{{\bf A}}  \def\mA{{\mathscr A}}
\def\b{\beta}   \def\cB{{\mathcal B}}     \def\bB{{\bf B}}  \def\mB{{\mathscr B}}
\def\g{\gamma}  \def\cC{{\mathcal C}}     \def\bC{{\bf C}}  \def\mC{{\mathscr C}}
\def\G{\Gamma}  \def\cD{{\mathcal D}}     \def\bD{{\bf D}}  \def\mD{{\mathscr D}}
\def\d{\delta}  \def\cE{{\mathcal E}}     \def\bE{{\bf E}}  \def\mE{{\mathscr E}}
\def\D{\Delta}  \def\cF{{\mathcal F}}     \def\bF{{\bf F}}  \def\mF{{\mathscr F}}
\def\c{\chi}    \def\cG{{\mathcal G}}     \def\bG{{\bf G}}  \def\mG{{\mathscr G}}
\def\z{\zeta}   \def\cH{{\mathcal H}}     \def\bH{{\bf H}}  \def\mH{{\mathscr H}}
\def\e{\eta}    \def\cI{{\mathcal I}}     \def\bI{{\bf I}}  \def\mI{{\mathscr I}}
\def\p{\psi}    \def\cJ{{\mathcal J}}     \def\bJ{{\bf J}}  \def\mJ{{\mathscr J}}
\def\vT{\Theta} \def\cK{{\mathcal K}}     \def\bK{{\bf K}}  \def\mK{{\mathscr K}}
\def\k{\kappa}  \def\cL{{\mathcal L}}     \def\bL{{\bf L}}  \def\mL{{\mathscr L}}
\def\l{\lambda} \def\cM{{\mathcal M}}     \def\bM{{\bf M}}  \def\mM{{\mathscr M}}
\def\L{\Lambda} \def\cN{{\mathcal N}}     \def\bN{{\bf N}}  \def\mN{{\mathscr N}}
\def\m{\mu}     \def\cO{{\mathcal O}}     \def\bO{{\bf O}}  \def\mO{{\mathscr O}}
\def\n{\nu}     \def\cP{{\mathcal P}}     \def\bP{{\bf P}}  \def\mP{{\mathscr P}}
\def\r{\rho}    \def\cQ{{\mathcal Q}}     \def\bQ{{\bf Q}}  \def\mQ{{\mathscr Q}}
\def\s{\sigma}  \def\cR{{\mathcal R}}     \def\bR{{\bf R}}  \def\mR{{\mathscr R}}
\def\S{\Sigma}  \def\cS{{\mathcal S}}     \def\bS{{\bf S}}  \def\mS{{\mathscr S}}
\def\t{\tau}    \def\cT{{\mathcal T}}     \def\bT{{\bf T}}  \def\mT{{\mathscr T}}
\def\f{\phi}    \def\cU{{\mathcal U}}     \def\bU{{\bf U}}  \def\mU{{\mathscr U}}
\def\F{\Phi}    \def\cV{{\mathcal V}}     \def\bV{{\bf V}}  \def\mV{{\mathscr V}}
\def\P{\Psi}    \def\cW{{\mathcal W}}     \def\bW{{\bf W}}  \def\mW{{\mathscr W}}
\def\o{\omega}  \def\cX{{\mathcal X}}     \def\bX{{\bf X}}  \def\mX{{\mathscr X}}
\def\x{\xi}     \def\cY{{\mathcal Y}}     \def\bY{{\bf Y}}  \def\mY{{\mathscr Y}}
\def\X{\Xi}     \def\cZ{{\mathcal Z}}     \def\bZ{{\bf Z}}  \def\mZ{{\mathscr Z}}
\def\O{\Omega}
\def\th{\theta}

\newcommand{\gA}{\mathfrak{A}}
\newcommand{\gB}{\mathfrak{B}}
\newcommand{\gC}{\mathfrak{C}}
\newcommand{\gD}{\mathfrak{D}}
\newcommand{\gE}{\mathfrak{E}}
\newcommand{\gF}{\mathfrak{F}}
\newcommand{\gG}{\mathfrak{G}}
\newcommand{\gH}{\mathfrak{H}}
\newcommand{\gI}{\mathfrak{I}}
\newcommand{\gJ}{\mathfrak{J}}
\newcommand{\gK}{\mathfrak{K}}
\newcommand{\gL}{\mathfrak{L}}
\newcommand{\gM}{\mathfrak{M}}
\newcommand{\gN}{\mathfrak{N}}
\newcommand{\gO}{\mathfrak{O}}
\newcommand{\gP}{\mathfrak{P}}
\newcommand{\gQ}{\mathfrak{Q}}
\newcommand{\gR}{\mathfrak{R}}
\newcommand{\gS}{\mathfrak{S}}
\newcommand{\gT}{\mathfrak{T}}
\newcommand{\gU}{\mathfrak{U}}
\newcommand{\gV}{\mathfrak{V}}
\newcommand{\gW}{\mathfrak{W}}
\newcommand{\gX}{\mathfrak{X}}
\newcommand{\gY}{\mathfrak{Y}}
\newcommand{\gZ}{\mathfrak{Z}}

\newcommand{\gm}{\mathfrak{m}}
\newcommand{\gn}{\mathfrak{n}}
\newcommand{\gf}{\mathfrak{f}}
\newcommand{\gh}{\mathfrak{h}}
\newcommand{\mg}{\mathfrak{g}}
\newcommand{\gu}{\mathfrak{u}}
\newcommand{\gv}{\mathfrak{v}}

\def\ve{\varepsilon}   \def\vt{\vartheta}    \def\vp{\varphi}    \def\vk{\varkappa}

\def\Z{{\mathbb Z}}    \def\R{{\mathbb R}}   \def\C{{\mathbb C}}    \def\K{{\mathbb K}}
\def\T{{\mathbb T}}    \def\N{{\mathbb N}}   \def\dD{{\mathbb D}}


\def\la{\leftarrow}              \def\ra{\rightarrow}            \def\Ra{\Rightarrow}
\def\ua{\uparrow}                \def\da{\downarrow}
\def\lra{\leftrightarrow}        \def\Lra{\Leftrightarrow}


\def\lt{\biggl}                  \def\rt{\biggr}
\def\ol{\overline}               \def\wt{\widetilde}
\def\no{\noindent}


\let\ge\geqslant                 \let\le\leqslant
\def\lan{\langle}                \def\ran{\rangle}
\def\/{\over}                    \def\iy{\infty}
\def\sm{\setminus}               \def\es{\emptyset}
\def\ss{\subset}                 \def\ts{\times}
\def\pa{\partial}                \def\os{\oplus}
\def\om{\ominus}                 \def\ev{\equiv}
\def\iint{\int\!\!\!\int}        \def\iintt{\mathop{\int\!\!\int\!\!\dots\!\!\int}\limits}
\def\el2{\ell^{\,2}}             \def\1{1\!\!1}
\def\sh{\sharp}
\def\wh{\widehat}
\def\bs{\backslash}

\def\sh{\mathop{\mathrm{sh}}\nolimits}
\def\Area{\mathop{\mathrm{Area}}\nolimits}
\def\arg{\mathop{\mathrm{arg}}\nolimits}
\def\const{\mathop{\mathrm{const}}\nolimits}
\def\det{\mathop{\mathrm{det}}\nolimits}
\def\diag{\mathop{\mathrm{diag}}\nolimits}
\def\diam{\mathop{\mathrm{diam}}\nolimits}
\def\dim{\mathop{\mathrm{dim}}\nolimits}
\def\dist{\mathop{\mathrm{dist}}\nolimits}
\def\Im{\mathop{\mathrm{Im}}\nolimits}
\def\Iso{\mathop{\mathrm{Iso}}\nolimits}
\def\Ker{\mathop{\mathrm{Ker}}\nolimits}
\def\Lip{\mathop{\mathrm{Lip}}\nolimits}
\def\rank{\mathop{\mathrm{rank}}\limits}
\def\Ran{\mathop{\mathrm{Ran}}\nolimits}
\def\Re{\mathop{\mathrm{Re}}\nolimits}
\def\Res{\mathop{\mathrm{Res}}\nolimits}
\def\res{\mathop{\mathrm{res}}\limits}
\def\sign{\mathop{\mathrm{sign}}\nolimits}
\def\span{\mathop{\mathrm{span}}\nolimits}
\def\supp{\mathop{\mathrm{supp}}\nolimits}
\def\Tr{\mathop{\mathrm{Tr}}\nolimits}
\def\BBox{\hspace{1mm}\vrule height6pt width5.5pt depth0pt \hspace{6pt}}
\def\as{\text{as}}
\def\all{\text{all}}
\def\where{\text{where}}
\def\Dom{\mathop{\mathrm{Dom}}\nolimits}


\newcommand\nh[2]{\widehat{#1}\vphantom{#1}^{(#2)}}
\def\dia{\diamond}

\def\Oplus{\bigoplus\nolimits}



\def\qqq{\qquad}
\def\qq{\quad}
\let\ge\geqslant
\let\le\leqslant
\let\geq\geqslant
\let\leq\leqslant
\newcommand{\ca}{\begin{cases}}
\newcommand{\ac}{\end{cases}}
\newcommand{\ma}{\begin{pmatrix}}
\newcommand{\am}{\end{pmatrix}}
\renewcommand{\[}{\begin{equation}}
\renewcommand{\]}{\end{equation}}
\def\eq{\begin{equation}}
\def\qe{\end{equation}}
\def\[{\begin{equation}}
\def\bu{\bullet}

\newcommand{\fr}{\frac}
\newcommand{\tf}{\tfrac}

\title[Multiplier curve for the good Boussinesq equation]
{Multiplier curve for the good Boussinesq equation}

\date{\today}
\author[Andrey Badanin]{Andrey Badanin}
\author[Evgeny Korotyaev]{Evgeny L. Korotyaev}
\address{Saint-Petersburg
State University, Universitetskaya nab. 7/9, St. Petersburg,
199034 Russia,
an.badanin@gmail.com,\  a.badanin@spbu.ru,\
korotyaev@gmail.com,\  e.korotyaev@spbu.ru}



\maketitle

\begin{abstract}
We study the Floquet multiplier curve of the
non-self-adjoint third-order operator
$\pa^3+p\pa+\pa p+q$ on the circle,
arising in the Lax representation of the good
Boussinesq equation. For sufficiently small real
coefficients, we localize all zeros of the
multiplier discriminant and the eigenvalues of
the associated three-point boundary problem.
Under additional Sobolev regularity, the nonzero
discriminant zeros are real and enclose the
corresponding three-point eigenvalues.
We obtain low-energy asymptotics for the two
discriminant zeros near the origin and describe
how their configuration depends on the mean
value of $p$. Under suitable smallness, regularity, and mean-value conditions
on the coefficients,
we give a complete description of the
three-sheeted multiplier Riemann surface,
including its sheet structure and branch cuts.
Finally, for mean-zero coefficients, we derive
sharp high-energy asymptotics for the
discriminant zeros and three-point eigenvalues
in terms of the Fourier coefficients of $(ip'/\sqrt3)+q$, with uniform remainder
estimates.
\end{abstract}

\begingroup
  \footnotesize 
  \setlength{\parskip}{0pt} 
  \linespread{0.9}\selectfont 
  
  \tableofcontents
\endgroup

\section{Introduction and main results}
\setcounter{equation}{0}
\lb{SectIm}

\subsection{The Boussinesq Lax operator}
The good Boussinesq equation
$$
p_{tt}=-{1\/3}(p_{xxxx}+4(p^2)_{xx}), \qqq p_t=q_x,
$$
is equivalent to the Lax
equation $\cL_t=\cL A-A\cL$, where the operators $\cL,A$ on the circle
have the form $\cL=\pa_x^3+p\pa_x+\pa_x p+q,A=-\pa_x^2-{4\/3}p$,
see the discussion in \cite{McK81} and the references therein.
The operator $\cL$ defines the invariant spectral curve, and
the operator $A$ determines the isospectral evolution of the solution.
In the present paper we discuss the spectral curve for
the operator $\cL$. We consider
the non-self-adjoint operator
\[
\lb{Hpq}
\cL y=\cL(\gu)y=y'''+(py)'+py'+qy,
\]
acting on $L^2(\T),\T=\R/\Z$, where the coefficients $p,q$
are real and satisfy
$$
\gu=(p,q)\in \cH^2,
$$
where the Hilbert space $\cH=L^2(\T,\R)$
is equipped with the norm $\|f\|^2=\int_0^1|f(x)|^2dx$.

McKean \cite{McK81} examines the spectral curve for the small
coefficients $p,q\in C^\iy(\T)$.
He gives only a local description of the ramifications.
In our paper, we describe the multiplier curve's global structure
and determine the estimates of all ramifications for small coefficients.
Our estimates are uniform at high energy.
The results of this paper are important
for solving the inverse spectral problem.
This will be the subject of our next paper.

\subsection{The multiplier curve, ramifications, and divisor}
In order to introduce the multiplier curve,
we consider the differential equation
\[
\lb{1b}
(y''+py)'+py'+q y=\l y,\qqq
\]
on $\R$, where $\l\in\C$.
Introduce the $3\ts 3$ {\it fundamental matrix}
$X(x,\l),(x,\l)\in\R\ts\C$, by
\[
\lb{deM}
X=(X_{jk})_{j,k=1}^3=\ma\vp_1&\vp_2&\vp_3\\
\vp_1'&\vp_2'&\vp_3'\\
\vp_1^{[2]}&\vp_2^{[2]}&\vp_3^{[2]}\am,\qq y^{[2]}=y''+ py,
\]
where $\vp_1, \vp_2, \vp_3$ are the fundamental solutions of Eq.~\er{1b} satisfying the conditions
$X|_{x=0} =\1_3 $,
here and below $\1_N$ is the $N\ts N$ identity matrix.
Each matrix-valued function $X(x,\cdot),x\in\R$, is entire
and real on $\R$.
We define
the {\it monodromy matrix} by
\[
\lb{defmm}
M(\l)=X(1,\l).
\]
The characteristic polynomial $D$ of the monodromy matrix is given by
\[
\lb{1c}
D(\t,\l)=\det(M(\l)-\t \1_{3}),\qq (\t,\l)\in\C^2.
\]
An eigenvalue  of $M$ is called a {\it multiplier}, it is a
zero of the polynomial $D(\cdot,\l)$.
The matrix $M$ has exactly $3$ (counting with
multiplicities) eigenvalues $\t_j,j=1,2,3$, which  satisfy
$
\t_1\t_2\t_3=1.
$
In particular, each $\t_j\ne 0$ for all $\l\in\C$.

These roots $\t_1, \t_2$ and $\t_3$
constitute three distinct branches of some function $\t$
of the variable $\l$, which is
analytic on a 3-sheeted Riemann surface $\cR$,
{\it the spectral (multiplier) curve}.
Thus, the multiplier curve is the Floquet spectral curve
of the Lax operator for the Boussinesq equation
on the circle. Under the Boussinesq flow,
this curve is preserved, so it represents the isospectral,
time-independent part of the dynamics.
The remaining data is encoded by {\it a divisor} that moves
linearly on the Jacobian of the curve. This linear motion
reconstructs the time evolution of the coefficients in $\cL$.
There exist the finite-gap coefficients $p,q$ such that the multiplier
curve has a finite genus, see \cite{BK24xx}.
In this finite-gap picture,
solving Boussinesq means keeping
the multiplier curve fixed while evolving the divisor on its Jacobian.
The divisor's projection onto the complex plane coincide with
the spectrum of the three-point problem $y(0)=y(1)=y(2)=0$.
Consequently, the position of each point
of the divisor on the multiplier curve is determined by two parameters:
the position of its projection on the complex plane
and the sheet of the curve on which that point is located.
The three-point problem $y(0)=y(1)=y(2)=0$ for the operator
$\cL$ was the subject of our previous papers \cite{BK19}, \cite{BK25},
and \cite{BK26}.

Introduce {\it the discriminant} $\varrho$ of the polynomial $D(\cdot,\l)$ by
\[
\lb{r}
\varrho=(\t_1-\t_2)^2(\t_1-\t_3)^2(\t_2-\t_3)^2.
\]
The function $\varrho$ is entire.
A zero of $\varrho$ is a {\it ramification} of the multiplier curve $\cR$.
In this paper, we use the term ``ramification''
for any zero of the discriminant.
Such a zero need not correspond
to a genuine branch point of the multiplier Riemann surface.

The spectrum of the three-point problem is pure discrete and
coincides with the set of zeros of the entire function
$\det\ma\vp_2(1,\l)&\vp_3(1,\l)\\\vp_2(2,\l)&\vp_3(2,\l)\am$,
see \cite{BK19}.

If $\gu=0$, then the multipliers have the form $e^{\o z},e^{\o^2 z},e^{z}$,
where
\[
\lb{S}
z=\l^{1\/3},\qq\arg z\in(-\tf{\pi}{3},\tf{\pi}{3}],\qq
\arg\l\in(-\pi,\pi],\qq
\o=e^{i{2\pi\/3}}.
\]
The discriminant has the form \er{ro0}
and its zeros $r_{n}^{0,\pm}$
are given by
$$
r_{n}^{0,+}=r_{n}^{0,-}=(\tf{2\pi n}{\sqrt3})^3,\ \ n\in\Z.
$$
The eigenvalues $\m_n^0$ of the three-point problem are all simple and
have the form
$$
\m_n^0=(\tf{2\pi n}{\sqrt3})^3,\qq n\in\Z_0=\Z\sm\{0\}.
$$

\subsection{Main results}
The next Theorem establishes localization
and fixes the numbering of the ramifications and the three-point eigenvalues
in the case of small coefficients $p,q$.
Introduce the domains $\cD_n, n\ge 0$, by
\[
\lb{DomcD}
\cD_{n}=\{\l\in\C:\big|z-\tf{2\pi n}{\sqrt3}\big|
<1\},\qq\cD_{-n}=\big\{\l\in\C:-\l\in\cD_n\big\},
\]
where $z$  is given by \er{S}.
Introduce
the balls $\cB(r),r>0$, in $\cH^2$ by
$$
\cB(r)=\{\gu\in\cH^2:\|\gu\|<r\}.
$$

Introduce the Sobolev space $\cH_1=\{f:f,f'\in\cH\}$.
Introduce the norm $\|\gu\|_1$ in the space $\cH_1\os\cH$ by
\[
\lb{defcH1}
\|\gu\|_1^2=\|p\|^2+\|p'\|^2+\|q\|^2.
\]
Define balls
$\cB_1(r),r>0$, in the space $\cH_1\os\cH$ by
\[
\lb{defcB1ball}
\cB_1(r)=\{\gu\in\cH_1\os\cH:\|\gu\|_1<r\}, \qqq r>0.
\]
Throughout the text below, $\ve>0$ is some fixed, sufficiently small number.

\begin{theorem}
\lb{Th3pram}
i) Let $\gu\in\cB(\ve)$.
Then there are exactly two (counting with multiplicity)
zeros $r_n^\pm$ of the function $\varrho$
and exactly one simple real eigenvalue $\m_n$ of the three-point problem
in each domain $\cD_n,n\in\Z_0=\Z\sm\{0\}$. Moreover, there are exactly two
 (counting with multiplicity)
zeros $r_0^\pm$ of the function $\varrho$ in the domain $\cD_0$.
There are no other ramifications and eigenvalues.

ii) If $\gu\in\cB_1(\ve)$, then $r_n^\pm,n\in\Z_0=\Z\sm\{0\}$, are real.
Moreover,
\[
\lb{altmurn}
\mu_{n}\in[r_{n}^-,r_{n}^+],\ \ \forall\ \ n\in\Z_0.
\]
\end{theorem}

If $\gu\in\cB_1(\ve)$, then the zeros of $\varrho$ are labeled by
\[
\lb{indram}
r_n^-\le r_n^+,\ \ n\in\Z_0,\qqq
\ca r_0^-\le r_0^+,& \text{if } r_0^\pm\in\R\\
r_0^+=\ol{r_0^-}\in\C_+,&
\text{if } r_0^\pm\not\in\R\ac.
\]
Introduce the notations
$$
 p_0=\int_0^1 p(t)dt,\qq
 q_0=\int_0^1 q(t)dt.
$$
The following theorem provides
the estimates of the ramifications $r_n^\pm$
closest to zero.

\begin{theorem}
\lb{Thnei0}
Let $\gu\in\cB(\ve)$ and let $q_0=0$.
Then the ramifications $r_0^\pm$ satisfy:
\[
\lb{asro0pne0}
\begin{aligned}
\Big|r_0^\pm\mp \frac{4\sqrt2}{3\sqrt3}| p_0|^{3\/2}\Big|\le
C\|\gu\|^{7\/4},\qq\text{ if }
 p_0<0,
\\
\Big|r_0^\pm\mp i\frac{4\sqrt2}{3\sqrt3} p_0^{3\/2}\Big|\le
C\|\gu\|^{7\/4},\qq\text{ if }
 p_0>0,
\end{aligned}
\]
\[
\lb{r0pm}
\big|r_0^\pm(\gu)+2b(\gu)\big|\le C\|\gu\|^{3},\qq\text{ if } p_0= 0,
\]
for some $C>0$ independent of $\gu$, where
\[
\lb{F1}
b={1\/4}\int_0^1dt\int_{t-1}^t
\big(q(s)p(t)+p(s)q(t)\big)(1-t+s)(t-s)ds.
\]

\end{theorem}

\no{\bf Remark.}
1) In previous papers, we investigated the ramifications of Riemann surfaces
that are closest to zero for certain other classes of operators.
In \cite{BK12}, we examined the self-adjoint operators  $i\pa^3+ip\pa+i\pa p+q$,
while in \cite{BK05} and \cite{BK11}
corresponding estimates were obtained for the self-adjoint operators
$\pa^4+\pa p\pa+q$.

2) The estimates \er{asro0pne0} show that the ramifications $r_0^\pm$
may be non-real even for real $\gu$ (see also the case of constant coefficients
in Sect.~\ref{Sectcc}).

\begin{figure}
\tiny
\unitlength 0.6mm
\linethickness{0.4pt}
\ifx\plotpoint\undefined\newsavebox{\plotpoint}\fi 

\caption{\footnotesize a) The multipliers $z$-plane
and b) the corresponding Riemann surface $\cR$ for the
case $\gu$ is small, $ p_0<0$.
On the $z$-plane (fig.~a) we identify with each other
the corresponding edges of the slits connected in the figure
by curves with arrows: we identify the upper edge of the first slit
with the upper edge of the second slit, we identify the lower edge
of the first slit with the lower edge of the second slit.}
\lb{Figrs1}
\end{figure}

The following estimates will be used to index the multipliers
$\tau_j(\l),j=1,2,3$:
\[
\lb{indmult}
|\t_1(\l)|\le|\t_2(\l)|\le|\t_3(\l)|,\qq \forall\ \ \l\in\C.
\]
The next theorem provides a complete description of
the multiplier curve for the operator $\cL$ when the coefficients are small and satisfy
the conditions $q_0=0,p_0\ne 0$, and $|p_0|\ge c_0\|\gu\|$
for some $c_0>0$ independent of $\gu$,
see also Figs.~\ref{Figrs1} and \ref{Figrs}.

\begin{theorem}
\lb{Thmc}
Let $\gu\in\cB_1(\ve)$, let $q_0=0,p_0\ne 0$, and let $|p_0|\ge c_0\|\gu\|$
for some $c_0>0$ independent of $\gu$.
Then each function $\t_j,j=1,2,3$, is analytic on the domain $\cR_j$,
where
\[
\lb{defcR123}
\cR_1=\C\sm(\G_{12}\cup\G_{13}),\qq \cR_2=\C\sm(\G_{12}\cup\G_{13}\cup\G_{23}),
\qq \cR_3=\C\sm(\G_{13}\cup\G_{23}),
\]
the curves $\G_{12},\G_{23}$, and $\G_{13}$ in $\C$ are given by
\[
\lb{defGa123}
\G_{12}=\cup_{n\ge 2}[r_{n-1}^+,r_n^-]\cup
\ca [r_0^+,r_1^-], & p_0<0\\ [r_0,r_1^-], & p_0>0\ac,\ \
\G_{23}=\cup_{n\ge 2}[r_{-n}^+,r_{-n+1}^-]\cup
\ca [r_{-1}^+,r_0^-], & p_0<0\\ [r_{-1}^+,r_0], & p_0>0\ac,
\]
\[
\lb{defGa13}
\G_{13}=\ca\es,&  p_0<0\\\G_+\cup\G_-,&  p_0>0\ac,
\]
for some $r_0\in\R$ such that $|r_0|\le  C\|\gu\|^2$, $C>0$,
the smooth curve $\G_+$ connects the points $r_0$ and $r_0^+$,
$\dist(\G_+,[0,i\frac{4\sqrt2}{3\sqrt3} p_0^{3\/2}])\le C\|\gu\|^2$ for some $C>0$,
the curve $\G_-=\ol{\G_+}$
is symmetric to the curve $\G_+$ with respect to real axis.
Moreover, $|\t_1(\l)|<|\t_2(\l)|<|\t_3(\l)|$ for all
$\l\in\C\sm(\G_{12}\cup\G_{13}\cup\G_{23})$ and
$$
\begin{aligned}
\t_1(\l\pm i0)=\t_2(\l\mp i0),\qq
\forall\ \ \l\in\G_{12},
\\
\t_2(\l\pm i0)=\t_3(\l\mp i0),\qq
\forall\ \ \l\in\G_{23},
\\
\t_1(\l\pm 0)=\t_3(\l\mp 0),\qq
\forall\ \ \l\in\G_{13}.
\end{aligned}
$$

\end{theorem}

\no {\bf Remark.} 1) The multiplier curve near the zero is described by
Lemma~\ref{Thmcat0}. The proof is based on the asymptotic analysis
of the multipliers in the neighborhood of $\l=0$.

2) The multiplier curve over the domain $|\l|>1$ is described by
Lemma~\ref{Thmcout0}. The McKean transformation,
which we examined in papers \cite{BK24} and \cite{BK24x},
is essential, see the proof of Lemma~\ref{LmGD}~iii).
Specifically, the McKean transformation reduces the study of multipliers
for a third-order operator to the study of the multipliers
of the Hill operator with an energy-dependent potential.
Thus, we apply this transformation to extend
the Lyapunov--Krein spectral analysis,
which is limited to the self-adjoint case, to non-self-adjoint situations.

\medskip

Recall that if $\gu\in\cB_1(\ve)$, then the ramifications $r_n^\pm$
and the three-point eigenvalues $\m_n$,
$n\in\Z_0$, are real.
The following theorem gives the sharp asymptotics of the ramifications
and of the three-point eigenvalues.

\begin{theorem}
\lb{ThAscs}

Let $\gu\in\cB_1(\ve)$ and let $ p_0= q_0=0$. Then
the three-point eigenvalues $\m_n$ and the ramifications $r_n^\pm$ satisfy
\[
\lb{as3pev}
|\m_n-(\tf{2\pi n}{\sqrt3})^3
+\tf{2}{\sqrt 3}\Im(\o v_n)|\le\tf{C}{n}\|\gu\|_1^{3\/2},
\]
\[
\lb{asramif}
\big|r_n^\pm-(\tf{2\pi n}{\sqrt3})^3
\mp\tf{2}{\sqrt 3}| v_n|\big|\le\tf{C}{n}\|\gu\|_1^{3\/2},
\]
for all $n\in\N$ and for some $C>0$, where
\[
\lb{defv}
v=\tf{i}{\sqrt3}p'+q,
\]
and $v_n$ are the Fourier coefficients
$$
 f_n=\int_0^1f(x)e^{-i2\pi nx}dx,\qq n\in\Z.
$$
\end{theorem}

\no {\bf Remark.} 1) The large ramifications for the operator $\cL$ are all
real. In contrast, the asymptotics from \cite[Th~1.1~iii]{BK12}
show that the large ramifications for
the self-adjoint operator $i\pa^3+ip\pa+i\pa p+q$ are close to
the imaginary axis.

2) The asymptotics \er{asramif} without the estimate of the rest term
was determined by McKean \cite[p.~632]{McK81}, the calculations are omitted
there.

3) The symmetry \er{symrho} gives the estimates, similar to \er{asramif},
for the ramifications $r_{-n}^\pm$, $n\in\N$.

4) Our asymptotic analysis is based on the representation \er{factM}
of the monodromy matrix.
This representation enables us to separate the asymptotic contributions
arising from the various fundamental solutions
of the equation that exhibit different behaviors at infinity.

\subsection{Related work and analytical methods}
A vast body of literature is devoted to studying multiplier curves
(spectral curves)
associated with differential operators and systems with periodic coefficients,
Krichever \cite{Kr77}, Dubrovin \cite{D85},
 Dickson, Gesztesy, and Unterkofler \cite{DGU99},...
The Riemann surfaces considered in these works are usually algebraic curves
linked to the theory of finite-gap integration. They are typically
constructed formally without a detailed description of the curve's
structure and the divisor's location.
More advanced results have been obtained for second-order
operators and $2\times 2$ first-order systems,
such as Schr\"odinger and Dirac operators, see
Marchenko and Ostrovskii \cite{MO75}, Korotyaev
\cite{K98}, \cite{K99}, \cite{K05}.
In these instances, the surface is two-sheeted. Furthermore,
if the operators are self-adjoint, the surface
is fully described by a single entire function, the Lyapunov function.

The spectral theory of higher-order scalar
and matrix-valued periodic differential operators is based
on the analysis of the monodromy matrix
$M(\lambda)$ and its Floquet multipliers $\tau_j(\lambda)$, defined by
$
D(\lambda,\tau)=\det(M(\lambda)-\tau I)=0.
$
The multipliers are branches of analytic functions
on Riemann surfaces covering the complex spectral plane.
Their structure is determined by the order of the differential equation,
symmetries of the monodromy matrix, and high-energy asymptotics.
An essential distinction concerns the number of sheets, the connectedness
of the surface, and the possibility of reducing the number of sheets
by introducing Lyapunov functions.

{\it Scalar operators of even order.} Badanin and Korotyaev \cite{BK12x}
investigated self-adjoint periodic operators of order $2p\geq4$.
Their monodromy matrices are symplectic, so the $2p$ multipliers
occur in reciprocal pairs $\tau_j,\tau_j^{-1}$. Consequently,
the Lyapunov functions
$
\Delta_j(\lambda)=\frac12\bigl(\tau_j(\lambda)+\tau_j^{-1}(\lambda)\bigr)
$
form a single analytic function on a connected $p$-sheeted Riemann surface.
This reduction from $2p$ to $p$ sheets is a fundamental structural property
of scalar even-order operators. In particular, the surface cannot split
into independent components. For fourth-order operators, the Lyapunov
surface has two sheets, whereas the multiplier
surface has four sheets \cite{BK11} .

The multipliers have the asymptotics
$\tau_j(\lambda)\sim e^{\omega_j\lambda^{1/(2p)}}$,
where $\omega_j^{2p}=(-1)^p$. The asymptotic arrangement
of the sheets is therefore governed by the $2p$-th roots of unity,
with appropriate rotation. The branch points are real or complex,
but their high-energy asymptotics are determined by real sequences
of the form
$$
r_{k,n}\sim(-1)^k
\left(\frac{\pi n}{\cos(\pi k/(2p))}\right)^{2p},
\qquad k=1,\ldots,p-1.
$$
For certain classes of coefficients, all but finitely many branch
points are real. At high positive energies the spectrum has
multiplicity two, and its gaps have endpoints given by periodic
or antiperiodic eigenvalues or real branch points.

{\it Scalar operators of odd order.} The structure is different because
the monodromy matrix generally has no reciprocal-pair symmetry at
a fixed spectral parameter. For a scalar operator of order $m=2p+1$,
the natural multiplier surface has $m$ sheets and admits no
analogous reduction to approximately half as many sheets.
The standard high-energy asymptotics, governed by $\lambda^{1/m}$,
connect the branches through analytic continuation.

The self-adjoint operator $i\partial^3+ip\partial+i\partial p+q$,
studied by Badanin and Korotyaev \cite{BK12},
provides a particularly instructive example.
Its multipliers form a connected three-sheeted surface and satisfy
$$
\tau_j(\lambda)\sim
e^{i\omega^{j-1}\lambda^{1/3}},
\qquad \omega=e^{2\pi i/3}.
$$
There may be real branch points here, however,
unlike the even-order case, the branch points at high energies lie
near the imaginary axis:
$$
r_n^\pm\sim \pm i
\left(\frac{2\pi n}{\sqrt3}\right)^3.
$$
The spectrum covers the entire real line, has multiplicity
one at high energy, and may contain bounded intervals of multiplicity three.
The real branch points delimit regions of different
spectral multiplicities rather than gaps in the spectrum.
For this third-order operator, the Riemann
surface of the Lyapunov function coincides
with the multiplier curve. This operator
also arises as a Lax operator for the bad
Boussinesq equation.

In the present paper we consider related non-self-adjoint
third-order operators arise as Lax operators for the good Boussinesq equation;
they also possess three-sheeted multiplier surfaces,
but require different reality and symmetry considerations.
Here, for the first time, we provide an example of
a complete and detailed description
of the multiplier Riemann surface for higher-order operators.

{\it Matrix-valued Schrodinger and Dirac operators.}
Chelkak and Korotyaev \cite{CK06}, Badanin, Bruning and Korotyaev \cite{BBK06},
and Korotyaev \cite{K08}, \cite{K10}
developed the corresponding theory for matrix-valued
periodic operators. For an $N\times N$ matrix Schrodinger operator
and the considered $2N\times2N$ Dirac systems, reciprocal multiplier
symmetries again permit construction of Lyapunov functions on an
$N$-sheeted surface. However, unlike the scalar even-order case,
this surface need not be connected. It may decompose into several
components, reflecting invariant subspaces or special algebraic
properties of the potential. For example, a diagonal $2\times2$
Schrodinger potential gives two independent scalar Hill operators,
and the corresponding Lyapunov surface splits into two one-sheeted
components \cite{BBK06}.
More generally, for a diagonal $N\times N$
potential, the Lyapunov surface splits
into $N$ one-sheeted components \cite{CK06}.

The high-energy behavior is governed by the asymptotics of
the individual channels. For Schrodinger operators the multipliers
behave essentially as $e^{\pm i\sqrt{\lambda}}$, while
for Dirac operators they behave as $e^{\pm i\lambda}$,
with corrections determined by the matrix potential.
The branch points may be real or complex, and real branch points
can form endpoints of spectral gaps. In contrast to scalar
higher-order operators, the interaction between different
channels plays a decisive role in determining the sheet structure
and spectral multiplicities.

{\it First-order matrix operators associated with vector NLS.}
Korotyaev \cite{K24}, \cite{K25}
investigated the $3\times3$ Lax operator for the periodic vector nonlinear
Schrodinger equation. Here the natural multiplier surface is generically
three-sheeted, without reciprocal-pair reduction. An important result
is the precise characterization of its degeneration: the nontrivial
surface becomes two-sheeted exactly when the vector potential
has the form $v(x)=u(x){\bf e}$, with a constant unit vector ${\bf e}$.
In this case the full monodromy problem decomposes into
a two-dimensional subsystem and a separate scalar channel.
For smooth potentials, the high-energy branch points
are real and approach the points $\pi n$. The spectrum covers
the real line and consists of intervals of multiplicity
three separated by regions of multiplicity one.

{\it Comparison of analytical methods.} All these investigations rely
on monodromy asymptotics, characteristic discriminants,
and localization of branch points. For higher-order scalar operators,
a major technical difficulty is the coexistence of exponentially
growing and decaying fundamental solutions, even for large real spectral
parameters. Complex-plane asymptotics and separation of exponential modes
are therefore essential. For matrix Schrodinger and Dirac operators,
the oscillatory leading terms allow a more extensive use of conformal
spectral theory. The averaged quasimomentum, developed systematically
by Korotyaev \cite{K10}, provides conformal mappings, spectral estimates,
and trace formulas. This method has also proved effective
for vector NLS \cite{K25},
whereas its extension to general scalar higher-order operators
is substantially more difficult.

Numerous works are devoted to spectral asymptotics for third-order operators,
see \cite{BK25} and references therein, the book \cite{PP14},
see also the articles by Amour \cite{A99}, \cite{A01}, which discuss
some inverse problems.

The derivation of spectral asymptotics for boundary value problems
involving higher-order operators is rooted in Birkhoff's ideas.
Various methods for implementing these ideas have been developed.
The classic Birkhoff-Tamarkin-Naimark scheme can be found in Naimark's book
\cite{N67}. One of the difficulties lies in determining the asymptotic behavior
of the zeros of the characteristic determinant.
In the paper by Lidskii and Sadovnichii \cite{LS68}, this problem is considered
as a problem concerning the asymptotic
behavior of the zeros of a special entire function of exponential type.
Eastham \cite{E83} extends Birkhoff's idea
to a more general Liouville--Green form,
in which the leading coefficient depends on $x$.
Brown, Eastham, McCormack, and Evans \cite{BEME97}
apply the Birkhoff method to the two-term $n$-order operator.

Badanin and Korotyaev \cite{BK11}, \cite{BK12}, \cite{BK12x},
\cite{BK14}, \cite{BK25} extended and refined Birkhoff's method
for obtaining high-energy
spectral asymptotics of higher-order differential operators
with periodic coefficients, including operators with coefficients
of low regularity. Using asymptotic representations of fundamental
solutions and the monodromy matrix with controlled remainder estimates,
they derived precise asymptotics for Floquet multipliers, periodic and
antiperiodic eigenvalues, and branch points of the associated Riemann surfaces.
Our main contribution was not the introduction of a fundamentally new method,
but rather its rigorous development and application
to subtle questions concerning the spectral geometry
of even-order and third-order periodic operators.

In summary, the central structural distinction is that scalar even-order
operators possess connected, symmetry-reduced Lyapunov surfaces;
scalar odd-order operators generally retain the full number
of multiplier sheets; and matrix operators admit additional
decompositions or degeneracies determined by their internal structure.
These differences are reflected in the high-energy distribution
of branch points, spectral multiplicities, and the analytical methods
available for studying the corresponding Riemann surfaces.

\subsection{Organization of the paper}

Section 2 introduces the monodromy matrix and the discriminant and describes the multiplier curves for the unperturbed and constant-coefficient operators. In Section 3, we establish high-energy estimates for the monodromy matrix and Floquet multipliers, localize the zeros of the discriminant, and describe the multiplier curve away from the origin. These results yield Theorem 1.1. Section 4 is devoted to the analysis of the discriminant near zero and the proof of the low-energy asymptotics in Theorem 1.2.
In Section 5, we investigate the local structure of the multiplier curve using a rescaled cubic equation. Combining this analysis with the high-energy results, we obtain a complete description of the three-sheeted Riemann surface and prove Theorem 1.3. Section 6 develops refined Birkhoff asymptotics and derives sharp high-energy asymptotics for the ramifications in terms of Fourier coefficients, completing the proof of Theorem 1.4. Finally, the Appendix contains auxiliary estimates for the Floquet multipliers.


\begin{figure}
\tiny
\unitlength 0.6mm
\linethickness{0.4pt}
\ifx\plotpoint\undefined\newsavebox{\plotpoint}\fi 

\caption{\footnotesize a) The multipliers $z$-plane
and b) the corresponding Riemann surface $\cR$ for the
case $\gu$ is small, $ p_0>0$.
On the $z$-plane (fig.~a) we identify with each other
the corresponding edges of the slits connected in the figure
by curves with arrows: we identify the upper edge of the first slit
with the upper edge of the second slit, we identify the lower edge
of the first slit with the lower edge of the second slit.}
\lb{Figrs}
\end{figure}

\section{Monodromy Matrix and Model Multiplier Curves}
\setcounter{equation}{0}
\lb{SectM}

\subsection{Fundamental matrix and basic identities}
The fundamental matrix $X$, given by \er{deM}, satisfies the equation
\[
\lb{me1}
X'- \L X= -Q X,\qq X|_{x=0}=\1_3,
\]
where
\[
\lb{mu}
\L=\ma 0&1&0\\0 &0&1\\\l&0&0\am,\qq
 Q=\ma 0&0&0\\p&0&0\\q&p&0\am.
\]

Consider the unperturbed equation $y'''=\l y$. In this case,
$Q=0$ and the corresponding fundamental matrix $X_0$
has the form
$X_0=e^{x\L}$.
The matrix $\L$ has the eigenvalues
$z,\o z,\o^2 z$, where $\o,z$ are given by \er{S}.
Then the eigenvalues of the matrix $X_0$ have the form $e^{zx},e^{\o zx},e^{\o^2 zx}$.

The solution $X(x,\l),(x,\l)\in\R\ts\C$, to the problem \er{me1}
satisfies the integral equation
\[
\lb{iev}
X(x,\l)=X_0(x,\l)-\int_0^xX_0(x-s,\l)Q(s)X(s,\l)ds.
\]
Iterations in \er{iev} lead to the series
\[
\lb{evj}
X(x,\l)=\sum_{n\ge 0}X_n(x,\l),
\]
where $X_n$ are given by
\[
\lb{evj1}
X_n(x,\l)=-\int_0^xX_0(x-s,\l)Q(s)X_{n-1}(s,\l)ds,\qq n\ge 1.
\]
This series provides the following estimates of the fundamental matrix.

\begin{lemma}
\lb{T21}

i) The series \er{evj} converges absolutely
and uniformly on any bounded subset of
$\R_+\ts\C\ts\cH^2$.
Each matrix-valued function $X(x,\cdot),x\in\R_+$, is entire,
real on $\R$, and satisfies:
\[
\lb{2if}
\begin{aligned}
&|Z^{-1}X(x,\l)Z|\le e^{xa(\l)+b(x,\l)},\qq
a(\l)=\begin{cases}
\Re z,\ |z|\ge 1,\\
\ \ 1,\ \ \ |z|<1,
\end{cases}\!\!\!\!\!,\qq
b(x,\l)=\int_0^x\Big(\frac{2|p(s)|}{|z|_1}
+\frac{|q(s)|}{|z|_1^2}\Big)ds,
\\
&\big|Z^{-1}\big(X(x,\l)-\sum_{n=0}^{N-1}X_n(x,\l)\big)Z\big|\le
\frac{b^N(x,\l)}{N!}e^{xa(\l)+b(x,\l)},
\end{aligned}
\]
for all $(N,x,\l,\gu)\in\N\ts\R_+\ts\C\ts \cH^2$, where
$Z=\diag(1,|z|_1,|z|_1^2)$, $|z|_1=\max\{1,|z|\}$.
Moreover, each $X(x,\l,\cdot),(x,\l)\in\R_+\ts\C$
is analytic in $\cH^2$.

ii) Let $(x,\l,\gu)\in\R\ts\C\ts\cH^2$. Then
the matrix-valued functions $X$ satisfy
\[
\lb{simM}
X^\top(x,-\l,\gu_*) JX(x,\l,\gu)=J,\qqq
\]
\[
\lb{trm-1}
\Tr X^{-1}(x,\l,\gu)=\Tr X(x,-\l,\gu_*),
\]
\[
\lb{symMwtM}
M^\top(-\l,\gu_*) JM(\l,\gu)=J,
\]
where the monodromy matrix
$M$ is given by \er{defmm}, $\gu_*=(p,-q)$,
and
\[
\lb{defJs}
J=\ma 0&0&1\\0&-1&0\\1&0&0\am.
\]

\end{lemma}

\no {\bf Remark.}
1) We use the standard matrix operator norm
$|A|=\sup_{|h|=1}|Ah|,|h|^2=\sum_{j=1}^3|h_j|^2$.

2) If necessary, we explicitly state that a function depends
on $\gu$.

\medskip

\no {\bf Proof.}
The proof of the statement i) is standard, see, e.g., \cite{BK25}.
The statement ii) is proven in \cite{BK26}.~\BBox

\subsection{The unperturbed operator and its multiplier curve}
Consider the unperturbed case $\gu=0$.
The identity  $\L=z\cU \O\cU^{-1}$
implies that the monodromy matrix $M$ has the form
$$
M_0=e^{\L}=\cU e^{z\O}\cU^{-1},
$$
where
\[
\lb{4g.Om}
\O=\diag(\o,\o^2,1),
\]
\[
\lb{defmaZ}
\cU=\ma1&1&1\\\o z&\o^2 z&z \\
\o^2z^2&\o z^2&z^2\am.
\]
The matrix $M_0$ has the eigenvalues $e^{\o z},e^{\o^2 z},e^{z}$,
the discriminant $\varrho$, given by \er{r}, has the form
\[
\lb{ro0}
\varrho_0=(e^{\o z}-e^{\o^2 z})^2(e^{\o z}-e^{z})^2(e^{\o^2 z}-e^{z})^2
=-64\sin^2(\tf{\sqrt 3}{2}z)\sin^2(\tf{\sqrt 3}{2}\o z)
\sin^2(\tf{\sqrt 3}{2}\o^2z).
\]

The estimates $|\sin z|>{1\/4}e^{|\Im z|}$,
as $|z-\pi n|\ge{\pi\/4}$,
for all $n\in\Z$ (see \cite[Lm~2.1]{PT87}) give
\[
\lb{estsins}
\begin{aligned}
&\big|\sin(\tf{\sqrt 3}{2}z)\big|>\tf{1}{4}e^{{\sqrt 3 \/2}|\Im z|},\qq
\l\in\C\sm\cup_{n\ge 0}\cD_n,
\\
&\big|\sin(\tf{\sqrt 3}{2} \o z)\big|>\tf{1}{4}e^{{\sqrt 3 \/2}|\Im \o z|},\qq
\big|\sin(\tf{\sqrt 3}{2}\o^2 z)\big|>\tf{1}{4}e^{{\sqrt 3 \/2}|\Im \o^2 z|},\qq
\l\in\C\sm\cup_{n\ge 0}\cD_{-n}.
\end{aligned}
\]
Introduce the domains $\mD_j\ss\C_+,j=1,2,3$, by
\[
\lb{dmD}
\mD_1=\C_+\sm\cup_{n\in\{0\}\cup\N}\ol{\cD_n},\qq
\mD_2=\C_+\sm\cup_{n\in\Z}\ol{\cD_n},\qq
\mD_3=\C_+\sm\cup_{n\in\{0\}\cup\N}\ol{\cD_{-n}},
\]
and the domains
\[
\lb{defL+}
\begin{aligned}
 \mD_0=\{\l\in\C:|\l|>1\}\ss\C,\qq\mD_0^+=\{\l\in\C_+:|\l|>1\}\ss\C_+,
\\
\ol{\mD_0^+}=\{\l\in\C:|\l|\ge 1,\Im\l\ge 0\}.
\end{aligned}
\]

\begin{lemma}
i) The following estimates hold true:
\[
\lb{esteo-1}
|e^{(\o-1)z}-1|>\tf{1}{2},\qq \l\in\mD_0^+,
\]
\[
\lb{expo^2-1-1}
|e^{(\o^2-1) z}-1|>\tf{1}{2},\qq \l\in\mD_3,
\]
\[
\lb{estoo2up}
|e^{(\o-\o^2)z}-1|>\tf{1}{2},\qq \l\in\mD_1.
\]

ii) The function $\varrho_0$, given by \er{ro0}, satisfies
\[
\lb{asr0}
|\varrho_0(\l)|>e^{3\Re z+\sqrt3|\Im z|},\qq
\forall\ \ \l\in\C\sm\cup_{n\in\Z}\cD_n.
\]
\end{lemma}

\no {\bf Proof.}
i) Let $\l\in\mD_0^+$.
Using the identity $\o-1=-i\sqrt3\o^2$, the estimates \er{estsins}
and $\Im\o^2z\le 0$, we deduce that
$$
|e^{(\o-1)z}-1|=
|e^{-i\sqrt3\o^2z}-1|=2|e^{-i{\sqrt3\/2}\o^2z}||\sin(\tf{\sqrt 3}{2}\o^2z)|
>\tf{1}{2}|e^{-i{\sqrt3\/2}\o^2z}|e^{-{\sqrt3\/2}\Im\o^2z}=\tf{1}{2}.
$$
This yields \er{esteo-1}.

If $\l\in\mD_3$, then the estimates \er{estsins} give
$$
|e^{(\o^2-1) z}-1|=|e^{i\sqrt3\o z}-1|=2|e^{i{\sqrt3\/2}\o z}|
|\sin(\tf{\sqrt 3}{2}\o z)|
>\tf{1}{2}|e^{i{\sqrt3\/2}\o z}|e^{{\sqrt3\/2}\Im\o z}=\tf{1}{2},
$$
where we used $\o^2-1=i\sqrt3\o$ and $\Im\o z\ge 0$. This yields \er{expo^2-1-1}.

If $\l\in\mD_1$, then the identity $\o-\o^2=i\sqrt3$ and
 the estimates \er{estsins} imply
$$
|e^{(\o-\o^2)z}-1|=
|e^{i\sqrt3z}-1|=2|e^{i{\sqrt3\/2}z}||\sin(\tf{\sqrt 3}{2}z)|
>\tf{1}{2}|e^{i{\sqrt3\/2}z}|e^{{\sqrt3\/2}\Im z}=\tf{1}{2}.
$$
This yields \er{estoo2up}.

ii) The estimates \er{estsins} and the identity \er{ro0} imply
\[
\lb{er0bpr}
|\varrho_0(\l)|>e^{\sqrt 3 (|\Im z|+|\Im \o z|+|\Im \o^2 z|)}.
\]
Since $\arg z\in (-{\pi\/3},{\pi\/3}]$, we have $\Im(\o z)\Im(\o^2 z)<0$.
This yields
$$
|\Im \o z|+|\Im \o^2 z|=|\Im(\o-\o^2)z|=\sqrt3\Re z.
$$
The estimate \er{er0bpr} gives \er{asr0}.
~\BBox

\medskip

The definitions \er{S} yield
$$
\begin{aligned}
\Re(\o z)\le\Re(\o^2 z)\le\Re z,\qq \forall\ \ \l\in\C_+,
\\
\Re(\o^2 z)\le\Re(\o z)\le\Re z,\qq \forall\ \ \l\in\C_-.
\end{aligned}
$$
These estimates and the definition \er{indmult} give
\[
\lb{unpmul}
\begin{aligned}
\t_1^0(\l)=e^{\o z},\qq \t_2^0(\l)=e^{\o^2 z},\qq \t_3^0(\l)=e^{z},
\qq \l\in\C_+,
\\
\t_1^0(\l)=e^{\o^2 z},\qq \t_2^0(\l)=e^{\o z},\qq \t_3^0(\l)=e^{z},
\qq \l\in\C_-.
\end{aligned}
\]
These identities imply $|\t_1^0(\l)|<|\t_2^0(\l)|<|\t_3^0(\l)|$ for all
$\l\in\C\sm\R$ and
\[
\lb{slitstau0}
\begin{aligned}
\t_1^0(-\l+i0)=e^{-|z|}=\t_1^0(-\l-i0),\qq\t_3^0(\l+i0)=e^{z}=\t_3^0(\l-i0),\\
\t_1^0(\l+i0)=e^{\o z}=\t_2^0(\l-i0),\qq\t_2^0(\l+i0)=e^{\o^2z}=\t_1^0(\l-i0),\\
\t_3^0(-\l+i0)=e^{-\o^2|z|}=\t_2^0(-\l-i0),\qq
\t_2^0(-\l+i0)=e^{-\o|z|}=\t_3^0(-\l-i0),
\end{aligned}
\]
for all $\l>0$.
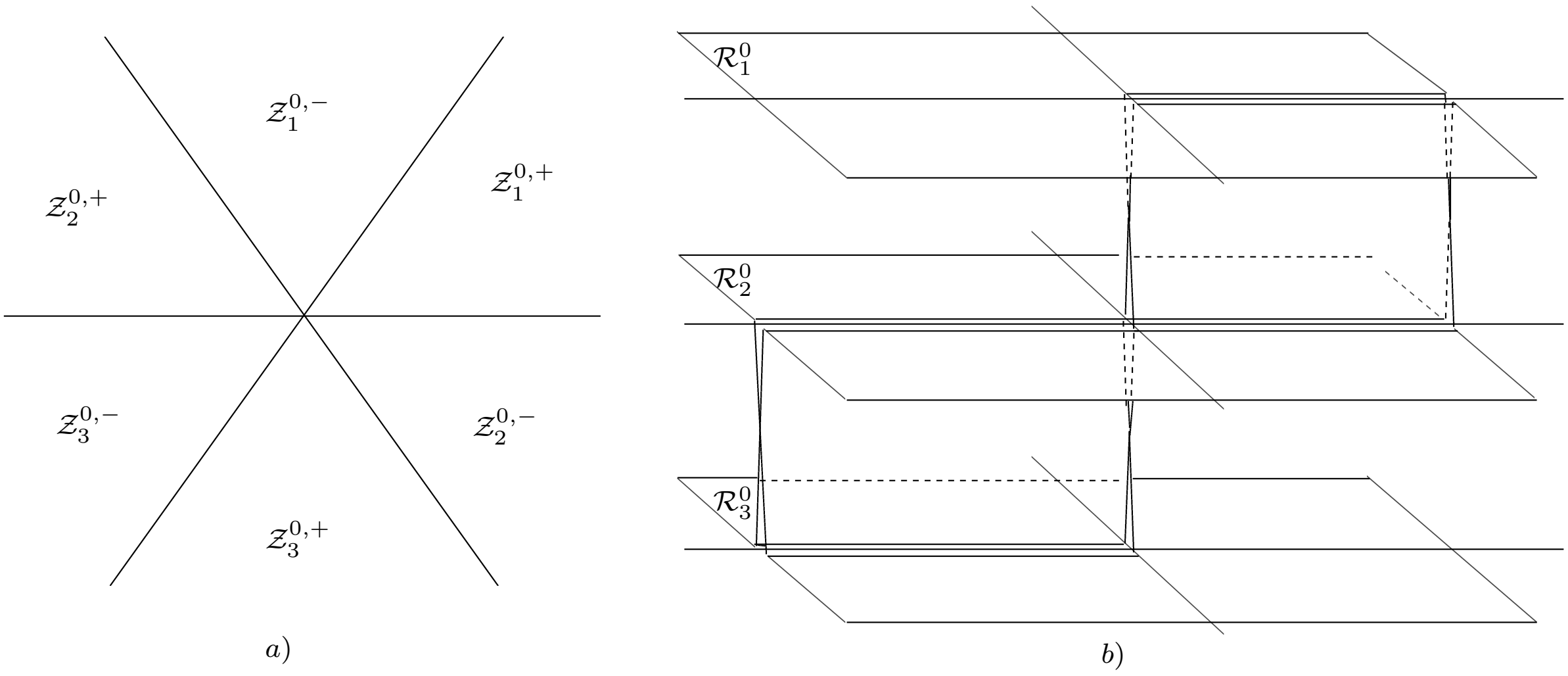
\begin{figure}
\tiny
\unitlength 0.6mm
\linethickness{0.4pt}
\ifx\plotpoint\undefined\newsavebox{\plotpoint}\fi 
\begin{picture}(268.779,105.665)(0,0)
\put(7.125,53.75){\line(1,0){100.1}}
\multiput(25,8.575)(.033729550102,.04702198364){1956}{\line(0,1){.04702198364}}
\multiput(90,8.575)(-.033729550102,.04702198364){1956}{\line(0,1){.04702198364}}
\put(53.25,-2.25){\makebox(0,0)[cc]{$a)$}}
\put(193.25,-3.25){\makebox(0,0)[cc]{$b)$}}
\put(94.225,76.175){\makebox(0,0)[cc]{$\cZ_1^{0,+}$}}
\put(56.525,87.875){\makebox(0,0)[cc]{$\cZ_1^{0,-}$}}
\put(17.525,70.975){\makebox(0,0)[cc]{}}
\put(19.475,71.95){\makebox(0,0)[cc]{$\cZ_2^{0,+}$}}
\put(21.425,35.55){\makebox(0,0)[cc]{$\cZ_3^{0,-}$}}
\put(56.525,16.375){\makebox(0,0)[cc]{$\cZ_3^{0,+}$}}
\put(91.3,35.225){\makebox(0,0)[cc]{$\cZ_2^{0,-}$}}
\put(121.279,14.665){\line(1,0){147.5}}
\put(121.279,52.415){\line(1,0){147.5}}
\put(121.279,90.165){\line(1,0){147.5}}
\multiput(179.529,30.165)(.03656462585,-.03373015873){882}{\line(1,0){.03656462585}}
\multiput(179.529,67.915)(.03656462585,-.03373015873){882}{\line(1,0){.03656462585}}
\multiput(179.529,105.665)(.03656462585,-.03373015873){882}{\line(1,0){.03656462585}}
\put(120.279,101.165){\line(1,0){115.75}}
\put(148.529,2.415){\line(1,0){115.75}}
\put(148.529,39.665){\line(1,0){115.75}}
\put(148.529,76.915){\line(1,0){115.75}}
\multiput(235.779,26.915)(.03920220083,-.03370013755){727}{\line(1,0){.03920220083}}
\multiput(120.029,101.415)(.03920220083,-.03370013755){727}{\line(1,0){.03920220083}}
\multiput(135.019,13.831)(-.03355932,.66313559){59}{\line(0,1){.66313559}}
\multiput(133.369,15.206)(.033,1.03571429){35}{\line(0,1){1.03571429}}
\multiput(120.096,26.579)(.038,-.0337084548){343}{\line(1,0){.038}}
\multiput(135.233,13.545)(.0393776435,-.0336586103){331}{\line(1,0){.0393776435}}
\multiput(235.931,100.999)(.0452013652,-.0337201365){293}{\line(1,0){.0452013652}}
\multiput(250.226,89.647)(.0376604278,-.0337245989){374}{\line(1,0){.0376604278}}
\multiput(120.307,64)(.0394553846,-.0336369231){325}{\line(1,0){.0394553846}}
\multiput(134.602,51.596)(.0391547278,-.033730659){349}{\line(1,0){.0391547278}}
\put(248.754,52.858){\line(0,1){0}}
\multiput(250.436,51.596)(.0392274052,-.0337084548){343}{\line(1,0){.0392274052}}
\put(120.156,26.656){\line(1,0){13.379}}
\put(120.453,63.967){\line(1,0){73.731}}
\multiput(238.858,61.222)(.0406008,-.0337311){17}{\line(1,0){.0406008}}
\multiput(240.238,60.075)(.0406008,-.0337311){17}{\line(1,0){.0406008}}
\multiput(241.619,58.928)(.0406008,-.0337311){17}{\line(1,0){.0406008}}
\multiput(242.999,57.781)(.0406008,-.0337311){17}{\line(1,0){.0406008}}
\multiput(244.379,56.634)(.0406008,-.0337311){17}{\line(1,0){.0406008}}
\multiput(245.76,55.487)(.0406008,-.0337311){17}{\line(1,0){.0406008}}
\multiput(247.14,54.341)(.0406008,-.0337311){17}{\line(1,0){.0406008}}
\multiput(133.534,15.359)(.2676,-.0298){5}{\line(1,0){.2676}}
\multiput(195.928,34.502)(.0323043,-.8854348){23}{\line(0,-1){.8854348}}
\multiput(195.928,34.353)(-.0323478,-.8143478){23}{\line(0,-1){.8143478}}
\put(195.128,90.953){\line(0,-1){.9936}}
\put(195.19,88.965){\line(0,-1){.9936}}
\put(195.253,86.978){\line(0,-1){.9936}}
\put(195.316,84.991){\line(0,-1){.9936}}
\put(195.378,83.004){\line(0,-1){.9936}}
\put(195.441,81.016){\line(0,-1){.9936}}
\put(195.503,79.029){\line(0,-1){.9936}}
\put(195.566,77.042){\line(0,-1){.9936}}
\put(195.629,75.055){\line(0,-1){.9936}}
\put(195.691,73.067){\line(0,-1){.9936}}
\multiput(195.793,72.292)(.033037,-.7652593){27}{\line(0,-1){.7652593}}
\put(196.615,89.317){\line(0,-1){.9605}}
\put(196.546,87.396){\line(0,-1){.9605}}
\put(196.477,85.475){\line(0,-1){.9605}}
\put(196.409,83.554){\line(0,-1){.9605}}
\put(196.34,81.633){\line(0,-1){.9605}}
\put(196.272,79.712){\line(0,-1){.9605}}
\put(196.203,77.791){\line(0,-1){.9605}}
\multiput(196.09,77.347)(-.0296,-1.546){5}{\line(0,-1){1.546}}
\multiput(248.889,90.874)(.0296,-.2676){5}{\line(0,-1){.2676}}
\put(248.819,89.466){\line(0,-1){.9719}}
\put(248.887,87.522){\line(0,-1){.9719}}
\put(248.956,85.578){\line(0,-1){.9719}}
\put(249.025,83.634){\line(0,-1){.9719}}
\put(249.093,81.69){\line(0,-1){.9719}}
\put(249.162,79.746){\line(0,-1){.9719}}
\put(249.23,77.803){\line(0,-1){.9719}}
\multiput(249.483,76.752)(.033037,-.9194444){27}{\line(0,-1){.9194444}}
\put(250.156,89.615){\line(0,-1){.972}}
\put(250.087,87.671){\line(0,-1){.972}}
\put(250.018,85.727){\line(0,-1){.972}}
\put(249.95,83.783){\line(0,-1){.972}}
\put(249.881,81.839){\line(0,-1){.972}}
\put(249.813,79.895){\line(0,-1){.972}}
\put(249.744,77.951){\line(0,-1){.972}}
\put(249.78,76.901){\line(0,-1){6.987}}
\put(249.562,69.547){\line(0,-1){.9531}}
\put(249.492,67.64){\line(0,-1){.9531}}
\put(249.422,65.734){\line(0,-1){.9531}}
\put(249.352,63.828){\line(0,-1){.9531}}
\put(249.282,61.922){\line(0,-1){.9531}}
\put(249.212,60.016){\line(0,-1){.9531}}
\put(249.142,58.109){\line(0,-1){.9531}}
\put(249.072,56.203){\line(0,-1){.9531}}
\put(249.002,54.297){\line(0,-1){.9531}}
\put(129.5,96.8){\makebox(0,0)[cc]{$\cR_1^0$}}
\put(129.5,59.785){\makebox(0,0)[cc]{$\cR_2^0$}}
\put(129.5,22.474){\makebox(0,0)[cc]{$\cR_3^0$}}
\put(133.93,26.18){\line(1,0){.9879}}
\put(135.906,26.18){\line(1,0){.9879}}
\put(137.881,26.18){\line(1,0){.9879}}
\put(139.857,26.18){\line(1,0){.9879}}
\put(141.833,26.18){\line(1,0){.9879}}
\put(143.809,26.18){\line(1,0){.9879}}
\put(145.785,26.18){\line(1,0){.9879}}
\put(147.76,26.18){\line(1,0){.9879}}
\put(149.736,26.18){\line(1,0){.9879}}
\put(151.712,26.18){\line(1,0){.9879}}
\put(153.688,26.18){\line(1,0){.9879}}
\put(155.664,26.18){\line(1,0){.9879}}
\put(157.639,26.18){\line(1,0){.9879}}
\put(159.615,26.18){\line(1,0){.9879}}
\put(161.591,26.18){\line(1,0){.9879}}
\put(163.567,26.18){\line(1,0){.9879}}
\put(165.543,26.18){\line(1,0){.9879}}
\put(167.518,26.18){\line(1,0){.9879}}
\put(169.494,26.18){\line(1,0){.9879}}
\put(171.47,26.18){\line(1,0){.9879}}
\put(173.446,26.18){\line(1,0){.9879}}
\put(175.422,26.18){\line(1,0){.9879}}
\put(177.397,26.18){\line(1,0){.9879}}
\put(179.373,26.18){\line(1,0){.9879}}
\put(181.349,26.18){\line(1,0){.9879}}
\put(183.325,26.18){\line(1,0){.9879}}
\put(185.301,26.18){\line(1,0){.9879}}
\put(187.276,26.18){\line(1,0){.9879}}
\put(189.252,26.18){\line(1,0){.9879}}
\put(191.228,26.18){\line(1,0){.9879}}
\put(193.204,26.18){\line(1,0){.9879}}
\put(196.5,26.5){\line(1,0){39.75}}
\put(196.68,63.68){\line(1,0){.9756}}
\put(198.631,63.68){\line(1,0){.9756}}
\put(200.582,63.68){\line(1,0){.9756}}
\put(202.533,63.68){\line(1,0){.9756}}
\put(204.485,63.68){\line(1,0){.9756}}
\put(206.436,63.68){\line(1,0){.9756}}
\put(208.387,63.68){\line(1,0){.9756}}
\put(210.338,63.68){\line(1,0){.9756}}
\put(212.289,63.68){\line(1,0){.9756}}
\put(214.241,63.68){\line(1,0){.9756}}
\put(216.192,63.68){\line(1,0){.9756}}
\put(218.143,63.68){\line(1,0){.9756}}
\put(220.094,63.68){\line(1,0){.9756}}
\put(222.046,63.68){\line(1,0){.9756}}
\put(223.997,63.68){\line(1,0){.9756}}
\put(225.948,63.68){\line(1,0){.9756}}
\put(227.899,63.68){\line(1,0){.9756}}
\put(229.85,63.68){\line(1,0){.9756}}
\put(231.802,63.68){\line(1,0){.9756}}
\put(233.753,63.68){\line(1,0){.9756}}
\put(235.704,63.68){\line(1,0){.9756}}
\put(195.5,91){\line(1,0){53.5}}
\put(197.25,89.25){\line(1,0){53.5}}
\put(133.25,53.25){\line(1,0){61.75}}
\put(135,51.25){\line(1,0){62.5}}
\put(195,53.25){\line(1,0){53.75}}
\put(196.75,51.25){\line(1,0){54.25}}
\put(133,15.5){\line(1,0){62}}
\put(135.25,13.5){\line(1,0){62.25}}
\put(196.68,50.93){\line(0,-1){.9583}}
\put(196.596,49.013){\line(0,-1){.9583}}
\put(196.513,47.096){\line(0,-1){.9583}}
\put(196.43,45.18){\line(0,-1){.9583}}
\put(196.346,43.263){\line(0,-1){.9583}}
\put(196.263,41.346){\line(0,-1){.9583}}
\multiput(196.5,39.5)(-.0333333,-.3833333){15}{\line(0,-1){.3833333}}
\put(194.93,52.93){\line(0,-1){.95}}
\put(194.996,51.03){\line(0,-1){.95}}
\put(195.063,49.13){\line(0,-1){.95}}
\put(195.13,47.23){\line(0,-1){.95}}
\put(195.196,45.33){\line(0,-1){.95}}
\put(195.263,43.43){\line(0,-1){.95}}
\put(195.33,41.53){\line(0,-1){.95}}
\put(195.396,39.63){\line(0,-1){.95}}
\multiput(195.75,39.5)(.03125,-.5625){8}{\line(0,-1){.5625}}
\multiput(195.75,70.25)(-.0333333,-1.0833333){15}{\line(0,-1){1.0833333}}
\end{picture}
\caption{\footnotesize a)  The multiplier $z$-plane
and b) the corresponding multiplier curve $\cR^0$ for the
unperturbed case
$\gu=0$. In this case $\t(\l)=e^{\l^{1\/3}}$.}
\lb{Figrsunp}
\end{figure}

The functions $\t_1^0,\t_2^0,\t_3^0$ constitute three branches of the analytic
function $\t^0$. It is an analytic function on the Riemann surface $\cR^0$
of the function $\l^{1\/3}$, see Fig.~\ref{Figrsunp}.
The identities \er{slitstau0} enforce
the following construction of the multiplier curve $\cR^0$.
We take three replicas $\cR_1^0,\cR_2^0$ and $\cR_3^0$
of the slitted complex plane:
$$
\cR_1^0=\C\sm[0,+\iy),\qq \cR_2^0=\C\sm(-\iy,+\iy),\qq \cR_3^0=\C\sm(-\iy,0].
$$
We attach the upper (lower) edge of the slit $[0,+\iy)$ on the sheet $\cR_1^0$
to the lower (upper) edge of the same slit on the sheet $\cR_2^0$.
Similarly, the sheets $\cR_2^0$ and $\cR_3^0$ of the surface $\cR^0$
are attached along the slits $(-\iy,0]$.
The simple parametrization of the surface $\cR^0$ is given
by the analytical mapping $\cZ$ having
the form $\cZ(\l)=\l^{1\/3},\l\in\cR_0$. Then we have $\cZ(\cR^0)=\C$,
moreover, $\cZ(\cR_j^{0,\pm})=\cZ_j^{0,\pm},j=1,2,3$, where $\cR_j^{0,\pm}$
is a part of the sheet $\cR_j^0$ over $\C_\pm$, and $\cZ_j^{0,\pm}$
is the sector shown in Fig.~\ref{Figrsunp}~a).

\subsection{Constant-coefficient operators}
\lb{Sectcc}
Consider the operator $\cL$ with the constant $p\in\R,p\ne 0$, and $q=0$.
The equation
$$
y'''+2py'=\l y,\qq \l\in\C,
$$
has the solutions $e^{k_j x},j=1,2,3$,
where $k_j=k_j(\l)$ are three zeros of the cubic equation
\[
\lb{cecc}
k^3+2pk=\l.
\]
Three functions $k_j(\l)$
constitute the function $k(\l)$ analytic on a three-sheeted
Riemann surface. The function $-ik(\l)$ is the quasi-momentum.
The multipliers have the form $\t_j=e^{k_j},j=1,2,3$.
These identities and the definition \er{indmult}
imply $\Re k_1\le\Re k_2\le\Re k_3$ for all $\l\in\C$.
Moreover, $k_j(\ol\l)=\ol k_j(\l)$ for all $j=1,2,3,\l\in\C$.

\begin{proposition}
\lb{Propcc}
 Let $q=0,p\in\R\sm\{0\}$. Then

i) The ramifications $r_n^\pm$ have the form
\[
\lb{ramcc}
r_0^\pm=\pm2(\tf{2}{3})^{3\/2}(-p)^{3\/2},\qq
r_n^+=r_n^-=\sqrt2(\tf{2}{3})^{3\/2}\big(2(\pi n)^2-p\big)\big((\pi n)^2-2p\big)^{1\/2},
\qq r_{-n}^\pm=-r_n^{\pm},\qq n\in\N,
\]
the  zeros $r_0^\pm$ of the function $\varrho$ are simple,
the other zeros have multiplicity two.
The eigenvalues $\m_n$ of the three-point problem satisfy
$\m_n=r_n^+=r_n^-$ for all $n\in\Z\sm\{0\}$.

ii) Each function $k_j,j=1,2,3$, satisfying Eq.~\er{cecc},
is analytic on the domain $\cR_j^c$, where
\[
\lb{defcR123c}
\cR_1^c=\C\sm(\G_{12}^c\cup\G_{13}^c),\qq
\cR_2^c=\C\sm(\G_{12}^c\cup\G_{13}^c\cup\G_{23}^c),
\qq \cR_3^c=\C\sm(\G_{13}^c\cup\G_{23}^c),
\]
the curves $\G_{12}^c,\G_{23}^c$, and $\G_{13}^c$ in $\C$ are given by
\[
\lb{defGa123c}
\G_{12}^c=\ca [r_0^+,+\iy), & p<0\\ [0,+\iy), & p>0\ac,\qq
\G_{23}^c=\ca(-\iy,r_0^-], & p<0\\(-\iy,0], & p>0\ac,
\qq
\G_{13}^c=\ca\es,&  p<0\\ [r_0^-,r_0^+],&  p>0\ac.
\]
Moreover, $\Re k_1(\l)<\Re k_2(\l)<\Re k_3(\l)$ for all
$\l\in\C\sm(\G_{12}^c\cup\G_{13}^c\cup\G_{23}^c)$ and
\[
\lb{k123}
\begin{aligned}
k_1(\l\pm i0)=k_2(\l\mp i0),\ \
\forall\ \ \l\in\G_{12}^c,
\qq
k_2(\l\pm i0)=k_3(\l\mp i0),\ \
\forall\ \ \l\in\G_{23}^c,
\\
k_1(\l\pm 0)=k_3(\l\mp 0),\qq
\forall\ \ \l\in\G_{13}^c,\qq
k_1(- 0)=k_3(+ 0).
\end{aligned}
\]

iii) Each multiplier $\t_j,j=1,2,3$
is analytic on the domain $\cR_j^c$.
Moreover, $|\t_1(\l)|<|\t_2(\l)|<|\t_3(\l)|$ for all
$\l\in\C\sm(\G_{12}^c\cup\G_{13}^c\cup\G_{23}^c)$ and
\[
\lb{tgluep}
\begin{aligned}
\t_1(\l\pm i0)=\t_2(\l\mp i0),\ \
\forall\ \ \l\in\G_{12}^c,
\qq
\t_2(\l\pm i0)=\t_3(\l\mp i0),\ \
\forall\ \ \l\in\G_{23}^c,
\\
\t_1(\l\pm 0)=\t_3(\l\mp 0),\qq
\forall\ \ \l\in\G_{13}^c,\qq
\t_1(- 0)=\t_3(+ 0).
\end{aligned}
\]
\end{proposition}

\no {\bf Proof.} i) Let $\l$ be a ramification. Then
there is a multiple multiplier,
therefore, $k_j=k_\ell+i2\pi n$ for some $j,\ell=1,2,3,n\in\Z$.
Eliminating $k$ from the equations
$$
k^3+2pk=\l,\qq (k+i2\pi n)^3+2p(k+i2\pi n)=\l,
$$
we obtain \er{ramcc}.

The discriminant $\varrho$ has the form
$$
\varrho=(e^{k_1}-e^{k_2})^2(e^{k_1}-e^{k_3})^2(e^{k_2}-e^{k_3})^2
=64\sh^2\big(\tf{1}{2}(k_1-k_2)\big)\sh^2\big(\tf{1}{2}(k_1-k_3)\big)
\sh^2\big(\tf{1}{2}(k_2-k_3)\big).
$$
The zeros $r_n^\pm,n\in\Z$,
of the function $\varrho$ are given by \er{ramcc}.
The boundary conditions $y(0)=y(1)=y(2)=0$ and the representation
$y(x)=C_1e^{k_1x}+C_2e^{k_2x}+C_3e^{k_3x}$ give that the eigenvalues
of the three-point problem are zeros of the function
$$
\begin{aligned}
\det\ma 1&1&1\\e^{k_1}&e^{k_2}&e^{k_3}\\e^{2k_1}&e^{2k_2}&e^{2k_3}\am
=-(e^{k_1}-e^{k_2})(e^{k_1}-e^{k_3})(e^{k_2}-e^{k_3})
\\
=-8\sh\big(\tf{1}{2}(k_1-k_2)\big)\sh\big(\tf{1}{2}(k_1-k_3)\big)
\sh\big(\tf{1}{2}(k_2-k_3)\big).
\end{aligned}
$$
Therefore, the eigenvalues $\m_n$ of the three-point problem satisfy
$\m_n=r_n^+=r_n^-$, $n\in\Z\sm\{0\}$.

ii)
Assume that there are two solutions $a+ib$ and $a+ic$,
$a,b,c\in\R$, to Eq.~\er{cecc} with the same real part $a$. Then we have
$$
(a+ib)^3+2p(a+ib)=\l,\qq (a+ic)^3+2p(a+ic)=\l.
$$
Subtracting the second equation from the first one gives
$(a+ib)^2+(a+ib)(a+ic)+(a+ic)^2+2p=0$, which yields
$$
3a^2-(b^2+bc+c^2)+2p=0,\qq a(b+c)=0.
$$
If $a\ne 0$, then $b+c=0$, which yields $3a^2-b^2+2p=0$ and
$$
\Im\l=\Im\big((a+ib)^3+2p(a+ib)\big)=b(3a^2-b^2+2p)=0.
$$
If $a=0$, then two solutions $a+ib$ and $a+ic$ to Eq.~\er{cecc}
are pure imaginary. Since the sum of the three solutions is zero,
the third solution must also be pure imaginary.
Since $\l$ is
a product of the solutions, $\l=i\eta$ is also pure imaginary.
Thus,  $\Re k_1<\Re k_2<\Re k_3$ for all $\l\in\C\sm(\R\cup i\R)$.

a) Let $p>0$. The equation $2py-y^3=\eta,k=iy$
has three real solutions only if
$\eta\in[-\eta_0,\eta_0]$, where
$\eta_0=2({2p\/3})^{3\/2}$.
Then Eq.~\er{cecc} with the pure imaginary $\l$
has three pure imaginary solution
only if $\l\in[r_0^-,r_0^+]$. Therefore,
$\Re k_1(\l)<\Re k_2(\l)<\Re k_3(\l)$ for all
$\l\in\C\sm(\R\cup[r_0^-,r_0^+])$.

b) Let $p<0$. Then, the equation $2py-y^3=\eta$ has exactly one real
solution. Therefore, $\Re k_1(\l)<\Re k_2(\l)<\Re k_3(\l)$ for all
$\l\in\C\sm\R$.
Moreover, if $\l\in(r_0^-,r_0^+)$, then all solutions to Eq.~\er{cecc}
are real and distinct.
Then  $\Re k_1(\l)<\Re k_2(\l)<\Re k_3(\l)$ for all
$\l\in\C\sm\big((-\iy,r_0^-]\cup[r_0^+,+\iy)\big)$.

iii) Let $r$ be a solution to Eq.~\er{cecc} which is real
for real $\l$. Using the identity
$k^3+2pk-\l=(k-r)(k^2+rk+r^2+2p)$ we obtain that
the other solutions have the form
$$
k_\pm=-\tf{r}{2}\pm\tf{i}{2}\sqrt{3r^2+8p}.
$$

a)  Let $p>0$ and $\l\in\R$. Then Eq.~\er{cecc}
has a unique real solution $r$, moreover, $r>0$, if $\l>0$, and
$r<0$, if $\l<0$.
Let, in addition, $\epsilon>0$ be small. Then
$$
r(\l+i\epsilon)=r(\l)+{i\epsilon\/3r^2(\l)+2p}+O(\epsilon^2),
$$
$$
k_\pm(\l+i\epsilon)=k_\pm(\l)-{\epsilon\/2(3r^2(\l)+2p)}
\Big(i\pm{3r(\l)\/\sqrt{3r^2(\l)+8p}}\Big)+O(\epsilon^2),\qq
\sqrt{3r^2(\l)+8p}>0.
$$
This yields
$$
\Re k_\pm(\l+i\epsilon)
=\Re k_\pm(\l)\mp{3\epsilon r(\l)\/2(3r^2(\l)+2p)\sqrt{3r^2(\l)+8p}}+O(\epsilon^2).
$$
Similarly,
$$
\Re k_\pm(\l-i\epsilon)
=\Re k_\pm(\l)\pm{3\epsilon r(\l)\/2(3r^2(\l)+2p)\sqrt{3r^2(\l)+8p}}+O(\epsilon^2).
$$

If $\l>0$, then $r=\Re r>0$, $\Re k_\pm=-{r\/2}<0$. The definition
\er{indmult} gives $k_3=r$ is real and
$$
k_1(\l+i0)=k_+(\l+i0),\ \
k_2(\l+i0)=k_-(\l+i0),\ \
k_1(\l-i0)=k_-(\l-i0),\ \
k_2(\l-i0)=k_+(\l-i0).
$$
If $\l<0$, then $r=\Re r<0$, $\Re k_\pm=-{r\/2}>0$. The definition
\er{indmult} gives $k_1=r$ is real
and
$$
k_3(\l+i0)=k_+(\l+i0),\ \
k_2(\l+i0)=k_-(\l+i0),\ \
k_3(\l-i0)=k_-(\l-i0),\ \
k_2(\l-i0)=k_+(\l-i0).
$$
This yields
\[
\lb{gluerealp>0}
\begin{aligned}
k_1(\l\pm i0)=k_2(\l\mp i0),\qq k_3(\l+i0)=k_3(\l-i0),\qq\l>0,
\\
k_1(\l+i0)=k_1(\l-i0),\qq k_3(\l\pm i0)=k_2(\l\mp i0),\qq\l<0,
\end{aligned}
\]

Let $\l=i\eta,k(\l)=iy(\eta)$, for all $\l\in\C$.
Let $\l\in (r_0^-,r_0^+)$, then
$\eta\in(-\eta_0,\eta_0)$. The equation
$-y^3+2py=\eta$ has three distinct real solutions
$y_1(\eta)<y_2(\eta)<y_3(\eta)$.
Let $\epsilon>0$ be small enough. Then
$$
y_j(\eta\mp i\epsilon)=y_j(\eta)\mp {i\epsilon\/2p-3y_j^2(\eta)}+O(\epsilon^2).
$$
This yields
\[
\lb{Rek++}
\Re k(\l\pm\epsilon)=-\Im y_j(\eta\mp i\epsilon)=\pm{\epsilon\/2p-3y_j^2(\eta)}+O(\epsilon^2).
\]

Let $\l\in(0,r_0^+)$.
Then $\eta\in(0,\eta_0)$ and
$$
y_1(\eta)<-\sqrt{2p}<0<y_2(\eta)<\sqrt{\tf{2p}{3}}<y_3(\eta)<\sqrt{2p}.
$$
This yields
$$
2p-3y_1^2(\eta)<2p-3y_3^2(\eta)<0<2p-3y_2^2(\eta),
$$
which gives
$$
{1\/2p-3y_3^2(\eta)}<{1\/2p-3y_1^2(\eta)}<0<{1\/2p-3y_2^2(\eta)}.
$$
The identity \er{Rek++} and the conditions $\Re k_1\le\Re k_2\le\Re k_3$ imply
$$
\begin{aligned}
k_1(\l+0)=iy_3(\eta),\qq k_2(\l+0)=iy_1(\eta),\qq k_3(\l+0)=iy_2(\eta),
\\
k_1(\l-0)=iy_2(\eta),\qq k_2(\l-0)=iy_1(\eta),\qq k_3(\l-0)=iy_3(\eta).
\end{aligned}
$$
These identities imply
\[
\lb{glueimp>0+}
k_1(\l\pm 0)=k_3(\l\mp 0),\qq k_2(\l+0)=k_2(\l-0),\qq
\l\in(0,r_0^+).
\]

Let $\l\in(r_0^-,0)$.
Then $\eta\in(-\eta_0,0)$ and
$$
-\sqrt{2p}<y_1(\eta)<-\sqrt{\tf{2p}{3}}<y_2(\eta)<0<\sqrt{2p}<y_3(\eta).
$$
This yields
$$
2p-3y_3^2(\eta)<2p-3y_1^2(\eta)<0<2p-3y_2^2(\eta),
$$
which gives
$$
{1\/2p-3y_1^2(\eta)}<{1\/2p-3y_3^2(\eta)}<0<{1\/2p-3y_2^2(\eta)}.
$$
The identity \er{Rek++} and the conditions $\Re k_1\le\Re k_2\le\Re k_3$ imply
$$
\begin{aligned}
k_1(\l+0)=iy_1(\eta),\qq k_2(\l+0)=iy_3(\eta),\qq k_3(\l+0)=iy_2(\eta),
\\
k_1(\l-0)=iy_2(\eta),\qq k_2(\l-0)=iy_3(\eta),\qq k_3(\l-0)=iy_1(\eta).
\end{aligned}
$$
These identities imply
\[
\lb{glueimp>0-}
k_1(\l\pm 0)=k_3(\l\mp 0),\qq k_2(\l+0)=k_2(\l-0),\qq
\l\in(r_0^-0).
\]

Let $\l=0$.
Then $\eta=0$ and $-\sqrt{2p}=y_1(\eta)<y_2(\eta)=0<\sqrt{2p}=y_3(\eta)$.
This yields
$$
2p-3y_3^2(\eta)=2p-3y_1^2(\eta)=-4p<0<2p-3y_2^2(\eta)=2p,
$$
which gives
$$
{1\/2p-3y_1^2(\eta)}={1\/2p-3y_3^2(\eta)}=-{1\/4p}<0<{1\/2p-3y_2^2(\eta)}
={1\/2p}.
$$
The identity \er{Rek++} and the conditions $\Re k_1\le\Re k_2\le\Re k_3$ imply
\[
\lb{glueimp>0=}
k_3(\l+0)=iy_2(\eta),
\qq
k_1(\l-0)=iy_2(\eta).
\]

b)   Let $p<0$ and $\l\in(-\iy,r_0^-)\cup(r_0^+,+\iy)$. Then Eq.~\er{cecc}
has one real and two non-real solutions. Repeating the arguments from the proof
of \er{gluerealp>0} we obtain
\[
\lb{gluerealp<0}
\begin{aligned}
k_1(\l\pm i0)=k_2(\l\mp i0),\qq k_3(\l+i0)=k_3(\l-i0),
\qq\l\in(r_0^+,+\iy),
\\
k_1(\l+i0)=k_1(\l-i0),\qq k_3(\l\pm i0)=k_2(\l\mp i0),
\qq\l\in(-\iy,r_0^-).
\end{aligned}
\]
Together with the definitions \er{defGa123c},
the identities \er{gluerealp>0},  \er{glueimp>0+}, \er{glueimp>0-},
\er{glueimp>0=}, and
\er{gluerealp<0} give \er{k123}.

iv) The identity $\t_j=e^{k_j}$ and
the identities \er{k123} give \er{tgluep}.~\BBox

\medskip

If $p<0$, then $r_0^\pm$ are real and $r_0^-<0<r_0^+$. If $p>0$,
then $r_0^\pm$ are imaginary and $r_0^\pm\in\C_\pm$.
The interval $(r_0^-,r_0^+)$ of the real or imaginary axis is a ``pseudo-gap''.
The first identity in \er{ramcc} recovers $p$ by
the length $|r_0^+-r_0^-|$ of the ``pseudo-gap'':
$$
|p|=\tf{3}{4\sqrt[3]{2}}|r_0^+-r_0^-|^{2\/3}.
$$

The multiplier curve is constructed
using formulas \er{tgluep}.
It is shown in Fig.~\ref{Figrsconst+} and  Fig.~\ref{Figrsconst-}.

\begin{figure}[t]
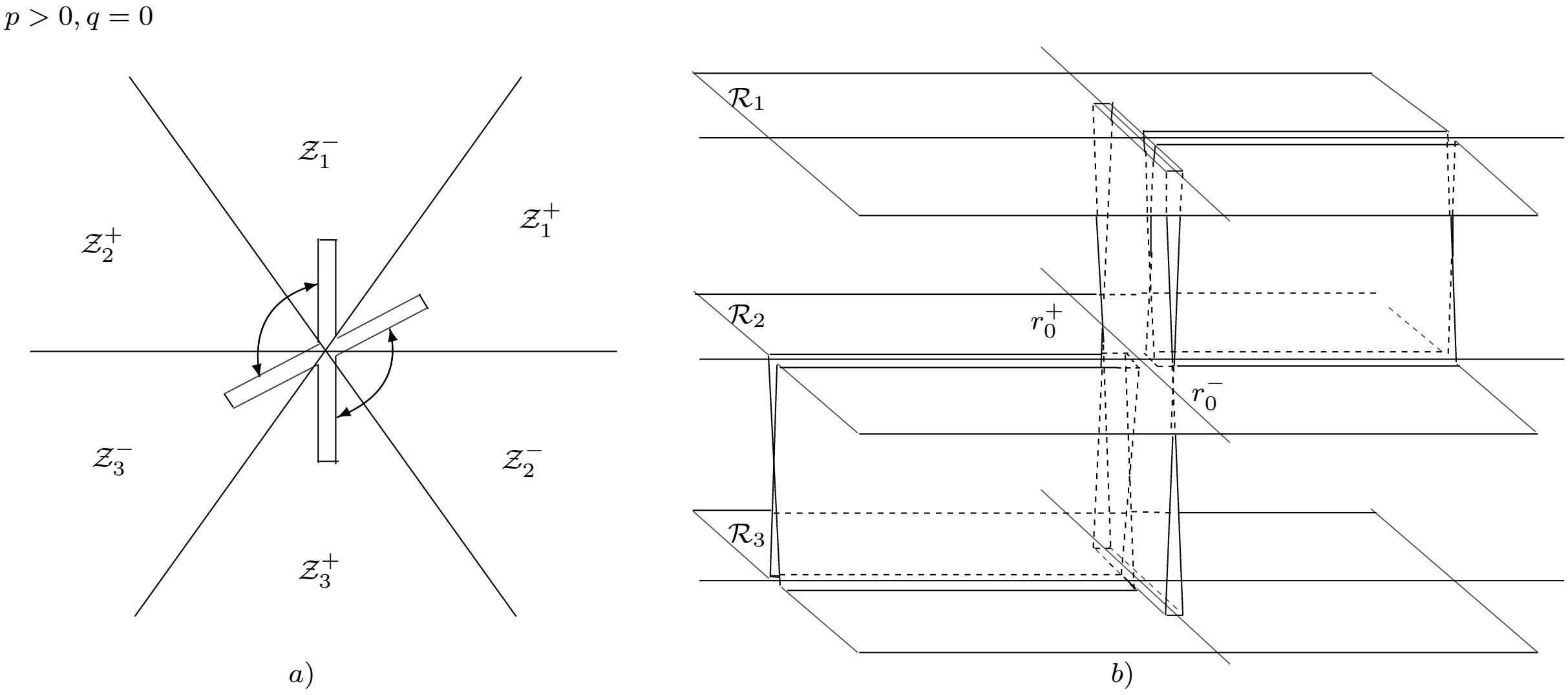

\tiny
\unitlength 0.6mm
\linethickness{0.4pt}
\ifx\plotpoint\undefined\newsavebox{\plotpoint}\fi 

\caption{\footnotesize a) The multipliers $z$-plane
and b) the corresponding multiplier curve $\cR$ for the
constant $p>0$ and $q=0$.
On the $z$-plane (fig.~a) we identify with each other
the corresponding edges of the slits connected in the figure
by curves with arrows: we identify the left edge of the first slit
with the left edge of the second slit, we identify the right edge
of the first slit with the right edge of the second slit.
}
\lb{Figrsconst+}
\end{figure}

\begin{figure}[t]
\tiny
\unitlength 0.6mm
\linethickness{0.4pt}
\ifx\plotpoint\undefined\newsavebox{\plotpoint}\fi 
\begin{picture}(267.529,111.75)(0,0)
\put(5.875,55.75){\line(1,0){100.1}}
\multiput(23.75,10.575)(.033729550102,.04702198364){1956}{\line(0,1){.04702198364}}
\multiput(88.75,10.575)(-.033729550102,.04702198364){1956}{\line(0,1){.04702198364}}
\put(14,111.75){\makebox(0,0)[cc]{$p<0,q=0$}}
\put(92.975,78.175){\makebox(0,0)[cc]{$\cZ_1^{+}$}}
\put(55.275,89.875){\makebox(0,0)[cc]{$\cZ_1^{-}$}}
\put(16.275,72.975){\makebox(0,0)[cc]{}}
\put(18.225,73.95){\makebox(0,0)[cc]{$\cZ_2^{+}$}}
\put(20.175,37.55){\makebox(0,0)[cc]{$\cZ_3^{-}$}}
\put(55.275,18.375){\makebox(0,0)[cc]{$\cZ_3^{+}$}}
\put(90.05,37.225){\makebox(0,0)[cc]{$\cZ_2^{-}$}}
\put(120.029,16.665){\line(1,0){147.5}}
\put(120.029,54.415){\line(1,0){147.5}}
\put(120.029,92.165){\line(1,0){147.5}}
\multiput(178.279,32.165)(.03656462585,-.03373015873){882}{\line(1,0){.03656462585}}
\multiput(178.279,69.915)(.03656462585,-.03373015873){882}{\line(1,0){.03656462585}}
\multiput(178.279,107.665)(.03656462585,-.03373015873){882}{\line(1,0){.03656462585}}
\put(119.029,103.165){\line(1,0){115.75}}
\put(147.279,4.415){\line(1,0){115.75}}
\put(147.279,41.665){\line(1,0){115.75}}
\put(147.279,78.915){\line(1,0){115.75}}
\multiput(234.529,28.915)(.03920220083,-.03370013755){727}{\line(1,0){.03920220083}}
\multiput(118.779,103.415)(.03920220083,-.03370013755){727}{\line(1,0){.03920220083}}
\multiput(133.769,15.831)(-.03355932,.66313559){59}{\line(0,1){.66313559}}
\multiput(132.119,17.206)(.033,1.03571429){35}{\line(0,1){1.03571429}}
\multiput(118.846,28.579)(.038,-.0337084548){343}{\line(1,0){.038}}
\multiput(133.983,15.545)(.0393776435,-.0336586103){331}{\line(1,0){.0393776435}}
\multiput(234.681,102.999)(.0452013652,-.0337201365){293}{\line(1,0){.0452013652}}
\multiput(248.976,91.647)(.0376604278,-.0337245989){374}{\line(1,0){.0376604278}}
\multiput(119.057,66)(.0394553846,-.0336369231){325}{\line(1,0){.0394553846}}
\multiput(133.352,53.596)(.0391547278,-.033730659){349}{\line(1,0){.0391547278}}
\put(247.504,54.858){\line(0,1){0}}
\multiput(249.186,53.596)(.0392274052,-.0337084548){343}{\line(1,0){.0392274052}}
\put(118.906,28.656){\line(1,0){13.379}}
\put(119.203,65.967){\line(1,0){73.731}}
\multiput(237.608,63.222)(.0406008,-.0337311){17}{\line(1,0){.0406008}}
\multiput(238.988,62.075)(.0406008,-.0337311){17}{\line(1,0){.0406008}}
\multiput(240.369,60.928)(.0406008,-.0337311){17}{\line(1,0){.0406008}}
\multiput(241.749,59.781)(.0406008,-.0337311){17}{\line(1,0){.0406008}}
\multiput(243.129,58.634)(.0406008,-.0337311){17}{\line(1,0){.0406008}}
\multiput(244.51,57.487)(.0406008,-.0337311){17}{\line(1,0){.0406008}}
\multiput(245.89,56.341)(.0406008,-.0337311){17}{\line(1,0){.0406008}}
\multiput(132.284,17.359)(.2676,-.0298){5}{\line(1,0){.2676}}
\multiput(183.428,36.502)(.0323043,-.8854348){23}{\line(0,-1){.8854348}}
\multiput(183.428,36.353)(-.0323478,-.8143478){23}{\line(0,-1){.8143478}}
\put(205.628,92.953){\line(0,-1){.9936}}
\put(205.69,90.965){\line(0,-1){.9936}}
\put(205.753,88.978){\line(0,-1){.9936}}
\put(205.816,86.991){\line(0,-1){.9936}}
\put(205.878,85.004){\line(0,-1){.9936}}
\put(205.941,83.016){\line(0,-1){.9936}}
\put(206.003,81.029){\line(0,-1){.9936}}
\put(206.066,79.042){\line(0,-1){.9936}}
\put(206.129,77.055){\line(0,-1){.9936}}
\put(206.191,75.067){\line(0,-1){.9936}}
\multiput(206.293,74.292)(.033037,-.7652593){27}{\line(0,-1){.7652593}}
\put(207.115,91.317){\line(0,-1){.9605}}
\put(207.046,89.396){\line(0,-1){.9605}}
\put(206.977,87.475){\line(0,-1){.9605}}
\put(206.909,85.554){\line(0,-1){.9605}}
\put(206.84,83.633){\line(0,-1){.9605}}
\put(206.772,81.712){\line(0,-1){.9605}}
\put(206.703,79.791){\line(0,-1){.9605}}
\multiput(206.59,79.347)(-.0296,-1.546){5}{\line(0,-1){1.546}}
\multiput(247.639,92.874)(.0296,-.2676){5}{\line(0,-1){.2676}}
\put(247.569,91.466){\line(0,-1){.9719}}
\put(247.637,89.522){\line(0,-1){.9719}}
\put(247.706,87.578){\line(0,-1){.9719}}
\put(247.775,85.634){\line(0,-1){.9719}}
\put(247.843,83.69){\line(0,-1){.9719}}
\put(247.912,81.746){\line(0,-1){.9719}}
\put(247.98,79.803){\line(0,-1){.9719}}
\multiput(248.233,78.752)(.033037,-.9194444){27}{\line(0,-1){.9194444}}
\put(248.906,91.615){\line(0,-1){.972}}
\put(248.837,89.671){\line(0,-1){.972}}
\put(248.768,87.727){\line(0,-1){.972}}
\put(248.7,85.783){\line(0,-1){.972}}
\put(248.631,83.839){\line(0,-1){.972}}
\put(248.563,81.895){\line(0,-1){.972}}
\put(248.494,79.951){\line(0,-1){.972}}
\put(248.53,78.901){\line(0,-1){6.987}}
\put(248.312,71.547){\line(0,-1){.9531}}
\put(248.242,69.64){\line(0,-1){.9531}}
\put(248.172,67.734){\line(0,-1){.9531}}
\put(248.102,65.828){\line(0,-1){.9531}}
\put(248.032,63.922){\line(0,-1){.9531}}
\put(247.962,62.016){\line(0,-1){.9531}}
\put(247.892,60.109){\line(0,-1){.9531}}
\put(247.822,58.203){\line(0,-1){.9531}}
\put(247.752,56.297){\line(0,-1){.9531}}
\put(128.25,98.8){\makebox(0,0)[cc]{$\cR_1$}}
\put(128.25,61.785){\makebox(0,0)[cc]{$\cR_2$}}
\put(128.25,24.474){\makebox(0,0)[cc]{$\cR_3$}}
\put(184.18,52.93){\line(0,-1){.9583}}
\put(184.096,51.013){\line(0,-1){.9583}}
\put(184.013,49.096){\line(0,-1){.9583}}
\put(183.93,47.18){\line(0,-1){.9583}}
\put(183.846,45.263){\line(0,-1){.9583}}
\put(183.763,43.346){\line(0,-1){.9583}}
\multiput(184,41.5)(-.0333333,-.3833333){15}{\line(0,-1){.3833333}}
\put(182.43,54.93){\line(0,-1){.95}}
\put(182.496,53.03){\line(0,-1){.95}}
\put(182.563,51.13){\line(0,-1){.95}}
\put(182.63,49.23){\line(0,-1){.95}}
\put(182.696,47.33){\line(0,-1){.95}}
\put(182.763,45.43){\line(0,-1){.95}}
\put(182.83,43.53){\line(0,-1){.95}}
\put(182.896,41.63){\line(0,-1){.95}}
\multiput(183.25,41.5)(.03125,-.5625){8}{\line(0,-1){.5625}}
\multiput(206.25,72.25)(-.0333333,-1.0833333){15}{\line(0,-1){1.0833333}}
\put(206,93){\line(1,0){41.5}}
\put(207.75,90.75){\line(1,0){41.75}}
\put(205.75,55.25){\line(1,0){41.5}}
\put(207.5,53.5){\line(1,0){41.75}}
\put(132,17.5){\line(1,0){51}}
\put(134,15.25){\line(1,0){50.5}}
\put(132,55.25){\line(1,0){50.5}}
\put(134,53.25){\line(1,0){50}}
\multiput(206,92.75)(.03365385,-.03365385){52}{\line(0,-1){.03365385}}
\multiput(205.75,55.5)(.03365385,-.03846154){52}{\line(0,-1){.03846154}}
\multiput(182.75,55.25)(.03846154,-.03365385){52}{\line(1,0){.03846154}}
\multiput(183,17.5)(.03358209,-.03731343){67}{\line(0,-1){.03731343}}
\put(203.5,96.25){\makebox(0,0)[cc]{$r_0^+$}}
\put(179,59){\makebox(0,0)[cc]{$r_0^-$}}
\put(56,57){\line(1,0){17.5}}
\put(56.75,54.75){\line(-1,0){17.5}}
\put(55.75,54.5){\line(1,0){17.5}}
\put(57,57.25){\line(-1,0){17.5}}
\put(73.25,57.25){\line(0,-1){2.75}}
\put(39.5,54.5){\line(0,1){2.75}}
\multiput(47,71)(.0337370242,-.0484429066){289}{\line(0,-1){.0484429066}}
\multiput(66,40)(-.0337370242,.0484429066){289}{\line(0,1){.0484429066}}
\multiput(44.75,69.25)(.0336538462,-.046474359){312}{\line(0,-1){.046474359}}
\multiput(68.25,41.75)(-.0336538462,.046474359){312}{\line(0,1){.046474359}}
\multiput(45,68.75)(.03731343,.03358209){67}{\line(1,0){.03731343}}
\multiput(68,42.25)(-.03731343,-.03358209){67}{\line(-1,0){.03731343}}
\put(65.75,57){\vector(0,-1){.07}}\put(50.75,66.25){\vector(-2,-1){.07}}\qbezier(50.75,66.25)(64.25,72.375)(65.75,57)
\put(47.25,54){\vector(0,1){.07}}\put(62.25,44.75){\vector(2,1){.07}}\qbezier(62.25,44.75)(48.75,38.625)(47.25,54)
\put(132.93,28.43){\line(1,0){.99}}
\put(134.91,28.41){\line(1,0){.99}}
\put(136.89,28.39){\line(1,0){.99}}
\put(138.87,28.37){\line(1,0){.99}}
\put(140.85,28.35){\line(1,0){.99}}
\put(142.83,28.33){\line(1,0){.99}}
\put(144.81,28.31){\line(1,0){.99}}
\put(146.79,28.29){\line(1,0){.99}}
\put(148.77,28.27){\line(1,0){.99}}
\put(150.75,28.25){\line(1,0){.99}}
\put(152.73,28.23){\line(1,0){.99}}
\put(154.71,28.21){\line(1,0){.99}}
\put(156.69,28.19){\line(1,0){.99}}
\put(158.67,28.17){\line(1,0){.99}}
\put(160.65,28.15){\line(1,0){.99}}
\put(162.63,28.13){\line(1,0){.99}}
\put(164.61,28.11){\line(1,0){.99}}
\put(166.59,28.09){\line(1,0){.99}}
\put(168.57,28.07){\line(1,0){.99}}
\put(170.55,28.05){\line(1,0){.99}}
\put(172.53,28.03){\line(1,0){.99}}
\put(174.51,28.01){\line(1,0){.99}}
\put(176.49,27.99){\line(1,0){.99}}
\put(178.47,27.97){\line(1,0){.99}}
\put(180.45,27.95){\line(1,0){.99}}
\put(193,65.5){\line(1,0){13.5}}
\put(206.93,65.43){\line(1,0){.9828}}
\put(208.895,65.464){\line(1,0){.9828}}
\put(210.861,65.499){\line(1,0){.9828}}
\put(212.826,65.533){\line(1,0){.9828}}
\put(214.792,65.568){\line(1,0){.9828}}
\put(216.757,65.602){\line(1,0){.9828}}
\put(218.723,65.637){\line(1,0){.9828}}
\put(220.688,65.671){\line(1,0){.9828}}
\put(222.654,65.706){\line(1,0){.9828}}
\put(224.619,65.74){\line(1,0){.9828}}
\put(226.585,65.775){\line(1,0){.9828}}
\put(228.55,65.809){\line(1,0){.9828}}
\put(230.516,65.844){\line(1,0){.9828}}
\put(232.481,65.878){\line(1,0){.9828}}
\put(234.447,65.912){\line(1,0){.9828}}
\put(183.5,28){\line(1,0){52}}
\end{picture}
\caption{\footnotesize a) The multipliers $z$-plane
and b) the corresponding multiplier curve $\cR$ for the
constant $p<0$ and $q=0$.
On the $z$-plane (fig.~a) we identify with each other
the corresponding edges of the slits connected in the figure
by curves with arrows: we identify the upper edge of the first slit
with the upper edge of the second slit, we identify the lower edge
of the first slit with the lower edge of the second slit.
}
\lb{Figrsconst-}
\end{figure}
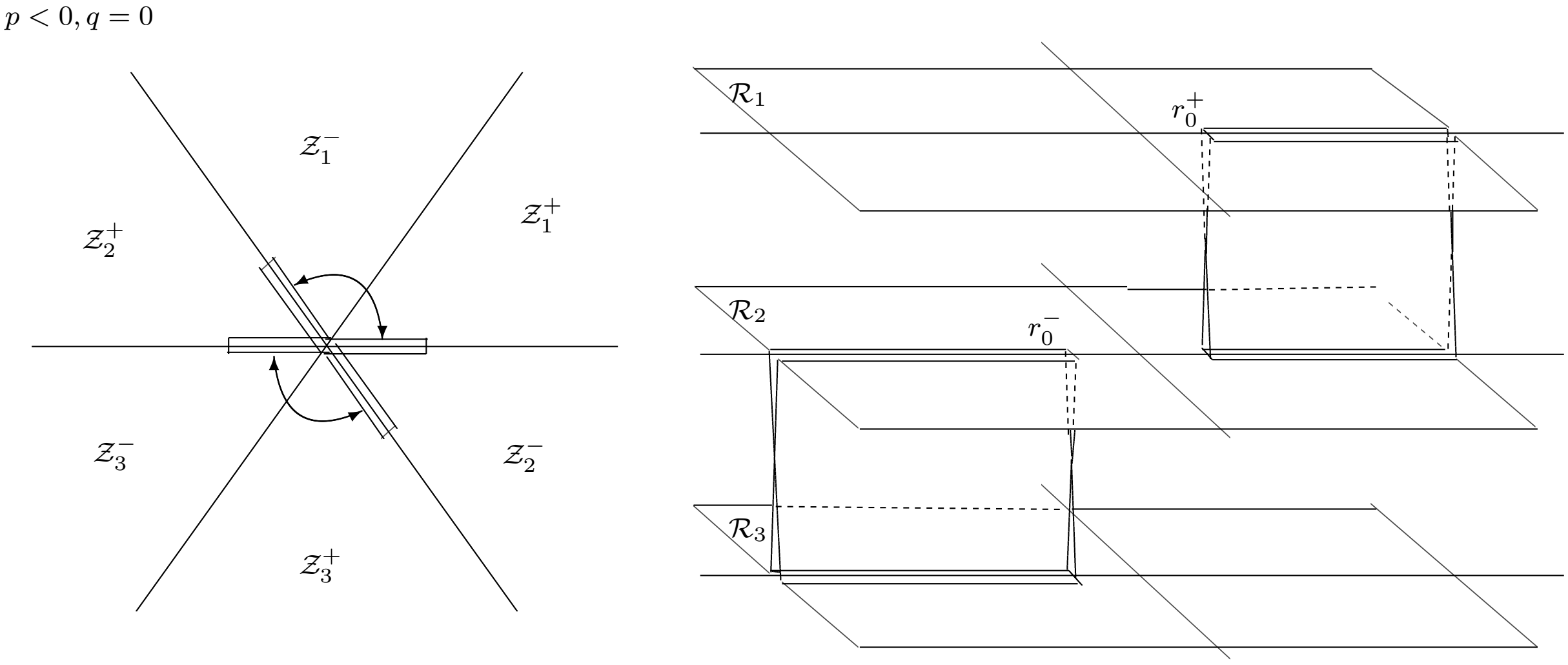

\subsection{Characteristic polynomial and discriminant}
Let $\gu\in\cH^2$.
The determinant $D$ satisfies the standard identity
\[
\lb{cM}
D=(\t_1-\t)(\t_2-\t)(\t_3-\t)
=-\t^3+T\t^2-T_-\t +1,
\]
where the entire functions
$T$ and $T_-$ are given by
\[
\lb{defT}
T=\Tr M,\qqq T_-=\Tr M^{-1}.
\]
We prove the following results about the discriminant $\varrho$, given by \er{r}.

\begin{lemma}
\lb{Propsym}
Let $(\l,\gu)\in\C\ts \cH^2$.
Then the function $\varrho$
is entire, real on $\R$, and satisfies
\[
\lb{rtr}
\varrho= T^2T_-^2-4\big(T^3+T_-^3\big)+18TT_--27.
\]
Moreover,
\[
\lb{symrho}
\varrho(\l,\gu)=\varrho(-\l,\gu_*)=\varrho(-\l,\gu_*^-)=\varrho(\l,\gu^-).
\]
Therefore, $\l$ is a ramification for the coefficients $\gu$
iff $-\l$ is a ramification for $\gu_*^-$.

\end{lemma}

\no {\bf Proof.}
The standard formula for the discriminant $d$ of the cubic polynomial
$-\t^3+a\t^2-b\t+1$ gives $d=(ab)^2-4(a^3+b^3)+18ab-27$.
Then the discriminant $\varrho$ satisfies \er{rtr}, therefore, it
is an entire function, real on $\R$.
The definitions \er{defT} and the identity \er{trm-1} yield
\[
\lb{symTT-}
T_-(\l,\gu)=T(-\l,\gu_*),\qq \forall \ \ \l\in\C.
\]
The identity \er{rtr} is symmetric with respect to $T$ and $T_-$,
then the identity \er{symTT-} gives $\varrho(\l,\gu)=\varrho(-\l,\gu_*)$.
Substituting $-x$ instead of $x$ in equation \er{1b}
we obtain that the operator $\cL(\gu)$ is unitarily equivalent
to the operator $-\cL(\gu_*^-)$.
This yields $\varrho(\l,\gu)=\varrho(-\l,\gu_*)=\varrho(-\l,\gu_*^-)$.
The identity $\varrho(-\l,\gu_*)=\varrho(-\l,\gu_*^-)$ implies
$\varrho(\l,\gu)=\varrho(\l,\gu^-)$. So, we have \er{symrho}.~\BBox

\section{High-Energy Floquet Analysis and Localization}
\setcounter{equation}{0}
\lb{SectRam}

\subsection{Asymptotics of the monodromy matrix}
In \cite[Cor~4.1~i)]{BK25} we proved the following representation for the monodromy matrix
$M(\l)=X(1,\l)$.
If $\gu\in\cB({1\/6})$,
then the monodromy matrix satisfies
\[
\lb{factM}
M(\l)= \mU(\l)e^{z\O}\mF_0(\l)\mU^{-1}(\l),\qq \forall\ \ \l\in\mD_0^+,
\]
where $\O$ has the form \er{4g.Om},  $\mD_0^+$
is given by \er{defL+},
\[
\lb{defmUmF}
\mU(\l)=\cU(\l)\cX_0(1,\l),\qq
\mF_0(\l)=\cX_0^{-1}(0,\l)\cX_0(1,\l),
\]
$\cU$ is given by \er{defmaZ},
$\cX_0(\cdot,\l)$ is the unique solution to the Birkhoff integral equation
\[
\lb{ineqX}
 \cX_0=\1_{3}+\tf{1}{z}K_0\cX_0,
\]
in the space $C([0,1])$ of continuous $3\ts 3$ matrix-valued functions, where
\[
\lb{defKcX}
(K_0  \cX_0)_{l j}(x,\l)=\int_0^1K_{0,l j}(x,s,\l)
( F_0   \cX_0)_{l j}(s,\l)ds,
\qqq l ,j=1,2,3,
\]
\[
\lb{defKie}
K_{0,l j}(x,s,\l)= \ca \ \
e^{z(x-s)(\o^l-\o^j)}\chi(x-s),
\ \ \  l <j\\
-e^{z(x-s)(\o^l-\o^j)}\chi(s-x), \ \ \
l \ge j\ac,\qq \chi(s)=\ca 1,\ s\ge 0\\ 0,\ s<0\ac,
\]
\[
\lb{cK12}
 F_0=-{p\O_1\/3}-{q\O_2\/3z},\qqq
\O_1=\ma \o^2&-\o&-1\\
-\o^2&\o&-1\\
-\o^2&-\o&1\am,
\qq
 \O_2=\ma\o&\o&\o\\\o^2&\o^2&\o^2\\ 1& 1& 1\am.
\]
The matrix-valued functions $\mU$ and $\mF_0$ are analytic
in the domain $\mD_0^+$, each of the functions $\mU(\l,\cdot)$
and $\mF_0(\l,\cdot), \l\in\mD_0^+$, is analytic in $\cB({1\/6})$.

\begin{lemma}
Let  $(\l,\gu)\in\mD_0^+\ts \cB({1\/12})$. Then the function $\mF_0$ satisfies
\[
\lb{asFrou}
\big|\mF_0(\l)-\1_3\big|\le\tf{24}{|z|}\|\gu\|.
\]
\end{lemma}

\no {\bf Proof.} The result is proved
in \cite[Lm~4.2]{BK25}.~\BBox

\subsection{Gershgorin disks and separation of multipliers}
Let $(\l,\gu)\in\mD_0^+\ts\cB({1\/6})$. Due to \er{factM},
the matrix $M$
is similar to the matrix
$ e^{z\O}\mF_0$.
Then $\t_1,\t_2,\t_3$ are eigenvalues of the matrix
$e^{z\O}\mF_0=(e^{z\o^j}\mF_{0,jk})_{j,k=1}^3$.
Introduce Gershgorin's discs, see \cite[Ch~6.1]{HJ85},
in the $\t$-plane
\[
\lb{Gershd}
\begin{aligned}
\mG_1(\l)=\{\t\in\C:|\t-e^{z\o}\mF_{0,11}|\le (|\mF_{0,12}|+|\mF_{0,13}|)|e^{z\o}|\},\\
\mG_2(\l)=\{\t\in\C:|\t-e^{z\o^2}\mF_{0,22}|\le (|\mF_{0,21}|+|\mF_{0,23}|)|e^{z\o^2}|\},\\
\mG_3(\l)=\{\t\in\C:|\t-e^{z}\mF_{0,33}|\le (|\mF_{0,31}|+|\mF_{0,32}|)|e^{z}|\}.
\end{aligned}
\]
Recall the following result from the matrix theory, see \cite[Ch~6.1]{HJ85}:

\no {\it If the union of $k\in\{1,2,3\}$ discs
is disjoint from the union of the other $3-k$ discs, then
the former union contains exactly $k$ and the latter $3-k$ eigenvalues of $M$.
}

\begin{lemma}
\lb{LmGD}
i) Let $\gu\in\cB({1\/144})$. Then
\[
\lb{Gd13}
\sup_{\t\in\mG_1(\l)}|\t|<\inf_{\t\in\mG_3(\l)}|\t|,\qq\forall\ \ \l\in\mD_0^+,
\]
in particular, $\mG_1(\l)\cap\mG_3(\l)=\es$ for all $\l\in\mD_0^+$.
Moreover,
\[
\lb{Gd123}
\sup_{\t\in\mG_1(\l)}|\t|<\inf_{\t\in\mG_2(\l)}|\t|,\qq\forall\ \ \l\in\mD_0^+,\ \
\Re\l\le 0,
\]
\[
\lb{Gd23}
\sup_{\t\in\mG_2(\l)}|\t|<\inf_{\t\in\mG_3(\l)}|\t|,\qq\forall\ \ \l\in\mD_0^+,\ \
\Re\l\ge 0,
\]
in particular, if  $\l\in\mD_0^+$ and $\Re\l\le 0$,
then $\mG_1(\l)\cap\mG_2(\l)=\es$,
if  $\l\in\mD_0^+$ and $\Re\l\ge 0$,
then $\mG_2(\l)\cap\mG_3(\l)=\es$.

ii) Let $\gu\in\cB({1\/288})$ and let the domains $\mD_j$ be given by \er{dmD}.
Then

\no a) If $\l\in\mD_3$, then
$\mG_2(\l)\cap\mG_3(\l)=\es$.

\no b) If $\l\in\mD_1$, then
$\mG_1(\l)\cap\mG_2(\l)=\es$.

\end{lemma}

\no {\bf Proof.}
 i) Let $(\l,\gu)\in\mD_0^+\ts\cB({1\/12})$.
The estimate \er{asFrou} gives
$$
|\mF_{0,11}(\l)|\le1+24\|\gu\|,\qq
|\mF_{0,33}(\l)|\ge1-24\|\gu\|,\qq
|\mF_{0,jk}(\l)|\le24\|\gu\|,\qq j,k=1,2,3,\ \ j\ne k.
$$
These estimates imply
\[
\lb{mG1mG2inrings}
\mG_1(\l)\ss\{\t\in\C:|\t|\le|e^{\o z}|(1+72\|\gu\|)\},\qq
\mG_3(\l)\ss\{\t\in\C:|\t|\ge|e^{z}|(1-72\|\gu\|)\}.
\]
Moreover,
$$
\Re(z-\o z)=\sqrt3\Re(i\o^2z)=\sqrt3\Im(-\o^2z)>\tf{3}{2}.
$$
Let $\gu\in\cB({1\/144})$. Then
$$
\|\gu\|\le{1\/144}<{e^{3\/2}-1\/72(e^{3\/2}+1)},
$$
which yields
$$
{1+72\|\gu\|\/1-72\|\gu\|}<e^{3\/2}<|e^{z-\o z}|.
$$
Therefore, we have
$$
|e^{\o z}|(1+72\|\gu\|)<|e^{z}|(1-72\|\gu\|).
$$
This estimate together with \er{mG1mG2inrings} give
\er{Gd13}.

Let $\gu\in\cB({1\/144})$ and let $\l\in\mD_0^+,\Re\l\le 0$.
Then $z=Re^{i\a},R>1,\a\in({\pi\/6},{\pi\/3}]$.
The estimates \er{asFrou} give
$$
|\mF_{0,11}(\l)|\le 1+\tf{1}{6R},\qq
|\mF_{0,22}(\l)|\ge 1-\tf{1}{6R},\qq
|\mF_{0,jk}(\l)|\le\tf{1}{6R},\qq j,k=1,2,3,\ \ j\ne k.
$$
Using $\Re\o z\le-{\sqrt3\/2}R$, $\Re\o^2 z\ge0$, we obtain
$$
\mG_1(\l)\ss\big\{\t\in\C:|\t|\le e^{-{\sqrt3\/2}R}\big(1+\tf{1}{6R}\big)\big\},\qq
\mG_2(\l)\ss\big\{\t\in\C:|\t|\ge 1-\tf{1}{6R}\big\}.
$$
Using the estimate
$e^{-{\sqrt3\/2}R}(1+{1\/6R})<1-{1\/6R}$
for all $R>1$ we obtain \er{Gd123}.
The proof of \er{Gd23} is similar.

ii) The definition \er{Gershd} implies $\mG_2(\l)\cap\mG_3(\l)=\es$ iff
$$
|e^{z\o^2}\mF_{0,22}(\l)-e^{z}\mF_{0,33}(\l)|>
(|\mF_{0,21}(\l)|+|\mF_{0,23}(\l)|)|e^{z\o^2}|
+(|\mF_{0,31}(\l)|+|\mF_{0,32}(\l)|)|e^{z}|.
$$
Rewrite this estimate in the form
$$
\mA_1:=|e^{(\o^2-1) z}\mF_{0,22}-\mF_{0,33}|-
(|\mF_{0,21}|+|\mF_{0,23}|)|e^{(\o^2-1) z}|-|\mF_{0,31}|-|\mF_{0,32}|>0.
$$
Let $(\l,\gu)\in\mD_0^+\ts\cB({1\/12})$.
Then the estimates \er{asFrou} and
$|e^{(\o^2-1) z}|\le 1$ give
\[
\lb{est1}
\mA_1\ge|e^{(\o^2-1) z}-1|-144\|\gu\|.
\]
If $\l\in\mD_3$ and $\|\gu\|<{1\/288}$, then, due to \er{expo^2-1-1} and \er{est1}, $\mA_1>0$,
which yields the statement~a). The proof of the statement b) is similar.~\BBox

\subsection{Asymptotics and ordering of multipliers}
The following lemma's proof relies on results about McKean's transformation
from our paper \cite{BK24}.

\begin{lemma}
\lb{Lmmult123}

i) Let $\gu\in\cB(\ve)$. Then the multipliers,
defined by \er{indmult}, satisfy
\[
\lb{ordermultL+}
\t_j(\l)\in\mG_j(\l),\qq \forall\ j=1,2,3, \ \l\in\mD_0^+.
\]
Moreover, $|\t_1(\l)|<|\t_2(\l)|<|\t_3(\l)|$ for all $\l\in\mD_0^+$.

ii) Each function $\t_j$ is analytic on $\mD_0^+$.
Each function $\t_j(\l,\cdot),\l\in\mD_0^+$,
is analytic on the ball $\cB(\ve)$.

iii) Let  $(\l,\gu)\in\mD_0^+\ts\cB(\ve)$.
Then each multiplier $\t_j,j=1,2,3$, satisfies the estimate
\[
\lb{lom}
|\t_j(\l)-e^{z\o^{j}}|\le \tf{72}{|z|}\|\gu\||e^{z\o^{j}}|.
\]
Moreover,
\[
\lb{t3>0}
\t_3(\l)>0,\ \ \forall\ \ \l>1,\qq
\t_1(\l)>0,\ \ \forall\ \ \l<-1.
\]

\end{lemma}

\no {\bf Proof.}
i) For now, let's use the letters $\wt\t_j$ to denote the multipliers
and index them so that $\wt\t_j\in\mG_j$.
The relation \er{Gd13} yields
$|\wt\t_1(\l)|<|\wt\t_3(\l)|$ for all $\l\in\mD_0^+$.

Let $\l\in\mD_3$, where $\mD_3$ is given by \er{dmD}. Then $\l$ is non-real.
Assume that
\[
\lb{wtt1=wtt2}
|\wt\t_1(\l)|=|\wt\t_2(\l)|.
\]
Then $\wt\t_3(\l)$ is a simple multiplier.
Let $\gf_3$ be the corresponding Floquet solution.
Then $\gf_3(x,\l)\ne 0$ for all $x\in\T$.
In fact, if $\gf_3(x,\l)=0$ for some $x\in[0,1]$,
then $\gf_3(x+n,\l)=0$ for all $n\in\Z$.
Therefore, $\l$ is an eigenvalue of the 3-point problem
for the operator $\cL(\gu(\cdot+x))$,
which yields that $\l$ is real, see  \cite[Lm~3.4]{BK25}.
Since $\gf_3(x,\l)\ne 0$ for all $x\in\T$,
we can apply McKean's transformation, see \cite{BK24x}.
The numbers $\vk_j(E)=\wt\t_j(\l)\wt\t_3^{1\/2}(\l),j=1,2$, are multipliers
for the Hill operator with an energy-dependent potential,
the energy $E={3\/4}z^2$,
see the proof of Th~1.2 in \cite{BK24x}.
The identity \er{wtt1=wtt2} yields
$|\vk_1(E)|=|\vk_2(E)|=1$. Then $E$
is an eigenvalue of the quasi-periodic
problem for the Hill operator, therefore, $E$, and then $\l$, is
real, see \cite[Lm~5.1~ii)]{BK24x}.
Thus, we have  $|\wt\t_1(\l)|\ne|\wt\t_2(\l)|$ for all $\l\in\mD_3$.
Together with \er{Gd123}, this gives
$|\wt\t_1(\l)|<|\wt\t_2(\l)|$ for all $\l\in\mD_3$.
Moreover, the relations \er{Gd123} extend this estimate
from $\mD_3$ onto all $\mD_0^+$.

The similar arguments yield
$|\wt\t_2(\l)|<|\wt\t_3(\l)|$ for all $\l\in\mD_0^+$.
Therefore, $|\wt\t_1(\l)|<|\wt\t_2(\l)|<|\wt\t_3(\l)|$ for all
$\l\in\mD_0^+$. Then each multiplier is simple.
The definition \er{indmult} gives
$\wt\t_j(\l)=\t_j(\l)$, $j=1,2,3$, for all $\l\in\mD_0^+$.
This yields \er{ordermultL+}.

ii) Due to Lemma~\ref{T21}, the matrix-valued function $M$ is entire, then
the functions $\t_j$ are analytic on $\mD_0^+$.
Moreover, the function $M(\l,\cdot),\l\in\C$, is
analytic on $\cH^2$, then each function
$\t_j(\l,\cdot),\l\in\mD_0^+$, is analytic on the ball
$\cB(\ve)$.

iii) Let $(\l,\gu)\in\mD_0^+\ts\cB(\ve)$.
Then $\t_j\in\mG_j$ for all $j=1,2,3$.
The estimates \er{asFrou} and the definitions \er{Gershd} give
$$
|\t-e^{z\o}|\le|e^{z\o}|\Big(|\mF_{0,12}|+|\mF_{0,13}|+|\mF_{0,11}-1|\Big)
\le\tf{72}{|z|}\|\gu\||e^{z\o}|,\qq \t\in\mG_1,
$$
which yields \er{lom} for $j=1$. The proofs for $j=2,3$ are similar.

Let $\l>1$.
Then $\t_1(\l)=\ol\t_2(\l)$ or $\t_1(\l)$ and
$\t_2(\l)$ are real. The identity $\t_1\t_2\t_3=1$ provides
that $\t_3(\l)$ is also real.
The estimate \er{lom} gives
$\t_3(\l)\ge e^z-72\|\gu\|e^{z}$,
which yields the first estimate in \er{t3>0}.
If $\l<-1$, then $\t_2(\l)=\ol\t_3(\l)$ or $\t_2(\l)$ and
$\t_3(\l)$ are real. Therefore, $\t_1(\l)$ is also real.
The estimate \er{lom} gives
$\t_1(\l)\ge e^{\o z}-72\|\gu\|e^{\o z}$, $z\in e^{i{\pi\/3}}(1,+\iy)$,
which yields the second estimate in \er{t3>0}.~\BBox

\subsection{Localization and counting of ramifications}
Now we prove a counting lemma for the ramifications.

\begin{lemma}
\lb{Lmres}

Let $\gu\in\cB(\ve)$. Then

i) The multipliers $\t_1$ and $\t_2$ satisfy
 \[
\lb{at1-2}
\Big|{\t_1(\l)-\t_2(\l)\/e^{\o z}-e^{\o^2 z}}-1\Big|
\le\fr{C}{|z|}\|\gu\|,
\]
for all $\l\in\mD_1$ and for some $C>0$.
Moreover,
\[
\lb{asr}
\Big|{\varrho(\l)\/\varrho_0(\l)}-1\Big|\le\fr{C}{|z|}\|\gu\|  ,\qq
\forall\ \ \l\in\C\sm\cup_{n\in\Z}\cD_n,
\]
for some $C>0$,
where the domains $\cD_{n}$ are given by \er{DomcD}.

ii) The function
$\varrho$ has exactly two zeros $r_n^\pm$, counting with multiplicities,
in each domain $\cD_n,n\in\Z$. There are no
other zeros.

iii) The zeros of $\varrho$ satisfy the identities
\[
\lb{simram}
\begin{aligned}
r_n^\pm(\gu)=-r_{-n}^\mp(\gu_*)=-r_{-n}^\mp(\gu_*^-)=r_n^\pm(\gu^-),\ \
\forall\ \ n\in\Z,
\\
\m_{n}(\gu^-)=-\m_{-n}(\gu_*),\ \ \forall\ \ n\in\Z_0=\Z\sm\{0\},
\end{aligned}
\]
where
\[
\lb{epsstar}
\gu_*=(p,-q),\qq\gu^-(x)=\gu(1-x),\qq\gu_*^-(x)=\gu_*(1-x),\qq x\in\R.
\]

iv) The discriminant $\varrho$ is real on $\R$. Moreover, if $\gu\in\cB_1(\ve)$, then
\[
\begin{aligned}
\lb{rhoonr+}
\varrho(\l)>0,\ \ \forall\ \ \l\in\cup_{n\in\Z}(r_n^-,r_n^+),\ \ \
\varrho(\l)<0,\ \ \forall\ \ \l\in\R\sm\bigcup\cup_{n\in\Z}[r_n^-,r_n^+],
\qq\text{ if }r_0^\pm\in\R,
\\
\varrho(\l)>0,\ \ \forall\ \ \l\in\cup_{n\in\Z_0}(r_n^-,r_n^+),\ \ \
\varrho(\l)<0,\ \ \forall\ \ \l\in\R\sm\bigcup\cup_{n\in\Z_0}[r_n^-,r_n^+],
\qq\text{ if }r_0^\pm\in\C\sm\R,
\end{aligned}
\]
where we assume that $r_n^\pm$ are indexed by \er{indram}.

v) The multipliers satisfy
\[
\lb{t1=t2}
\t_1(r_n^\pm)=\t_2(r_n^\pm),\qq\t_2(r_{-n}^\pm)=\t_3(r_{-n}^\pm),
\qq\forall\qq n\in\N.
\]

\end{lemma}

\no {\bf Proof.} i)
 Let  $(\l,\gu)\in\mD_0^+\ts\cB(\ve)$.
The estimates \er{lom} give
\[
\lb{t1-3}
\Big|{\t_3(\l)-\t_1(\l)\/e^{z}-e^{\o z}}-1\Big|
\le{|\t_3(\l)-e^{z}|+|\t_1(\l)-e^{\o z}|\/|e^{z}-e^{\o z}|}
\le{C\|\gu\|\/|z|}\
{|e^{z}|+|e^{\o z}|\/|e^{z}-e^{\o z}|}={C\|\gu\|\/|z|}\
{1+|e^{(\o-1) z}|\/|1-e^{(\o-1) z}|}.
\]
The estimates \er{esteo-1}, \er{t1-3}, and $\Re (\o-1)z\le 0$ give
\[
\lb{at1-3}
\Big|{\t_3(\l)-\t_1(\l)\/e^{z}-e^{\o z}}-1\Big|\le{C\|\gu\|\/|z|}.
\]
The similar arguments show that
\[
\lb{at2-3}
\Big|{\t_3(\l)-\t_2(\l)\/e^{z}-e^{\o^2 z}}-1\Big|\le{C\|\gu\|\/|z|},
\]
for all $\l\in\mD_3$.
Furthermore, the estimates \er{lom} yield
\[
\lb{t1-2}
\Big|{\t_1(\l)-\t_2(\l)\/e^{\o z}-e^{\o^2 z}}-1\Big|
\le{C\|\gu\|\/|z|}\
{|e^{(\o-\o^2) z}|+1\/|e^{(\o-\o^2) z}-1|}.
\]
The estimates \er{estoo2up}, \er{t1-2}, and $\Re (\o-\o^2)z \le 0$ give
\er{at1-2}.
The relations \er{r} and \er{unpmul} give
$$
{\varrho(\l)\/\varrho_0(\l)}={(\t_1(\l)-\t_2(\l))^2(\t_1(\l)-\t_3(\l))^2
(\t_2(\l)-\t_3(\l))^2\/
(e^{\o z}-e^{\o^2 z})^2(e^{\o z}-e^{z})^2(e^{\o^2 z}-e^{z})^2},
$$
for all $\l\in\mD_2$.
The estimates \er{at1-3}, \er{at2-3} and \er{at1-2} imply
$$
{\varrho(\l)\/\varrho_0(\l)}=(1+C_1(\l))^2(1+C_2(\l))^2(1+C_3(\l))^2,\qq
|C_j(\l)|\le {C\|\gu\|\/|z|},\qq j=1,2,3.
$$
Then
$$
\Big|{\varrho(\l)\/\varrho_0(\l)}-1\Big|\le {C\|\gu\|\/|z|},
$$
for all $\l\in\mD_2$ and for some $C>0$,
which yields the estimate
\er{asr} for $\l\in\C_+$. The identity
$\varrho(\l)=\ol\varrho(\ol\l),\l\in\C_-$, gives \er{asr} for $\l\in\C_-$.

ii) Let $\l$ belong to the contours
$\pa\cD_n$ for all $n\in\Z$.
The estimate \er{asr}
yields
$$
|\varrho(\l)-\varrho_0(\l)|=\Big|{\varrho(\l)\/\varrho_0(\l)}-1\Big||\varrho_0(\l)|<|\varrho_0(\l)|
$$
on all contours. Hence, by Rouch\'e's theorem,
$\varrho$ has as many zeros, as $\varrho_0$ in each of the
bounded domains and the remaining unbounded domain.
Since $\varrho_0$ has exactly one zero of multiplicity two
at each $\cD_n,n\in\Z$,
the statement follows.

iii) The identities \er{symrho} imply \er{simram}.

iv) If $\l$ is real, then the matrix $M(\l)$ is real,
then $\varrho(\l)$ is also real. For $\gu\in\cB_1(\ve)$, the reality of $r_n^\pm,n\ne 0$,
follows from \cite[Th~1.4]{BK24}. Together with the localization established in part ii),
the estimate \er{asr}, and the sign of the unperturbed discriminant on the real axis, this yields
\er{rhoonr+}.

v) Lemma~\ref{LmGD}~ii) a) shows that if $\l\in\cup_{n\in\N}\cD_n$,
then the multiplier $\t_3$ is simple. This yields the first identity in
\er{t1=t2}. The proof of the second one is similar.
$\BBox$

\medskip

\no {\bf Proof of Theorem~\ref{Th3pram}}.
i) The results for $\m_n$ are proved in \cite[Lm~3.4]{BK25}.
Lemma~\ref{Lmres}~ii) gives the results for $r_n^\pm$.

ii) It is proved in \cite[Th~1.4]{BK24} that if
$\gu\in\cB_1(\ve)$, then the ramifications $r_n^\pm,n\in\Z\sm\{0\}$,
are real. The proof of relations \er{altmurn} see in \cite[Th~1.5]{BK24}.~\BBox

\subsection{The multiplier curve away from the origin}

The monodromy matrix $M$ is an entire function, real on $\R$.
Therefore, if $\t(\l)$ is a multiplier, then $\ol\t(\ol\l)$ is also
a multiplier. Together with the definition \er{indmult}, this argument
gives
\[
\lb{symmmult}
\t_j(\ol\l)=\ol\t_j(\l),
\]
for all $j=1,2,3$, and for all $\l\in\C_\pm$.
In the following lemma we describe the multiplier curve over the domain
$\mD_0$, given by \er{defL+}.

\begin{lemma}
\lb{Thmcout0}
Let $\gu\in\cB_1(\ve)$.
Then each function $\t_j,j=1,2,3$, is analytic on the domain $\cR_j\sm\cD_0$,
where $\cR_j$ are given by \er{defcR123}.
Moreover,  $|\t_1(\l)|<|\t_2(\l)|<|\t_3(\l)|$ for all
$\l\in\C\sm(\cD_0\cup\G_{12}\cup\G_{23})$ and
\[
\lb{multr0real}
\begin{aligned}
\t_1(\l\pm i0)=\t_2(\l\mp i0),\qq
\forall\ \ \l\in\G_{12}\sm\cD_0,
\\
\t_2(\l\pm i0)=\t_3(\l\mp i0),\qq
\forall\ \ \l\in\G_{23}\sm\cD_0,
\end{aligned}
\]
where $\G_{12}$ and $\G_{23}$ are given by \er{defGa123}.

\end{lemma}

\no {\bf Proof.}
Lemma~\ref{Lmmult123} yields that $\t_j, j=1,2,3$, are analytic on $\mD_0^+$
and $|\t_1(\l)|<|\t_2(\l)|<|\t_3(\l)|$
for all $\l\in\mD_0^+$. Using the identity \er{symmmult} we extend these
results onto the whole domain $\mD_0\sm\R$.

If $\varrho(\l)>0$, then all multipliers $\t_j(\l)$ are real,
if $\varrho(\l)<0$,
then one of the multipliers is real,
while the other two are non-real and conjugate with each other.
The relations \er{rhoonr+} give
that all $\t_j(\l),j=1,2,3$,  are real,
for all $\l\in\cup_{n\in\Z_0} [r_{n}^-,r_n^+]$.
This yields
\[
\lb{multr0real1}
\t_2(\l+i0)=\t_2(\l-i0),\ \ \forall\
\l\in\cup_{n\in\Z_0} [r_{n}^-,r_n^+],
\]
The estimates
\er{t3>0} gives that $\t_3(\l)$ is real, and then $\t_1(\l)=\ol{\t_2(\l)}$,
for all $\l\in [1,+\iy)$.
Similarly, the multiplier
$\t_1$ is real and $\t_2=\ol{\t_3}$ on the interval
$(-\iy,-1]$.
This yields \er{multr0real} and
\[
\begin{aligned}
\lb{multr0real2}
\t_1(\l+i0)=\t_1(\l-i0),\ \ \forall\
\l\in(-\iy,-1]\bigcup\cup_{n\in\N} [r_{n}^-,r_n^+],
\\
\t_3(\l+i0)=\t_3(\l-i0),\ \ \forall\
\l\in [1,+\iy)\bigcup\cup_{n\in\N} [r_{-n}^-,r_{-n}^+].
\end{aligned}
\]
The identity \er{multr0real1} yields $\t_2$ is analytic on $\cR_2\sm\cD_0$.
The identities \er{multr0real2} imply $\t_1$ and $\t_3$
are analytic on $\cR_1\sm\cD_0$
and on $\cR_3\sm\cD_0$, respectively.~\BBox

\section{Ramifications Near the Origin}
\setcounter{equation}{0}
\lb{SectN0}

\subsection{Perturbation expansions of the monodromy traces}

In this section we consider the ramifications $r_0^\pm$.
Introduce the entire functions
\[
\lb{T_n}
T_n(\l)=\Tr X_n(1,\l),\qq
T_n^-(\l)=T_n^-(\l,\gu)=\Tr X_n(1,-\l,\gu_*),\qq n\in\N,
\]
$X_n$ are given by \er{evj1}.
The functions $T_0,T_0^-$ have the form
\[
\lb{t01}
T_0(\l)=e^{z}+e^{\o z}+e^{\o^2 z},\qqq
T_0^-(\l)=e^{-z}+e^{-\o z}+e^{-\o^2 z}.
\]
The estimates \er{2if} give
\[
\lb{estdTT-}
\big|T(\l,\gu)-\sum_{n=0}^{N-1} T_n(\l,\gu)\big|\le C\|\gu\|^N,\qq
\big|T_-(\l,\gu)-\sum_{n=0}^{N-1} T_n^-(\l,\gu)\big|\le C\|\gu\|^N,
\]
for all $(\l,\gu)\in\cD_0\ts\cB(\ve)$ and for some $C>0$.

Below we need the following identities.

\begin{lemma}
Let $\gu\in\cH^2$ and let $q_0=0$. Then
the functions $T_1,T_2$ satisfy
\[
\lb{T1pn0}
T_1=-\tf{2 }{3z}p_0\big(\o^2e^{\o z}+\o e^{\o^2 z}+e^z\big).
\]
\[
\lb{asT20}
T_2(0)=a+b,\qq T_2^-(0)=a-b,
\]
where
\[
\lb{T1e}
a=\tf{1}{2}\int_0^1dt\int_{t-1}^t J(t,s) ds,
\qq
J(t,s)=p(t)p(s)\big(\tf{1}{2}+u(1-u)\big)+\tf{1}{4}q(t)q(s)(1-u)^2u^2,
\qq u=t-s,
\]
and $b$ is given by \er{F1}.
\end{lemma}

\no {\bf Proof.}
Identities \er{evj1} imply
$$
T_1(\l)=\Tr M_1(\l)=-\Tr\int_0^1e^{(1-t)\L}Q(t)e^{t\L}dt
=-\Tr e^{\L}\int_0^1 Q(t)dt,
$$
where $Q$ is given by \er{mu}.
The definitions \er{mu} give
$$
\int_0^1 Q(t)dt= p_0\ma 0&0&0\\1&0&0\\0&1&0\am,
\qq
e^{\L}=\frac{1}{3}\ma1&1&1\\\o z&\o^2 z&z \\
\o^2z^2&\o z^2&z^2\am e^{z\diag(\o,\o^2,1)}
\ma1&{\o^2\/ z}&{\o\/ z^2}\\1&{\o\/ z}&{\o^2\/z^2} \\1 &{1\/z}&{1\/z^2}\am,
$$
where $\o=e^{i{2\pi\/3}}$, which yields
$$
T_1(\l)=-\frac{ p_0}{3}\Tr \ma1&1&1\\\o z&\o^2 z&z \\
\o^2z^2&\o z^2&z^2\am e^{z\diag(\o,\o^2,1)}
\ma1&{\o^2\/ z}&{\o\/ z^2}\\1&{\o\/ z}&{\o^2\/z^2} \\1 &{1\/z}&{1\/z^2}\am
\ma 0&0&0\\1&0&0\\0&1&0\am.
$$
The identity \er{T1pn0} follows.

The identities \er{evj1} imply
\[
\lb{T20}
T_2(0)=\Tr M_2(1,0) =\Tr\int_0^1dt\int_0^t
e^{(1-t+s)\L_0}Q(t)e^{(t-s)\L_0}Q(s)ds,
\]
where
$$
\L_0=\ma 0&1&0\\0 &0&1\\
0&0&0\am.
$$
Using
the identities
$$
e^{t\L_0}=\1_3+t\L_0+{t^2\/2}\L_0^2=
\ma1& t& {t^2\/2}\\
0&1&t\\
0&0&1\am,
$$
we obtain
$$
e^{t\L_0}Q(s)
=p(s)K_1(t)+q(s)K_2(t),
$$
where
$$
K_1=e^{t\L_0}\L_0^\top=\ma t& {t^2\/2}& 0\\
1&t&0\\
0&1&0\am,\qq K_2=e^{t\L_0}\L_1=\ma {t^2\/2}&0& 0\\
t&0&0\\
1&0&0\am.
$$
The identity \er{T20} gives
$$
T_2(0)
=\int_0^1dt\int_0^t\Tr\big(p(t)K_1(1-t+s)+q(t)K_2(1-t+s)\big)
\big(p(s)K_1(t-s)+q(s)K_2(t-s)\big)ds,
$$
which yields \er{asT20},
where
$$
a=\int_0^1dt\int_0^t\Tr
\big(p(s)p(t)K_1(1-t+s)K_1(t-s)+q(s)q(t)K_2(1-t+s)K_2(t-s)\big)ds,
$$
$$
b=\int_0^1dt\int_0^t\Tr
\big(q(s)p(t)K_1(1-t+s)K_2(t-s)+p(s)q(t)K_2(1-t+s)K_1(t-s)\big)
ds.
$$

Using the identities
$$
\Tr K_1(1-u) K_1(u)=2(1-u)u+\tf{1}{2}(1-u)^2+\tf{1}{2}u^2 =\tf{1}{2}+u(1-u),
$$
$$
\Tr K_2(1-u) K_2(u)=\tf{1}{4}(1-u)^2u^2,
$$
we obtain
$$
a=\int_0^1dt\int_0^tJ(t,s)ds.
$$
The identity $J(t,s)=J(s,t-1)$ gives \er{T1e}.

Using the identities
$$
\Tr K_1(1-u) K_2(u)=\tf{1}{2}\big((1-u)u^2+(1-u)^2u\big)=\tf{1}{2}(1-u)u,
$$
we obtain
$$
\begin{aligned}
b=\tf{1}{2}\int_0^1dt\int_0^t
\big(q(s)p(t)+p(s)q(t)\big)(1-t+s)(t-s)ds
\\
=\tf{1}{4}\int_0^1dt\int_{t-1}^t
\big(q(s)p(t)+p(s)q(t)\big)(1-t+s)(t-s)ds,
\end{aligned}
$$
which yields \er{F1}.
\BBox

\subsection{The discriminant near zero}
Introduce the functions
\[
\lb{AB}
A=\tf{1}{2}(T+T_--6),\qq B=\tf{1}{2}(T-T_-),\qq
A_0=\tf{1}{2}(T_0+T_0^--6),\qq B_0=\tf{1}{2}(T_0-T_0^-).
\]
Substituting the definitions \er{AB}
into the identity \er{rtr} we obtain
\[
\lb{roinAB}
\varrho=A^4+4A^3-2A^2B^2-36AB^2+B^4-108B^2,
\]
$$
\varrho_0=A_0^4+4A_0^3-2A_0^2B_0^2-36A_0B_0^2+B_0^4-108B_0^2.
$$

\begin{lemma}
\lb{Lmr0pm1}
Let $(\l,\gu)\in\cD_0\ts\cB(\ve)$ and let $q_0=0$. Then

i) The functions
$T,T_-$ satisfy
\[
\lb{astTsh}
\big|T(\l)-3-\tf{\l}{2}-\tf{\l^2}{240}
+\tf{2}{3} p_0\big(3+\tf{\l}{8}\big)-a(\gu)-b(\gu)\big|
\le C\big(|\l|^3+\|\gu\||\l|^2+|\l|\|\gu\|^2+\|\gu\|^3\big),
\]
\[
\lb{astT-sh}
\big|T_-(\l)-3+\tf{\l}{2}-\tf{\l^2}{240}
+\tf{2}{3} p_0\big(3-\tf{\l}{8}\big)-a(\gu)+b(\gu)\big|
\le C\big(|\l|^3+\|\gu\||\l|^2
+|\l|\|\gu\|^2+\|\gu\|^3\big),
\]
for some $C>0$, where $a(\gu)$ and $b(\gu)$
are given by \er{T1e} and \er{F1}, respectively.
Moreover, the functions $A$ and $B$, given by \er{AB},
satisfy
\[
\lb{asA}
\big|A(\l)-\tf{\l^2}{240}+2 p_0
-a(\gu)\big|\le C\big(|\l|^3+\|\gu\||\l|^2+|\l|\|\gu\|^2+\|\gu\|^3\big),
\]
\[
\lb{asB}
\big|B(\l)-\tf{\l}{2}+\tf{\l}{12} p_0-b(\gu)\big|\le
C\big(|\l|^3+\|\gu\||\l|^2+|\l|\|\gu\|^2+\|\gu\|^3\big),
\]
for some $C>0$.

ii) The ramifications $r_0^\pm$ satisfy:
\[
\lb{estropm}
|r_0^\pm|\le C\|\gu\|^{3\/2},
\]
for some $C>0$.

\end{lemma}

\no {\bf Proof.}
i) Let $(\l,\gu)\in\cD_0\ts\cB(\ve)$.
Identities \er{t01} and $T_0^-(\l)=T_0(-\l)$ imply
\[
\lb{e1}
\big|T_0(\l)-3-\tf{\l}{2}-\tf{\l^2}{240}\big|\le C|\l|^3,
\qq \big|T_0^-(\l)-3+\tf{\l}{2}-\tf{\l^2}{240}\big|\le C|\l|^3,
\]
for some $C>0$. The identities \er{T1pn0} and $T_1^-(\l,\gu)=T_1(-\l,\gu_*)$
give
\[
\lb{asT1T1-}
\big|T_1(\l,\gu)
+\tf{2}{3} p_0\big(3+\tf{\l}{8}\big)\big|\le C\|\gu\||\l|^2,\qq
\big|T_1^-(\l,\gu)+\tf{2}{3} p_0\big(3-\tf{\l}{8}\big)\big|\le C\|\gu\||\l|^2,
\]
for some $C>0$. The identities \er{asT20} yield
\[
\lb{estT2T2-}
|T_2(\l,\gu)-a(\gu)-b(\gu)|\le C|\l|\|\gu\|^2,\qq
|T_2^-(\l,\gu)-a(\gu)+b(\gu)|\le C|\l|\|\gu\|^2,
\]
for some $C>0$.  The identities \er{T_n} and the estimates
\er{estdTT-}, \er{e1}, \er{asT1T1-},
and \er{estT2T2-} imply the estimates \er{astTsh} and \er{astT-sh},
which yield \er{asA} and \er{asB}.

ii)  Let $(\l,\gu)\in\cD_0\ts\cB(\ve)$.
The estimates \er{asA} and \er{asB} imply
$$
\big|A(\l)\big|\le C\big(|\l|^2+\|\gu\|\big),\qq
\big|B(\l)-\tf{\l}{2}\big|\le
C\big(|\l|^3+\|\gu\||\l|+\|\gu\|^2\big),
$$
for some $C>0$. Let $|\l|=\ve^{-{1\/2}}\|\gu\|^{3\/2}$.
Then
$$
\|A(\l)\|\le C_1 (\ve^{-1}\|\gu\|^2+1)\|\gu\|\le C\|\gu\|,\  \ 
\big|B(\l)-\tf{\l}{2}\big|\le C_2\big(\ve^{-{3\/2}}\|\gu\|^{5\/2}
+\ve^{-{1\/2}}\|\gu\|^{1\/2}+1\big)\|\gu\|^2\le C\|\gu\|^2,
$$
for some $C_1,C_2,C>0$.
The identity \er{roinAB} gives $|\varrho(\l)+27\l^2|\le C\|\gu\|^3\le C\ve^3$
for some $C>0$ independent of $\ve$. Thus, for $\ve>0$ small enough,
the function $\varrho$ has exactly two (counting with multiplicity)
zeros inside the disc $|\l|=\ve^{-{1\/2}}\|\gu\|^{3\/2}$.
Due to Lemma~\ref{Lmres}~ii), these zeros are $r_0^\pm$, which yields
\er{estropm}.~\BBox

\subsection{Low-energy asymptotics of ramifications}
Now we will determine the asymptotics of the first ramifications
for the small coefficients.

\medskip

\no {\bf Proof of Theorem \ref{Thnei0}.}
We prove the estimates \er{asro0pne0}.
Let $\gu\in\cB(\ve)$, let $q_0=0$, and let $\l=r_0^\pm$.
Due to Lemma~\ref{Lmr0pm1}~ii), we have $|\l|\le C\|\gu\|^{3\/2}$
for some $C>0$.
The asymptotics \er{asA} and \er{asB} give
$$
|A+2 p_0|\le C\|\gu\|^{2},\qq
\big|B(\l)-\tf{\l}{2}\big|\le C\|\gu\|^{2},
$$
for some $C>0$, which yields
$$
|A^3(\l)+(2 p_0)^3|\le C\|\gu\|^{4},\qq
\big|B^2(\l)-\tf{\l^2}{4}\big|\le C\|\gu\|^{7\/2},
$$
$$
|A^4(\l)|\le C\|\gu\|^4,\qq |A^2(\l)B^2(\l)|\le C\|\gu\|^5,\qq
|A(\l)B^2(\l)|\le C\|\gu\|^4,\qq
|B^4(\l)|\le C\|\gu\|^6,
$$
for some $C>0$.
Substituting these estimate into the identity \er{roinAB} we obtain
\[
\lb{asropr1}
|\varrho(\l)+4(2p_0)^3+27\l^2|\le C\|\gu\|^{7\/2},
\]
for some $C>0$. The identity $\varrho(\l)=0$ implies
$$
\big|\l^2+\tf{32}{27}{ p_0}^3\big|\le C\|\gu\|^{7\/2},
$$
for some $C>0$,
which yields \er{asro0pne0}.

We prove the estimate \er{r0pm}.
Let $\gu\in\cB(\ve)$ and let $ p_0=q_0=0$. Let $\l=r_0^\pm$.
Then, due to  \er{asro0pne0}, $|\l|\le C\|\gu\|^{7\/4}$ for some $C>0$.
The estimates \er{estropm}, \er{asA}, and \er{asB} imply
\[
\lb{estAB}
|A(\l)|\le C\|\gu\|^2,\qq
\big|B(\l)-\tf{\l}{2}-b(\gu)\big|\le C\|\gu\|^{3},\qq
\big|B(\l)\big|\le C\|\gu\|^{3\/2},
\]
for some $C>0$. Moreover, the identities \er{roinAB} and $\varrho(\l)=0$
yield
\[
\lb{idAABB}
\big(A(\l)+4\big)A^3(\l)=\big(2A^2(\l)+36A(\l)-B^2(\l)+108\big)B^2(\l).
\]
For $\|\gu\|$ small enough,
$$
\big|2A^2(\l)+36A(\l)-B^2(\l)+108\big|\ge 100,
$$
then the identity \er{idAABB} and the first estimate in \er{estAB} imply
$$
100|B(\l)|^2\le C_1|A(\l)|^3\le C\|\gu\|^6,
$$
for some $C_1,C>0$.
Thus we have $|B(\l)|\le C\|\gu\|^3$ for some $C>0$.
The second estimate in \er{estAB} gives
$$
\big|\tf{\l}{2}+b(\gu)\big|\le |B(\l)|+\big|B(\l)-\tf{\l}{2}-b(\gu)\big|\le
C\|\gu\|^{3},
$$
for some $C>0$, which yields \er{r0pm}.~\BBox

\section{Global Structure of the Multiplier Curve}
\setcounter{equation}{0}
\lb{SectGS}

\subsection{The rescaled cubic equation}
Introduce the domains
\[
\lb{dommKU}
\mK=\{\l\in\C:|\l|< 8| p_0|^{3\/2}\}.
\]
Note that $\mK\ss\cD_0$ and, due to the estimates \er{asro0pne0},
$r_0^\pm\in\mK$.
Introduce the variable $\z$ by
$\l=(2| p_0|)^{3\/2}\z$. We have $\l\in\mK\Leftrightarrow\z\in U$, where
\[
\lb{dommU}
U=\{\z\in\C:|\z|\le 8\cdot2^{-{3\/2}}\}.
\]

\begin{lemma}
\lb{Lmmultat0}
Let $\gu\in\cB(\ve)$, let $q_0=0,p_0\ne 0$, let $ |p_0|\ge c_0\|\gu\|$
for some $c_0>0$ independent of $\gu$, and let
$\l\in \mK$, where $\mK$ is given by \er{dommKU}.
Then

i) The multipliers satisfy
\[
\lb{multneib0}
|\t_j(\l)-1|<R\|\gu\|^{1\/2},
\]
for all $j=1,2,3$ and for some $R>0$, where $R$ depends only on $\ve$.

ii) Let, in addition, $\t=\t_j$ for some $j=1,2,3$ and let
$\kappa=\kappa_j$ be defined by the identity
$$
\kappa=\frac{\log\t}{\sqrt{2| p_0|}},\qq
\log 1=0.
$$
Then $|\kappa|< \kappa_*$ for some $\kappa_*>0$
and the determinant $D$, given by \er{1c}, satisfies
\[
\lb{defellell0}
D(\l,\t)=-2\sqrt2| p_0|^{3\/2}\ell(\z,\kappa),\qq
\ell(\z,\kappa)=\ell_0(\z,\kappa)+\a(\z,\kappa),\qq
\ell_0(\z,\kappa)=\kappa^3+s\kappa-\z,
\]
where $s=\sign( p_0)$,
the function $\a(\z,\kappa)$ is analytic in $U\ts\{|\kappa|<\kappa_*\}$ and
\[
\lb{estalpa}
|\a(\z,\kappa)|\le C\|\gu\|^{1\/2},
\]
for some $C>0$.
\end{lemma}

\no {\bf Proof.}
i) Let $\gu\in\cB(\ve)$ and let $\l\in\mK$.
Then the identities  \er{T1pn0}  give
$$
T_0(\l)=3+{\l\/2}+\a_1(\l)=3+\sqrt2| p_0|^{3\/2}\z+\a_1(\l),
\qq T_0^-(\l)=3-\sqrt2| p_0|^{3\/2}\z+\a_2(\l),
$$
$$
T_1(\l)=-2 p_0+\a_3(\l),\qq T_1^-(\l)=-2 p_0+\a_4(\l),
$$
where $|\a_j(\l)|\le C\|\gu\|^2$ for all $j=1,2,3,4$ and for some $C>0$.
Then the estimates \er{estdTT-} imply
\[
\lb{asTT-at0}
T(\l)=3+\sqrt2| p_0|^{3\/2}\z-2 p_0+\a_5(\l),\qq
T_-(\l)=3-\sqrt2| p_0|^{3\/2}\z-2 p_0+\a_6(\l),
\]
where $|\a_j(\l)|\le C\|\gu\|^2$ for $j=5,6$ and for some $C>0$.

Let $\vk=\t-1$. Then the identity \er{cM} gives
\[
\lb{D1+vk}
D(\l,1+\vk)=-\vk^3+\b_1(\l)\vk^2+\b_2(\l)\vk+\b_3(\l),
\]
\[
\lb{beta123}
\b_1=T-3,\qq \b_2=2T-T_--3,\qq\b_3=T-T_-.
\]
The asymptotics \er{asTT-at0} imply
\[
\lb{estT-T-}
\b_1(\l)=\sqrt2| p_0|^{3\/2}\z-2 p_0+\a_5(\l),\qq
\b_2(\l)=-2 p_0+\a_9(\l),\qq
\b_3(\l)=2\sqrt2| p_0|^{3\/2}\z+\a_8(\l),
\]
where $|\a_{8}(\l)|\le C\|\gu\|^2$,
$|\a_{9}(\l)|\le C\|\gu\|^{3\/2}$.
The estimates $ |p_0|\le\|\gu\|$ and $|\z|\le 8\cdot 2^{-{3\/2}}$ yield
$|\b_j(\l)|\le C\|\gu\|,j=1,2$, $|\b_3(\l)|\le C\|\gu\|^{3\/2}$,
for some $C>0$. The identity \er{D1+vk} gives
$$
|\vk|^3=R^3\|\gu\|^{3\/2}>C\big(\|\gu\|^2R^2+\|\gu\|^{3\/2}(R+1)\big)
\ge\big|\b_1(\l)\vk^2+\b_2(\l)\vk+\b_3(\l)\big|,
$$
on the circle $|\vk|=R\|\gu\|^{1\/2}$ for some $R>0$ large enough.
Then, due to Rouch\'e's theorem, the function $D(\l,1+\vk)$
has exactly three zeros $\vk_1,\vk_2,\vk_3$ inside the disc
$|\vk|<R\|\gu\|^{1\/2}$. This yields \er{multneib0}.

ii) The estimate \er{multneib0} implies $|\kappa|<\kappa_*$.
The identity \er{cM} gives
\[
\lb{asD7}
D(\l,\t)=\b_3(\l)+\sqrt{2| p_0|}\kappa\b_2(\l)+| p_0|\kappa^2\b_4(\l)
+\tf{1}{6}(2| p_0|)^{3\/2}\kappa^3\b_5(\l)+\a_7(\l,\kappa),
\]
where $|\a_7(\l,\kappa)|\le C\|\gu\|^2$, $\b_2,\b_3$ are given by \er{beta123},
$$
\b_4=4T-T_--9,\qq \b_5=8T-T_--27.
$$
The asymptotics \er{asTT-at0} imply
\[
\lb{est4T-T-}
|\b_4(\l)|\le C\|\gu\|,\qq \b_5(\l)=-6+\a_{11}(\l),
\]
where   $|\a_{11}(\l)|\le C\|\gu\|$, for some $C>0$.
Substituting the asymptotics \er{estT-T-} and \er{est4T-T-} into \er{asD7}
and using $|p_0|\ge c_0\|\gu\|$, we obtain \er{defellell0}.~\BBox

\medskip

Due to \er{defellell0},
the identity  $|\t_j(\l)|=|\t_k(\l)|$ for some $j,k=1,2,3,j\ne k$,
$\l\in\mK$,
is equivalent to the identity
$\Re \kappa_j(\z)=\Re \kappa_k(\z)$,
where $\l=(2| p_0|)^{3\/2}\z$, $\z\in U$,
the disc $U$ is given by \er{dommU},
$\kappa_j,\kappa_k$ are distinct zeros
of the function $\ell(\z,\cdot)$.

First, we examine the unperturbed equation
\[
\lb{unpell0}
\ell_0(\z,\wt\kappa)=\wt\kappa^3+s\wt\kappa-\z=0,\qq \z\in U.
\]
Three solutions $\wt\kappa_j(\z)$ to this equation
are three branches of the root function $\wt\kappa(\z),\z\in U$.
Branch points $\z_0^\pm$ of this function satisfy
\[
\lb{z0kappa0}
\z_0^\pm=\pm\fr{2}{3\sqrt3} \ca i,&s=1 \\  1,&s=-1 \ac,\qq
\wt\kappa(\z_0^\pm)=\pm\frac{1}{\sqrt3} \ca i,&s=1 \\  -1,&s=-1 \ac.
\]
The numbers $\wt\kappa_j$ satisfy
$\Re \wt\kappa_1\le\Re \wt\kappa_2\le\Re \wt\kappa_3$
for all $\z\in U$.
Moreover, $\wt\kappa_j(\ol\z)=\ol{\wt\kappa_j}(\z)$ for all $j=1,2,3,\z\in U$.

\begin{lemma}
Each function $\wt\kappa_j,j=1,2,3$
is analytic on the domain $\wt U_j$, where
\[
\lb{defcR123U}
\wt U_1=U\sm(\wt\g_{12}\cup\wt\g_{13}),\qq
\wt U_2=U\sm(\wt\g_{12}\cup\wt\g_{13}\cup\wt\g_{23}),
\qq \wt U_3=U\sm(\wt\g_{13}\cup\wt\g_{23}),
\]
the curves $\wt\g_{12},\wt\g_{23}$, and $\wt\g_{13}$ in $U$ are given by
\[
\lb{defGa123U}
\begin{aligned}
\wt\g_{12}=U\cap\ca [\z_0^+,+\iy), & s<0\\ [0,+\iy), & s>0\ac,\qq
\wt\g_{23}=U\cap\ca(-\iy,\z_0^-], & s<0\\(-\iy,0], & s>0\ac,
\\
\wt\g_{13}=\ca\es,&  s<0\\ [\z_0^-,\z_0^+],&  s>0\ac.
\end{aligned}
\]
Moreover, $\Re\wt\kappa_1(\z)<\Re\wt\kappa_2(\z)<\Re\wt\kappa_3(\z)$ for all
$\z\in U\sm(\wt\g_{12}\cup\wt\g_{13}\cup\wt\g_{23})$ and
\[
\lb{k123U}
\begin{aligned}
\wt\kappa_1(\z\pm i0)=\wt\kappa_2(\z\mp i0),\ \
\forall\ \ \z\in\wt\g_{12},
\qq
\wt\kappa_2(\z\pm i0)=\wt\kappa_3(\z\mp i0),\ \
\forall\ \ \z\in\wt\g_{23},
\\
\wt\kappa_1(\z\pm 0)=\wt\kappa_3(\z\mp 0),\qq
\forall\ \ \z\in\wt\g_{13},\qq
\wt\kappa_1(- 0)=\wt\kappa_3(+ 0).
\end{aligned}
\]
\end{lemma}

\no {\bf Proof.}
Formally, Eq.~\er{unpell0} coincide with Eq.~\er{cecc}.
Then Proposition~\ref{Propcc} gives the results.~\BBox

\subsection{Local structure of the sheets and branch cuts}

Now we consider the perturbed equation $\ell(\z,\wt\kappa)=0$.
Let $\kappa_j(\z)$ be the zeros of the perturbed equation
$\ell(\z,\kappa)=0$, satisfying the conditions
$\kappa_j(\z)=\wt\kappa_j(\z)+o(1)$, as $\|\gu\|\to 0$.
The points $\z^\pm=(2| p_0|)^{-{3\/2}}r_0^\pm$ are
branch points of the function $\kappa(\z)$ in $U$.

\begin{lemma}
\lb{Lmlkappajk}
 Let $\gu\in\cB(\ve)$, let $q_0=0,p_0\ne 0$, and let $| p_0|\ge c_0\|\gu\|$
 for some $c_0>0$ independent of $\gu$.
Then

i) Each function $\kappa_j,j=1,2,3$,
is analytic on the domain $U_j$, where
\[
\lb{defcR123Ue}
U_1=U\sm(\g_{12}\cup\g_{13}),\qq
U_2=U\sm(\g_{12}\cup\g_{13}\cup\g_{23}),
\qq U_3=U\sm(\g_{13}\cup\g_{23}),
\]
the curves $\g_{jk}$ in $U$ satisfy
\[
\lb{pertslit}
\dist(\g_{jk},\wt\g_{jk})\le C\|\gu\|^{1\/2},
\]
for all $j,k=1,2,3$, $ j\ne k$.

ii) The curves $\g_{jk}$ satisfy
\[
\lb{defGa123Ue}
\begin{aligned}
\g_{12}=U\cap\ca [\z^+,+\iy), & s<0\\ [\z_0,+\iy), & s>0\ac,\qq
\g_{23}=U\cap\ca(-\iy,\z^-], & s<0\\(-\iy,\z_0], & s>0\ac,
\\
\g_{13}=\ca\es,&  s<0\\ \g_+\cup\g_-,&  s>0\ac,
\end{aligned}
\]
for some $\z_0\in\R$ such that $|\z_0|\le  C\|\gu\|^{1\/2}$, $C>0$,
the smooth curve $\g_+$ connects the points $\z_0$ and $\z_+$,
the curve $\g_-$ is symmetric to the curve $\g_+$ with respect to real axis.
Moreover, $\Re\kappa_1(\z)<\Re\kappa_2(\z)<\Re\kappa_3(\z)$ for all
$\z\in U\sm(\g_{12}\cup\g_{13}\cup\g_{23})$ and
\[
\lb{k123Ue}
\begin{aligned}
\kappa_1(\z\pm i0)=\kappa_2(\z\mp i0),\ \
\forall\ \ \z\in\g_{12},
\qq
\kappa_2(\z\pm i0)=\kappa_3(\z\mp i0),\ \
\forall\ \ \z\in\g_{23},
\\
\kappa_1(\z\pm 0)=\kappa_3(\z\mp 0),\qq
\forall\ \ \z\in\g_{13},\qq
\kappa_1(- 0)=\kappa_3(+ 0).
\end{aligned}
\]

\end{lemma}

\no {\bf Proof.} i) Let $\gu\in\cB(\ve)$ and let $ |p_0|\ge c_0\|\gu\|$.
The lines $\g_{jk}$ and $\wt\g_{jk}$ satisfy
\[
\lb{gikgikwt}
\g_{jk}=\{\z\in U:\Re(\kappa_j(\z)-\kappa_k(\z))=0\},\qq
\wt\g_{jk}=\{\z\in U:\Re(\wt\kappa_j(\z)-\wt\kappa_k(\z))=0\}.
\]
Let $\z\in U$ and let the point $\z$ be separated from the branch points
$\z_0^\pm$ by a distance $\epsilon$, that is,
$\min\{|\z-\z_0^+|,|\z-\z_0^-|\}>\epsilon$
for some $\epsilon>0$.
Then $\wt\kappa^2(\z)$ is separated from $\wt\kappa^2(\z_0^\pm)=-\fr{s}{3}$
by some distance $\epsilon_1>0$, that is,
 $|\wt\kappa^2(\z)+\fr{s}{3}|>\epsilon_1$.
Let $\wt\kappa(\z)$ be a zero of $\ell_0(\z,\cdot)$ and
let $\kappa(\z)$ be a zero of $\ell(\z,\cdot)$ such that
$\kappa(\z)=\wt\kappa(\z)+\d$.
Then the definitions \er{defellell0} give
$$
\ell(\z,\kappa)
=3\wt\kappa^2\d+s\d+\a(\z,\kappa)+O(\d^2)=0.
$$
The estimate \er{estalpa} yields
$$
|\d|=|\kappa(\z)-\wt\kappa(\z)|\le C\|\gu\|^{1\/2},
$$
for some $C>0$. This estimate and the relations \er{gikgikwt} produce \er{pertslit}
at points outside the neighborhoods of the branch points.

Now, we will examine the neighborhoods of the branch points.
Consider the neighborhood of $\z^+$, the case $\z^-$
can be considered similarly.
The point $r_0^+$ is a simple branch point of the function $\tau(\l)$,
then the point $\z^+$ is a simple branch point of the function $\kappa(\z)$.
Let $\kappa_j(\z)$ and $\kappa_k(\z)$ be the zeros of the function
$\ell(\z,\cdot)$ such that $\kappa_j(\z^+)=\kappa_k(\z^+)$.
Then the function $G(\z)=(\kappa_j(\z)-\kappa_k(\z))^2$ is analytic
on the domain $|\z-\z^+|<|\z^+-\z^-|$
and $\z^+$ is a simple zero of the function $G$.

The point $\z_0^+$ is
the corresponding branch point of the function
$\wt\kappa(\z)$.
Let $\wt\kappa_j(\z)$ and $\wt\kappa_k(\z)$ be the zeros of the function
$\ell_0(\z,\cdot)$ such that $\wt\kappa_j(\z_0^+)=\wt\kappa_k(\z_0^+)$.
Then the function $G_0(\z)=(\wt\kappa_j(\z)-\wt\kappa_k(\z))^2$ is analytic
on the domain $|\z-\z_0^+|<|\z_0^+-\z_0^-|=\fr{4}{3\sqrt3}$
and $\z_0^+$ is a simple zero of the function $G_0$.

The estimate \er{asro0pne0} shows that $|\z^+-\z_0^+|<\fr{1}{3\sqrt3}$
and $||\z^+-\z^-|-\fr{4}{3\sqrt3}|<\fr{1}{3\sqrt3}$, than
the functions $G$ and $G_0$ are analytic on the domain
$|\z-\z_0^+|<\fr{2}{3\sqrt3}$.
Assume that
\[
\lb{estG-G_0}
\max_{|\z-\z_0^+|<\d}|G(\z)-G_0(\z)|\le C\|\gu\|^{1\/2},
\]
for some $C>0$, where $\delta>0$ is independent of $\|\gu\|$.
Since $G=(\kappa_j-\kappa_k)^2$, the condition
$\Re\kappa_j=\Re\kappa_k$ is equivalent to
$\Im G=0$, $\Re G\le0$.
As $G$ is conformal in a sufficiently small
neighborhood of its simple zero, the corresponding local
identification curve is the inverse image under $G$ of a segment of
the negative real axis; it deviates from the unperturbed curve by
$O(\|\gu\|^{1\/2})$, that is, the distance between the curves
$\Im G(\z)=0$, $\Re G(\z)\le0$ and $\Im G_0(\z)=0$, $\Re G_0(\z)\le0$
is no greater than $C\|\gu\|^{1\/2}$.
This gives \er{pertslit} in the neighborhoods of the branch points.

We obtain the estimate \er{estG-G_0}
of $|G-G_0|$ near the positive branch point $\z^+$
for $s=-1$. The other cases are treated in the same way.
The unperturbed equation is
$$
\ell_0(\z,\wt\kappa)=\wt\kappa^3-\wt\kappa-\z=0,
$$
see \er{unpell0}.
Its positive branch point and the corresponding double root are
$\z_0^+=\tf{2}{3\sqrt3}$, $\kappa_0:=\wt\kappa(\z_0^+)=-\tf1{\sqrt3}$,
see \er{z0kappa0}.
Set
$$
\theta=\z-\z_0^+,\qq|\theta|\le\tf{2}{3\sqrt3},\qquad x=\kappa-\kappa_0
=\wt\kappa+\tf1{\sqrt3}.
$$
Then $\ell(\z,\kappa)=0$ is equivalent to
\[
\lb{Eqx}
x^3-\sqrt3\,x^2-\theta
+\a\big(\z,x-\tf1{\sqrt3}\big)=0,
\]
where $\ell(\z,\kappa)$ is given by \er{defellell0}.
Let $x_1=\kappa_j-\kappa_0$, $x_2=\kappa_k-\kappa_0$
be the two roots that coalesce at the nearby
branch point $\z^+$. Introduce
$$
y=\frac{x_1+x_2}{2}=\tf{1}{2}(\kappa_j+\kappa_k-2\kappa_0),\qquad
h=\frac{x_1-x_2}{2}=\tf{1}{2}(\kappa_j-\kappa_k),\qquad t=h^2.
$$
Then $x_1=y+h$, $x_2=y-h$ and, with $G=(\kappa_j-\kappa_k)^2$, we have $G=4t$.
Write
$$
\a_+=\frac12\left(\a(\z,\kappa_0+y+h)+\a(\z,\kappa_0+y-h)\right),
\qq
\a_- =\frac{\a(\z,\kappa_0+y+h)-\a(\z,\kappa_0+y-h)}{2h}.
$$
Both expressions extend analytically in $(\z,y,t)$ through $h=0$.
Indeed, their Taylor series in $h$ contain only even powers.
Due to the estimate \er{estalpa},
$|\a|\le C\eta$ holds on a fixed complex neighborhood of
$(\z_0^+,\kappa_0)$, then Cauchy's estimates give
$|\pa_\kappa\a(\z,\kappa)|\le C_1\eta$ on a smaller neighborhood,
which yields
$|\a_+|+|\a_-|\le C_2\eta$, for some $C,C_1,C_2>0$,
where $\eta=\|\gu\|^{1/2}$.

Adding and subtracting Eqs.~\er{Eqx} for $x_1=y+h$ and $x_2=y-h$
gives two equations for $y$ and $t=h^2$:
$$
\begin{aligned}
y^3-\sqrt3\,y^2+(3y-\sqrt3)t-\theta+\a_+&=0,\\
3y^2-2\sqrt3\,y+t+\a_-&=0.
\end{aligned}
$$
The second equation gives
\[
\lb{t}
t=2\sqrt3\,y-3y^2-\a_-,
\]
and then the first one implies
$$
\mF(y)=-\theta+\a_+-(3y-\sqrt3)\a_-,\qquad\text{where}\ \
\mF(y)=8y^3-8\sqrt3\,y^2+6y.
$$
For the unperturbed roots, the corresponding functions $y_0,t_0$
satisfy
\[
\lb{F0t0G0}
\mF(y_0)=-\theta,\qquad
 t_0=2\sqrt3\,y_0-3y_0^2,\qquad G_0=4t_0.
\]
Since $\mF'(0)=6$, the implicit-function theorem gives analytic
functions $y_0(\z),t_0(\z)$ for $|\theta|<\delta$, with $\delta>0$
sufficiently small. For sufficiently small $\eta$, the perturbed
functions $y(\z),t(\z)$ are analytic on the same (possibly smaller)
disc, and
\[
\lb{esty-y0}
|y-y_0|\le C\eta.
\]
In fact,
$$
|\mF(y)-\mF(y_0)|=|\a_+-(3y-\sqrt3)\a_-|\le C\eta,
$$
whereas
$$
\mF(y)-\mF(y_0)
=(y-y_0)\big(8(y^2+yy_0+y_0^2)
-8\sqrt3(y+y_0)+6\big).
$$
For sufficiently small $\eta$ and $|\theta|$, $y$ and $y_0$
are small and we have $|8(y^2+yy_0+y_0^2)-8\sqrt3(y+y_0)+6|\ge c>0$,
which yields \er{esty-y0}.

Consequently, by shrinking $\delta$ if necessary,
and using \er{t} and \er{F0t0G0}, we obtain
$$
\begin{aligned}
|t-t_0|&\le C\big(|y-y_0|+|\a_-|\big)\le C\eta,\\
|G(\z)-G_0(\z)|&=4|t-t_0|\le C\eta,
\qquad |\z-\z_0^+|<\delta,
\end{aligned}
$$
where $\delta>0$ is independent of $\|\gu\|$.

ii)   Let $s>0$. The identities \er{k123U}
imply $\wt\g_{13}=[\z_0^-,\z_0^+]$.
The identity \er{symmmult} shows that $\g_{13}$ is symmetric with
respect to the real axis.
The identities \er{k123U} show that
$\wt\g_{12}=U\cap\R_+$, $\wt\g_{23}=U\cap\R_-$.
The function $\varrho(\l)<0$ on the interval $(r_{-1}^+,r_1^-)$.
Therefore, there are two multipliers for these $\l$,
each of which is conjugate with the other. This implies that
the curves $\g_{12}$ and $\g_{23}$ are real and satisfy
$\g_{12}=U\cap [\z_0,+\iy)$, $\g_{23}=U\cap(-\iy,\z_0]$,
where $\z_0=\g_{13}\cap\R$.

If $s<0$, then the identities \er{k123U} give
$\wt\g_{12}=U\cap [\z_0^+,+\iy)$, $\wt\g_{23}=U\cap(-\iy,\z_0^-]$.
The function $\varrho(\l)<0$ on the intervals $(r_{-1}^+,r_0^-)$
and $(r_0^+,r_1^-)$.
Therefore, there are two multipliers for these $\l$,
each of which is conjugate with the other. This implies that
the curves $\g_{12}$ and $\g_{23}$ are real and satisfy
$\g_{12}=U\cap [\z_0^+,+\iy)$, $\g_{23}=U\cap(-\iy,\z_0^-]$.~\BBox

Now, by using the results of Lemma~\ref{Lmlkappajk}, we describe
the multiplier curve in the neighborhood of zero.

\begin{lemma}
\lb{Thmcat0}
Let $\gu\in\cB_1(\ve)$, let $q_0=0,p_0\ne 0$, and let $ |p_0|\ge c_0\|\gu\|$ for
some $c_0>0$ independent of $\gu$.
Then each function $\t_j,j=1,2,3$, is analytic on the domain $\cR_j\cap\mK$,
where $\cR_j$ are defined by \er{defcR123} and
$\mK$ is given by \er{dommKU}.
Moreover, $|\t_1(\l)|<|\t_2(\l)|<|\t_3(\l)|$ for all
$\l\in\mK\sm(\G_{12}\cup\G_{13}\cup\G_{23})$, where
$\G_{12}$, $\G_{13}$, and $\G_{23}$ are defined by \er{defGa123}
and \er{defGa13}. Furthermore,
$$
\t_1(\l\pm i0)=\t_2(\l\mp i0),\ \ \forall\  \l\in\G_{12}\cap\mK,\qq
\t_2(\l\pm i0)=\t_3(\l\mp i0),\ \ \forall\ \l\in\G_{23}\cap\mK,
$$
$$
\t_1(\l\pm 0)=\t_3(\l\mp 0),\qq \forall\ \l\in\G_{13}\cap\mK.
$$

\end{lemma}

\no {\bf Proof.}
Lemma~\ref{Lmlkappajk} and the identities
$\t_j(\l)=e^{\sqrt{2| p_0|}\kappa_j(\z)},j=1,2,3$, and
$\l=(2| p_0|)^{3\/2}\z$
yield the needed results.~\BBox

\subsection{Global construction of the multiplier curve}
We prove Theorem~\ref{Thmc}.

\medskip

\no {\bf Proof of Theorem~\ref{Thmc}.}
With the results of Lemmas~\ref{Thmcout0}
and \ref{Thmcat0}, we only need to prove
the identities
\[
\lb{multinring}
\begin{aligned}
\t_1(\l\pm i0)=\t_2(\l\mp i0),\qq
\t_3(\l+i0)=\t_3(\l-i0),\qq
\l\in(8| p_0|^{3\/2},1),
\\
\t_2(\l\pm i0)=\t_3(\l\mp i0),\qq
\t_1(\l+i0)=\t_1(\l-i0),\qq
\l\in(-1,-8| p_0|^{3\/2}),
\end{aligned}
\]
and the estimates
\[
\lb{estt123}
\begin{aligned}
|\t_1(\l)|<|\t_2(\l)|,\ \
\l\in \{\l\in\C:8| p_0|^{3\/2}<|\l|<1,\arg\l\in(0,2\pi)\},
\\
|\t_2(\l)|<|\t_3(\l)|,\ \
\l\in \{\l\in\C:8| p_0|^{3\/2}<|\l|<1,\arg\l\in(-\pi,\pi)\}.
\end{aligned}
\]

We prove the identities \er{multinring}.
In fact, there are no ramifications and
$\varrho<0$ on the intervals $(-1,-8| p_0|^{3\/2})$
and  $(8| p_0|^{3\/2},1)$, then one of the multipliers is real,
while the other two are non-real and conjugate with each other.
Due to the continuity,
$\t_3(\l)$ is real and $\t_1(\l)=\ol{\t_2(\l)}$,
for all $\l\in(8| p_0|^{3\/2},1)$.
Similarly,  the multiplier
$\t_1$ is real and $\t_2=\ol{\t_3}$ on the interval
$(-1,-8| p_0|^{3\/2})$. This proves the identities \er{multinring}.

We prove the estimates \er{estt123}.
First of all, we prove that
\[
\lb{t1<t2t3}
|\t_1(\l)|<\min\{|\t_2(\l)|,|\t_3(\l)|\},\qq\forall\ \
\l\in I_-=(-1,-8| p_0|^{3\/2}).
\]
Let $\l\in I_-$.
Then $\varrho(\l)<0$, $t:=\t_1$ is real and $a:=\t_2=\ol{\t_3}$ are non-real.
Moreover,
\[
\lb{idta}
t|a|^2=1.
\]
Consider the function $B$ defined by \er{AB}. For the unperturbed function
$B_0$, the identities \er{t01} give
\[
\lb{estlB0}
B_0(\l)=\tf{1}{2}\big(T_0(\l)-T_0^-(\l)\big)
=\sinh z+\sinh(\o z)+\sinh(\o^2 z)
=\fr{\l}{2}+3\sum_{n=1}^\iy\fr{\l^{2n+1}}{(6n+3)!}<
-\fr{|\l|}{2}.
\]
For all $|\l|<1$,
the estimates \er{estdTT-} imply
\[
\lb{estB-B0pr}
\big|B(\l)-B_0(\l)-\tf{1}{2}\big(T_1(\l)-T_1^-(\l)\big)\big|
\le C\|\gu\|^2.
\]
The identities \er{T1pn0} provide
$$
T_1=-2p_0\sum_{n=0}^\iy\frac{\l^n}{(3n+1)!},\qq
T_1^-=-2p_0\sum_{n=0}^\iy\frac{(-1)^n\l^n}{(3n+1)!},
$$
which yields
$$
\Big|T_1(\l)-T_1^-(\l)+\fr{p_0\l}{6}\Big|\le C|p_0||\l|^3.
$$
Substituting this estimate into \er{estB-B0pr}, we obtain
\[
\lb{estB-B0}
|B(\l)-B_0(\l)|\le C(\|\gu\||\l|+\|\gu\|^2),\qq |\l|<1.
\]
The estimates \er{estlB0} and \er{estB-B0} give
$$
B(\l)\le-\fr{|\l|}{2}+|B(\l)-B_0(\l)|
\le |\l|\Big(-\fr{1}{2}+ C(\|\gu\|+\frac{\|\gu\|^2}{|\l|})\Big)
\le |\l|\Big(-\fr{1}{2}+
C\Big(\|\gu\|+\frac{\|\gu\|^2}{8| p_0|^{3\/2}}\Big)\Big).
$$
The condition $ |p_0|\ge c_0\|\gu\|$ yields $\|\gu\|^2=o(| p_0|^{3\/2})$.
Then, for $\|\gu\|$ small enough, $B(\l)<0$ for all $\l\in I_-$.
The identity \er{cM} yields
\[
\lb{idDB<0}
2B(\l)=D(\l,1)=(t-1)|1-a|^2<0.
\]
The relations \er{idta} and \er{idDB<0} imply
$t<1,|a|=t^{-{1\/2}}>t$, which yields
\er{t1<t2t3}.

Consider the half-ring domains
$$
U_\pm=\{\l\in\C:8| p_0|^{3\/2}<|\l|<1\}\cap\C_\pm.
$$
Due to Lemma~\ref{Thmcat0} and  the estimate \er{t1<t2t3},
the harmonic function
$u(\l)=\log{|\t_2(\l)|\/|\t_1(\l)|}$ satisfies: $u(\l)>0$ on
the part $(-1,-8| p_0|^{3\/2})$ of the boundary $\pa U_+$
of the domain $U_+$
and $u(\l)\ge0$ on the rest of the boundary $\pa U_+$. Due to the maximum
principle, we obtain $|\t_1(\l)|<|\t_2(\l)|$ inside $U_+$.
Similarly, $|\t_1(\l)|<|\t_2(\l)|$ inside $U_-$.
This gives the first estimate in \er{estt123}.

The proof of the second one is similar.
In fact, repeating the previous arguments,
we get $B(\l)>0$ on the positive interval $(8| p_0|^{3\/2},1)$.
The multipliers satisfy $t:=\t_3(\l)>0$, $a:=\t_1(\l)=\ol{\t_2(\l)}$,
then
$D(\l,1)=2B(\l)=(t-1)|1-a|^2>0$. This yields $t>1,|a|=t^{-{1\/2}}<t$,
that is, $|\t_3(\l)|>|\t_1(\l)|=|\t_2(\l)|$.
Using the second estimates in \er{estt123} and the maximum principle,
we obtain the needed result.~\BBox

\section{Sharp High-Energy Spectral Asymptotics}
\setcounter{equation}{0}
\lb{SectIA}

\subsection{Refined Birkhoff asymptotics of the monodromy matrix}
Recall the following results from \cite{BK25}. Let
$(\l,\gu)\in\mD_0^+\ts\cB_1(\ve)$.
Consider the Birkhoff integral equation
\[
\lb{ineqX1}
 \cX_1=\1_{3}+\tf{1}{z^2}K_1\cX_1,
\]
see \cite[Eq.~(2.59)]{BK25},
on the space $C([0,1])$ of continuous $3\ts 3$ matrix-valued functions,
where $K_1$ is a bounded operator in this space given by
\[
\lb{4g.dcLipr}
(K_1 \cX_1)_{\ell j}(x,\l)=\int_0^1K_{1,\ell j}(x,s,\l)
( F_1  \cX_1)_{\ell j}(s,\l)ds
\qqq\forall\qq\ell ,j=1,2,3,
\]
where
\[
\lb{Kljpr}
K_{1,\ell j}(x,s,\l)= \ca \ \
e^{z\int_s^x(\Theta_\ell(u,\l)-\Theta_j(u,\l))du}\chi(x-s),
\ \ \  \ell <j\\
-e^{-z\int_x^s(\Theta_\ell(u,\l)-\Theta_j(u,\l))du}\chi(s-x), \ \ \
\ell \ge j\ac,\qq \chi(s)=\ca 1,\ s\ge 0\\ 0,\ s<0\ac,
\]
\[
\lb{Phi1Theta}
\Theta=\O-{p\O^{2}\/3z^2}-{q\O\/3z^3}-{pp'\O^{2}\/27z^5},
\qq
 F_1=z^2\Big(U_1^{-1}\big(z\O U_1 +{ F_0 U_1\/z}-U_1'\big)-z\Theta\Big),
\]
\[
\lb{defcU1}
U_1=\1_3+{p\O_3\/3z^2},\qq
\O_3={i\/\sqrt3}\ma 0&\o&-\o\\-\o^2&0&\o^2\\1&-1&0\am,
\]
$F_0$ has the form \er{cK12}.
It is proved in \cite[Lm~2.3]{BK25} that
the function $F_1$, given by \er{Phi1Theta}, satisfies
\[
\lb{F1jj=0}
 F_{1,jj}=0,\qq j=1,2,3,\qq
\sup_{x\in[0,1]}| F_1(x,\l)|\le C\|\gu\|_1,\qq
\sup_{x\in[0,1]}\big| F_1(x,\l)-\tf{ L}{3} \big|\le
\tf{C}{|z|}\|\gu\|_1^2,
\]
for some $C>0$,
where the norm $\|\cdot\|_1$ is defined by \er{defcH1}, $ L$ is given by
\[
\lb{defmL1L}
 L=\ma 0&-\o v&-\o \ol v\\
-\o^2 \ol v&0&-\o^2v\\
-v&-\ol v&0\am,
\]
$v$ is given by \er{defv}.
Moreover,
\[
\lb{estK1}
\max_{(x,s,\l)\in[0,1]^2\ts\mD_0^+}|K_1(x,s,\l)|\le C,
\]
for some $C>0$.
It was proved in \cite[Lm~2.5]{BK25} that
for each $\l\in\mD_0^+$
 Eq.~\er{ineqX1} has the unique solution $\cX_1$ in the space $C([0,1])$ and
the function $\cX_1$ satisfies
\[
\lb{estcXimp'}
\sup_{x\in[0,1]}\big| \cX_1(x,\l)\big|\le C_0,\qq
\sup_{x\in[0,1]}
\Big| \cX_1(x,\l)-\sum_{n=0}^{\ell}{\mR_n(x,\l)\/z^{2n}}\Big|
\le {C_\ell\|\gu\|_1^{\ell+1}\/|z|^{2(\ell+1)}},\qq \ell=0,1,2,...
\]
for some $C_\ell>0$, where
the functions $\mR_n(x,\l)$ are given by
\[
\lb{defmRn}
\mR_n=K_1^n\1_3.
\]
They satisfy
\[
\lb{estmRn}
\max_{x\in[0,1]}|\mR_n(x,\l)|\le C\|\gu\|_1^n,\qq\forall\qq(n,\l)\in\N\ts\mD_0^+,
\]
for some $C>0$. Due to \cite[Lm~2.5]{BK25},
the function $\mR_1$ satisfies
\[
\lb{estKI3}
\sup_{x\in[0,1]}\Big|\mR_1(x,\l)
-{1\/3}\int_0^1L_1(x,s,\l)ds\Big|
\le{C\|\gu\|_1^2\/|z|},
\]
for some $C>0$,
where $L_1$ is given by
\[
\lb{defL1}
L_{1,lj}=K_{0,lj}L_{lj},\qq l,j=1,2,3,
\]
where $K_{0,lj}$ are given by \er{defKie} and $L$ has the form \er{defmL1L}.
The matrix $L_1$ satisfies
{\small
\[
\lb{idL0}
L_1(x,t,\l)
=\ma 0&-\o e^{i\sqrt3z(x-t)}\chi(x-t)v(t)&-\o e^{-i\sqrt3\o^2z(x-t)}\chi(x-t)\ol v(t)\\
\o^2 e^{-i\sqrt3z(x-t)}\chi(t-x)\ol v(t)&0&-\o^2e^{i\sqrt3\o z(x-t)}\chi(x-t)v(t)\\
e^{i\sqrt3\o^2z(x-t)}\chi(t-x)v(t)&e^{-i\sqrt3\o z(x-t)}\chi(t-x)\ol v(t)&0\am\!\!,
\]
}
see \cite[Eq.~(3.9)]{BK25}. Moreover,
\[
\lb{cKjj=0}
\mR_{1,jj}(0,\l)=\mR_{1,jj}(1,\l)=0,\qq j=1,2,3,
\]
see \cite[Eq.~(4.11)]{BK25}.

\begin{lemma} Let $(\l,\gu)\in\mD_0^+\ts\cB_1(\ve)$.
Then the function $F_1$ satisfies
\[
\lb{defPwtQbet}
\sup_{x\in\R}\Big| F_1(x,\l)-{ L\/3}-{p^2(x)P_1\/9z} \Big|\le
{C\|\gu\|_1^2\/|z|^2},
\]
for some $C>0$, where $L$ is given by \er{defmL1L}, $P_1=\O_1P-P\O^2$,
\[
\lb{defW1ss}
P={i\/\sqrt3}\ma 0&\o&-\o\\-\o^2&0&\o^2\\1&-1&0\am,
\]
$\O_1$ and $\O_2$ are given by \er{cK12}.
Moreover,
\[
\lb{estKI3imp}
\sup_{x\in[0,1]}\Big|\mR_1(x,\l)
-{1\/3}\int_0^1L_1(x,s,\l)ds\Big|
\le{C\|\gu\|_1^2\/|z|^2},
\]
\end{lemma}

\no {\bf Proof.} Using the definition \er{Phi1Theta} and repeating
the calculations from the proof of \cite[Lm~2.3]{BK25} we obtain
\er{defPwtQbet}.

We prove \er{estKI3imp}.
Let $(\l,\gu)\in\mD_0^+\ts\cB_1(\ve)$ and
let $1\le l,j\le 3$. Then the definitions \er{4g.dcLipr} and \er{defmRn} imply
$$
\mR_{1,lj}(x,\l)=
\int_0^1K_{1,lj}(x,s,\l)F_{1,lj}(s,\l)ds.
$$
The estimates \er{defPwtQbet} and \er{estK1} give
$$
\sup_{x\in[0,1]}\Big|\mR_{1,lj}(x,\l)
-{1\/3}\int_0^1K_{1,lj}(x,s,\l)L_{lj}(s)ds
-{P_1\/9z}\int_0^1K_{1,lj}(x,s,\l)p^2(s)ds\Big|\le{C\|\gu\|_1^2\/|z|^2},
$$
for some $C>0$.
Integrating by parts in
$\int_0^1K_{1,lj}(x,s,\l)p^2(s)ds$ we obtain
\[
\lb{K1-K1L}
\sup_{x\in[0,1]}\Big|\mR_{1,lj}(x,\l)
-{1\/3}\int_0^1K_{1,lj}(x,s,\l)L_{lj}(s)ds\Big|
\le{C\|\gu\|_1^2\/|z|^2},
\]
for some $C>0$. If $l=j$, then, due to \er{F1jj=0}, $F_{1,jj}=0$.
The definition \er{defmRn} gives $\mR_{1,jj}=0$.
The definition \er{idL0} implies  $L_{1,jj}=0$.
The estimate \er{estKI3} follows immediately.
If $l<j$, then \er{Kljpr} yields
$$
\int_0^1K_{1,lj}(x,s,\l)L_{lj}(s)ds
=\int_0^xe^{z\int_s^x(\Theta_l(u,\l)-\Theta_j(u,\l))du}L_{lj}(s)ds,
$$
for all $x\in[0,1]$. The definition \er{defKie} gives
$$
\int_0^1K_{0,lj}(x,s,\l)L_{lj}(s)ds
=\int_0^xe^{z(x-s)(\o^l-\o^j)}L_{lj}(s)ds.
$$
Then
\[
\lb{K1-K0}
\int_0^1\!\big(K_{1,lj}(x,s,\l)-K_{0,lj}(x,s,\l)\big)L_{lj}(s)ds
=\int_0^x\!\Big(e^{z\int_s^x(\Theta_l(u,\l)-\Theta_j(u,\l))du}
-e^{z(x-s)(\o^l-\o^j)}\Big)L_{lj}(s)ds.
\]
The definition \er{Phi1Theta} implies
$$
\Theta_\ell-\Theta_j
=\o^\ell-\o^j-{p\/3z^2}(\o^{2\ell}-\o^{2j})-{q\/3z^3}(\o^\ell-\o^j)
-{pp'\/27z^5}(\o^{2\ell}-\o^{2j}),
$$
$$
e^{z\int_s^x(\Theta_\ell-\Theta_j)du}
=e^{z(\o^\ell-\o^j)(x-s)}
\Big(1-{\o^{2\ell}-\o^{2j}\/3z}\int_s^xpdu
+{\a_1(x,\l)\/z^2}\Big),
$$
where $|\a_1(x,\l)|\le C\|\gu\|$,
for some $C>0$.
The identity \er{K1-K0} yields
\[
\lb{intK1-K0}
\int_0^1\!\big(K_{1,lj}(x,s,\l)-K_{0,lj}(x,s,\l)\big)L_{lj}(s)ds
\!=\!\!\int_0^x\!e^{z(\o^l-\o^j)(x-s)}\Big({\o^{2j}-\o^{2l}\/3z}\!\int_s^x\!pdu
+{\a_1(x,\l)\/z^2}\Big)L_{lj}(s)ds.
\]
Integrating by parts we obtain
$$
\Big|\int_0^xe^{z(\o^\ell-\o^j)(x-s)}\Big(\int_s^xp(u)du\Big)ds\Big|\le
{C\|\gu\|\/|z|},
$$
for some $C>0$. Then the identity \er{intK1-K0} and the definition
\er{defmL1L} give
$$
\Big|\int_0^1\big(K_{1,lj}(x,s,\l)-K_{0,lj}(x,s,\l)\big)L_{lj}(s)ds\Big|
\le{C\|\gu\|_1^2\/|z|^2},
$$
for some $C>0$. This estimate together with
the definition \er{defL1} and the estimate \er{K1-K1L} gives \er{estKI3imp}
for $l<j$. The proof for $l> j$ is similar.~\BBox

\subsection{Off-diagonal terms and Fourier coefficients}

Introduce the function
\[
\lb{defmU1mF1}
\mF_1(\l)=\cX_1^{-1}(0,\l)\cX_1(1,\l),
\]
We need the following estimates.

\begin{lemma}
Let $(\l,\gu)\in\mD_0^+\ts\cB_1(\ve)$.
Then

i) The matrix-valued function $\mF_1$ satisfies
\[
\lb{mFlj}
\Big|\mF_1(\l)-\1_3\Big|
\le {C\|\gu\|_1\/|z|^2},
\]
\[
\lb{4g.asG1ipr}
\Big|\mF_1(\l)-\1_3-{\mB_1(\l)\/z^2}\Big|
\le {C\|\gu\|_1^2\/|z|^{4}},
\]
for some $C>0$,
where the matrix $\mB_1$ has the form
\[
\lb{cB12}
\mB_1(\l)=\mR_1(1,\l)-\mR_1(0,\l),
\]
$\mR_1$ is defined by \er{defmRn}.
The matrix-valued function $\mB_1$ is analytic on $\mD_0^+$
and satisfies
\[
\lb{estmBj}
|\mB_1(\l)|\le C\|\gu\|_1,
\]
for all $\l\in\mD_0^+$ and
for some $C>0$. Moreover,
the diagonal entries of $\mB_1$ satisfy
\[
\lb{trcB1}
\mB_{1,jj}=0,
\]
for all $j=1,2,3$.

ii) The function $\mB_{1}$ satisfies
\[
\lb{estB1221}
\Big|\mB_{1,21}(\l)\mB_{1,12}(\l)-{\eta_1(\l)\/9}\Big|
\le{C\|\gu\|_1^3\/|z|^2},
\]
for some $C>0$, where
\[
\lb{w1-91}
\eta_1=\int_0^1e^{i\sqrt3zs}\ol v(s)ds\int_0^1e^{i\sqrt3z(1-t)}v(t)dt.
\]

\end{lemma}

\no {\bf Proof.}
i) The relations \er{mFlj}, \er{4g.asG1ipr},
\er{cB12}, and \er{trcB1} are proved
in \cite[Lm~4.2~ii]{BK25}.
The estimates \er{estmRn} give \er{estmBj}.

ii) The definition \er{cB12} gives
$$
\mB_{1,21}(\l)\mB_{1,12}(\l)=
\big(\mR_{1,21}(1,\l)-\mR_{1,21}(0,\l)\big)
\big(\mR_{1,12}(1,\l)-\mR_{1,12}(0,\l)\big).
$$
The definition \er{4g.dcLipr} implies
\[
\lb{cKjl=0j<l}
\mR_{1,jl}(0,\l)=0,\qq 1\le j<l\le 3,
\]
\[
\lb{mR1ljat0}
\mR_{1,lj}(1,\l)=0,\qq 1\le j\le l\le 3.
\]
Then
\[
\lb{mB1221}
\mB_{1,21}(\l)\mB_{1,12}(\l)=-\mR_{1,21}(0,\l)\mR_{1,12}(1,\l).
\]
The estimates \er{estKI3imp} imply
\[
\lb{estK1130K1131}
\Big|\mR_{1,21}(0,\l)\mR_{1,12}(1,\l)
-{1\/9}\int_0^1L_{1,21}(0,s,\l)ds
\int_0^1L_{1,12}(1,t,\l)dt\Big|
\le{C\|\gu\|_1^3\/|z|^2},
\]
for some $C>0$, where $L_1$ is given by \er{idL0}.
The definition \er{idL0} yields
\[
\lb{L11221}
\int_0^1L_{1,21}(0,s,\l)ds
\int_0^1L_{1,12}(1,t,\l)dt
=-\int_0^1e^{i\sqrt3zs} \ol  v(s)ds
\int_0^1e^{i\sqrt3z(1-t)}v(t)dt
=-\eta_1(\l),
\]
where $\eta_1$ is given by \er{w1-91}.
The identities \er{mB1221} and \er{L11221}
and the estimates \er{estK1130K1131} give \er{estB1221}.~\BBox

\subsection{Sharp asymptotics of ramifications}
In \cite[Cor~4.1~ii)]{BK25} we proved that
if $(\l,\gu)\in\mD_0^+\ts\cB_1(\ve)$ and  $ p_0= q_0=0$,
then
\[
\lb{factM1}
M(\l)= \mU_1(\l)e^{z\O}\mF_1(\l)\mU_1^{-1}(\l),\qq
M^{-1}(\l)= \mU_1(\l)\mF_1^{-1}(\l)e^{-z\O}\mU_1^{-1}(\l)
\]
where $\mF_1$ is given by \er{defmU1mF1},
$$
\mU_1(\l)=\cU(\l)\lt(\1_3+{ip(0)\/3\sqrt3z^2}
\ma 0&\o&-\o\\-\o^2&0&\o^2\\1&-1&0\am\rt)\cX_1(1,\l),
$$
$\cU$ is given by \er{defmaZ}.
We prove Theorem~\ref{ThAscs}.

\medskip
\no {\bf Proof of Theorem~\ref{ThAscs}.}
The estimate \er{as3pev} is proved in \cite[Th~1.1]{BK25}.

We prove \er{asramif}.
Let $(\l,\gu)\in\mD_3\ts\cB_1(\ve)$ and let $ p_0= q_0=0$.
The identity \er{factM1} shows that the multipliers
$\t_j(\l), j=1,2,3$, are the eigenvalues
of the matrix $e^{z\O}\mF_1(\l)$.
The estimate \er{4g.asG1ipr} gives
\[
\lb{defasmA}
e^{z\O}\mF_1(\l)=e^{z\O}\big(\1_3+\mA(\l)\big),\qq
\mA(\l)={\mB_1(\l)\/z^2}+{\mB_2(\l)\/z^{4}},\qq
|\mB_2(\l)|\le C\|\gu\|_1^2,
\]
for some $C>0$. Let $\t(\l)$ be a multiplier.
The normalized multipliers
$\kappa(\l)=e^{-\omega z}\tau(\l)$ are the eigenvalues 
of the matrix $e^{z(\O-\o\1_3)}\mF_1(\l)$. The identity \er{defasmA}
implies
\[
\lb{emF1-k}
e^{z(\O-\o\1_3)}\mF_1(\l)=e^{z(\O-\o\1_3)}\big(\1_3+\mA(\l)\big)
=e^{z(\Omega-\omega\1_3)}\mF_1(\lambda)
 =\begin{pmatrix}F(z)&U(z)\\ V(z)&d(z)\end{pmatrix},
\]
where $ \lambda=z^3$,
\[
\lb{defafuvd}
 \begin{aligned}
F&=\begin{pmatrix}
 1+\mA_{11}&\mA_{12}\\
 e^{-i\sqrt3z}\mA_{21}&e^{-i\sqrt3z}(1+\mA_{22})
 \end{pmatrix},
 &U&=\begin{pmatrix}\mA_{13}\\ e^{-i\sqrt3z}\mA_{23}\end{pmatrix},\\
 V&=e^{z(1-\omega)}(\mA_{31},\mA_{32}),
 &d&=e^{z(1-\omega)}(1+\mA_{33}),
 \end{aligned}
\]
and we used $e^{z(\omega^2-\omega)}=e^{-i\sqrt3z}$.
Here and below all matrix entries depend on $\lambda=z^3$.
For $n\in\N$ and for real $z$ in a fixed sufficiently small neighborhood of $z_n^0=\frac{2\pi n}{\sqrt3}$,
$|e^{z(1-\omega)}|\ge c e^{cn}$, and then $|d(z)|\ge c e^{cn}$, for some $c>0$. 
By \er{4g.asG1ipr}, \er{estmBj}, \er{trcB1}, and \er{defasmA} we have
\[
\lb{estAAuV}
 \|\mA\|\le \frac{C\|\gu\|_1}{n^2},\qquad
 |\mA_{jj}|\le\frac{C\|\gu\|_1^2}{n^4},\qquad
 \|U\|+\|e^{-z(1-\omega)}V\|\le\frac{C\|\gu\|_1}{n^2}.
\]
Consider the equation for a row vector $W(z)\in\mathbb C^{1\times2}$,
\[
\lb{eqforW}
 V+dW=W(F+UW),
 \qquad\text{or}\qquad
 W=-d^{-1}V+d^{-1}WF+d^{-1}WUW.
\]
Since $|d^{-1}|\le C e^{-cn}$ and
$\|d^{-1}V\|\le C\|\gu\|_1/n^2$, the right-hand side
is a contraction on a ball $\|W\|\le C\|\gu\|_1/n^2$.
Thus there is a unique such $W$, continuous and analytic in $z$, and
\[
 \|W(z)\|\le \frac{C\|\gu\|_1}{n^2}.
\]
Using \er{eqforW}, we have the exact similarity transformation
\[
 \begin{pmatrix}\mathbb I_2&0\\-W&1\end{pmatrix}
e^{z(\Omega-\omega\1_3)}\mF_1(\lambda)
 \begin{pmatrix}\mathbb I_2&0\\ W&1\end{pmatrix}
 =\begin{pmatrix}H&U\\0&d-WU\end{pmatrix},
 \qquad H=F+UW,
\]
which shows that the two normalized multipliers close to $1$ are
exactly the eigenvalues of the $2\times2$ matrix $H(z)$.
Moreover, the definitions \er{defafuvd} and the estimates  \er{estAAuV} give
\[
 H(z)=\begin{pmatrix}
 1+g_{11}(z)&\dfrac{\mB_{1,12}(\lambda)}{z^2}+g_{12}(z)\\[2mm]
 e^{-i\sqrt3z}\dfrac{\mB_{1,21}(\lambda)}{z^2}+g_{21}(z)
 &e^{-i\sqrt3z}+g_{22}(z)
 \end{pmatrix},
 \qquad |g_{jk}(z)|\le \frac{C\|\gu\|_1^2}{n^4}.
\]
Then the exact discriminant $\D=(\kappa_1-\kappa_2)^2=
e^{-2\omega z}(\tau_1-\tau_2)^2$ of the characteristic
polynomial of $H$ is
\[
\lb{idDeltaz}
 \begin{aligned}
 \Delta(z)&=(H_{11}-H_{22})^2+4H_{12}H_{21}\\
 &=(1-e^{-i\sqrt3z})^2+
 \frac{4e^{-i\sqrt3z}}{z^4}\mB_{1,12}(\lambda)
 \mB_{1,21}(\lambda)+R_n(z),
 \end{aligned}
\]
where
\[
\lb{estRn}
 |R_n(z)|\le C\left(
 \frac{\|\gu\|_1^2}{n^4}|1-e^{-i\sqrt3z}|
 +\frac{\|\gu\|_1^3}{n^6}\right).
\]
The identities \er{idDeltaz}  and
$$
 e^{i\sqrt3z}(1-e^{-i\sqrt3z})^2 =-4\sin^2\frac{\sqrt3z}{2},
$$
imply
\[
\lb{idfdel}
f(z):= e^{i\sqrt3z}\Delta(z)=-4\sin^2\frac{\sqrt3z}{2}+
 \frac{4}{z^4}\mB_{1,12}(\lambda)
 \mB_{1,21}(\lambda)+e^{i\sqrt3z}R_n(z),
\]
At $\lambda=r_n^\pm$, the two multipliers coalesce, hence
$\Delta(z_n^\pm)=0$, where
$z_n^\pm=z_n^0+\delta_n^\pm$.
Since $|\delta_n^\pm|\le1$, the last identity first yields
$ |\delta_n^\pm|\le C\|\gu\|_1/n^2$.
Using \er{estRn} again, we obtain
\[
\lb{est3dn}
 \big|3(\delta_n^\pm)^2
-\frac{4}{(z_n^\pm)^4}
 \mB_{1,12}(r_n^\pm)\mB_{1,21}(r_n^\pm)\Big|
\le\frac{C\|\gu\|_1^3}{n^6}.
\]
To replace the product at $r_n^\pm$ by its value at
$\lambda_n^0=(z_n^0)^3$, use \er{estB1221} and the explicit integral
representation \er{w1-91}. The latter gives, for real $z$ near $z_n^0$,
\[
 \left|\frac{d}{dz}\eta_1(z^3)\right|\le C\|\gu\|_1^2,
 \qquad \eta_1(\lambda_n^0)=|v_n|^2.
\]
Hence, since $|\delta_n^\pm|\le C\|\gu\|_1/n^2$,
\[
\Big| \mB_{1,12}(r_n^\pm)\mB_{1,21}(r_n^\pm)
 -\frac{|v_n|^2}{9}\Big|\le\frac{C\|\gu\|_1^3}{n^2}.
\]
Then the estimate \er{est3dn} gives
\[
| (\delta_n^\pm)^2 -w_n^2|
\le \frac{C\|\gu\|_1^3}{n^6},\qq w_n=\frac{2|v_n|}{\sqrt3(2\pi n)^2}.
\]
Moreover, the identity \er{idfdel} implies
\[
\lb{fnzn0+d}
f(z_n^0+\d)=3(w_n^2-\d^2)+O\Big(\frac{\|\gu\|_1^3}{n^6}\Big),
\qq \forall\ \ |\d|\le \frac{C\|\gu\|_1}{n^2}.
\]
To identify the signs, note that for real $z$ the third multiplier
$\tau_3(z^3)$ is real and simple. Since the monodromy matrix is
real, $T(z^3)$ is real as well, and therefore
\[
 e^{(\o-\o^2)z}\Delta(z)=f(z)=
 e^{z}(\t_1-\t_2)^2
 =e^z\Big((T(z^3)-\tau_3(z^3))^2-\frac4{\tau_3(z^3)}\Big)
 \in\R,
\]
we used here the identity $(\t_1-\t_2)^2=(T-\t_3)^2-{4\/\t_3}$.
If $w_n\le C_0\|\gu\|_1^{3/2}/n^3$,
both roots satisfy $|\delta_n^\pm|\le C\|\gu\|_1^{3/2}/n^3$,
so the asserted estimates are immediate. Otherwise,
for $C_0$ sufficiently large, the estimates \er{fnzn0+d} imply that the real continuous function
$f(z)$ is positive at $z=z_n^0$
and negative at $z=z_n^0\pm2w_n$. It therefore has a zero
on each side of $z_n^0$. As there are exactly two zeros in
$\cD_n$, their ordering fixes the signs in the following formula.
Therefore
\[
\Big| \delta_n^\pm
 \mp\frac{2|v_n|}{\sqrt3(2\pi n)^2}\Big|
 \le\frac{C\|\gu\|_1^{3/2}}{n^3}.
\]
Finally, $r_n^\pm=(z_n^0+\delta_n^\pm)^3$ gives \er{asramif}.~\BBox

\appendix
\section{Auxiliary Estimates for Floquet Multipliers}
\setcounter{equation}{0}
\lb{SectApp}

The function
\[
\lb{t1-t2}
(\t_1-\t_2)^2
=(T-\t_3)^2-{4\/\t_3}
\]
is analytic on the domain
$$
\Pi=\{\l\in\C\sm(-\iy,0]:|\l|>1,|\Im z|<2\},
$$
and real on $[1,+\iy)$.
We will need the following estimates in our next paper \cite{BK26x}.

\begin{lemma} Let $\gu\in\cB(\ve)$. Then
\[
\lb{t1-t2w}
\begin{aligned}
|\t_1(\l,\gu)-\t_2(\l,\gu)|\ge C_1e^{-{1\/2}\Re z} ,\qq
\l\in\Pi\sm\cup_{n\in\N}\cD_n,
\\
|\t_1(\l,\gu)-\t_2(\l,\gu)|\le C_2e^{-{1\/2}\Re z},\qq
\l\in\Pi,
\end{aligned}
\]
for some $C_1,C_2>0$, where $\cD_n$ are defined by \er{DomcD}.
\end{lemma}

\no {\bf Proof.}
Let $(\l,\gu)\in\mD_1\ts\cB(\ve)$, where $\mD_1$ is given by \er{dmD}.
The estimate \er{at1-2} gives
\[
\lb{t1-t2e-1}
1-{C\|\gu\|\/|z|}\le
\Big|{(\t_1(\l)-\t_2(\l))e^{-\o^2 z}\/e^{(\o-\o^2) z}-1}\Big|
\le1+{C\|\gu\|\/|z|}.
\]
The estimates $|e^{(\o-\o^2)z}|\le 1$ and \er{estoo2up} give
$\tf{1}{2}<|e^{(\o-\o^2)z}-1|\le 2$, then the estimate \er{t1-t2e-1} yields
\[
\lb{t1-t2outcDn}
\tf{1}{2}\big(1-\tf{C}{|z|}\|\gu\|\big)|e^{\o^2 z}|\le
\big|(\t_1(\l)-\t_2(\l))\big|
\le 2\big(1+\tf{C}{|z|}\|\gu\|\big)|e^{\o^2 z}|,
\]
for all $\l\in\mD_1,0<\Im z<2$. Using the symmetry \er{symmmult}
we extend this estimate onto the domain
$\Pi\sm\cup_{n\in\N}\cD_n$.

Let $\l\in\cD_n$ for some $n\in\N$. Cauchy's formula gives
$$
\big(\t_1(\l)-\t_2(\l)\big)^2={1\/2\pi i}\int_{|\z-\fr{2\pi n}{\sqrt3}|=1}
\big(\t_1(\z^3)-\t_2(\z^3)\big)^2{d\z\/\z-z},
$$
which yields
$$
\big|\t_1(\l)-\t_2(\l)\big|^2\le\max_{|\z-\fr{2\pi n}{\sqrt3}|=1}
\big|\t_1(\z^3)-\t_2(\z^3)\big|^2.
$$
Together with \er{t1-t2outcDn}, this estimate gives \er{t1-t2w}.~\BBox

\bigskip

\no\small {\bf Acknowledgments.}
The research of E.Korotyaev is
supported by Saint-Petersburg State University for a research project
161726127.

\end{document}